\pdfoutput=1
\documentclass[opre]{informs3}

\usepackage{fix-cm}
\OneAndAHalfSpacedXI
\renewcommand{\theARTICLETOP}{}
\renewcommand{\theDATE}{}
\renewcommand{\TheoremHeaderFont}{\normalfont\bfseries}
\renewcommand{\ExampleHeaderFont}{\normalfont\bfseries}

\usepackage{mathtools}
\usepackage{etoolbox}
\usepackage{graphicx}
\usepackage{placeins}
\usepackage{microtype}
\usepackage{enumitem}
\usepackage[footnotesize]{caption}
\usepackage{algorithm}
\usepackage{algpseudocode}
\usepackage{booktabs,tabularx}
\usepackage{natbib}
\bibpunct[, ]{(}{)}{,}{a}{}{,}
\def\bibfont{\small}

\usepackage[hidelinks]{hyperref}
\AtBeginEnvironment{APPENDICES}{%
  \counterwithin*{equation}{section}%
  \renewcommand{\theequation}{\thesection.\arabic{equation}}%
  }

\TheoremsNumberedThrough
\EquationsNumberedThrough
\renewcommand{\qed}{\leavevmode\unskip\penalty9999\hbox{}\nobreak\hfill\quad\hbox{$\square$}}
\AtEndEnvironment{example}{\qed}
\let\informsproof\proof
\let\endinformsproof\endproof
\renewenvironment{proof}[1][Proof]
  {\informsproof{#1.}}
  {\qed\endinformsproof}
\AfterEndEnvironment{proof}{\vspace{0.1in}}
\AfterEndEnvironment{example}{\vspace{0.1in}}
\newcommand{\parhead}[1]{\par\addvspace{0.1in}\emph{#1}}
\pretocmd{\paragraph}{\par\addvspace{0.1in}}{}{}
\makeatletter
\g@addto@macro\@maketitle{\theARTICLEABSTRACT\theARTICLERULE}
\makeatother

\DeclareMathOperator{\diag}{diag}
\DeclareMathOperator{\Cov}{Cov}
\DeclareMathOperator{\Var}{Var}
\allowdisplaybreaks

\begin{document}
\RUNAUTHOR{Li, Wang, and Zhang}
\RUNTITLE{Constant Regret in Network Revenue Management with MNL Choice}
\hypersetup{pdfauthor={Guokai Li, Zizhuo Wang, Jingwei Zhang},pdftitle={Constant Regret in Network Revenue Management with Multinomial Logit Choice}}
\TITLE{Constant Regret in Network Revenue Management\\
with Multinomial Logit Choice}
\ARTICLEAUTHORS{%
\AUTHOR{Guokai Li\textsuperscript{1}\hspace{3em}%
Zizhuo Wang\textsuperscript{2}\hspace{3em}%
Jingwei Zhang\textsuperscript{2}}
\AFF{1.~Desautels Faculty of Management, McGill University, Montreal, Quebec H3A 1G5, Canada\\
2.~School of Data Science, The Chinese University of Hong Kong, Shenzhen, Guangdong, 518172, P.R.~China\\
\EMAIL{guokai.li@mcgill.ca}, \EMAIL{wangzizhuo@cuhk.edu.cn}, \EMAIL{zhangjingwei@cuhk.edu.cn}}
}

\ABSTRACT{Consider a seller with limited inventory who offers assortments to $T$ sequentially arriving customers
whose choices follow a known multinomial logit (MNL) model.
A common policy re-solves a fluid linear program (LP) after each
customer. We show that re-solving can achieve constant regret
under MNL choice even when the initial LP violates the
nondegeneracy assumption used in earlier analyses. Because optimal online revenue is hard to compute,
researchers often evaluate policies against a benchmark that
bounds it from above. The resulting upper bound on regret is
the sum of the benchmark gap and the policy's actual regret.
We first show that two existing benchmarks can each overstate
optimal online revenue by $\Omega(\sqrt T)$, and we
propose a Gaussian-smoothed benchmark with $O(1)$ error. We
then show that three existing re-solving policies can each incur
$\Omega(\sqrt T)$ regret under degeneracy. We propose the Re-solving with
Sales Tie-break (REST) policy, which solves at most two
polynomial-size LPs per period. Its regret
relative to the optimal online policy is $O(1)$, uniformly over
horizons and inventories. To our knowledge, this is the first
constant regret guarantee under MNL choice that requires neither
nondegeneracy nor restrictions on how assortments share resources.
We also propose the First-Order Sales Tie-break (FOST) policy,
which attains the same guarantee with one gradient step per
customer and no LP solves. Numerical experiments demonstrate the efficiency of both
policies.}

\maketitle

\section{Introduction}\label{sec:intro}

When an airline sells a connecting itinerary, it gives up a seat on
each of two flights. Withholding the itinerary preserves both seats
for future customers, but the current customer may book another route
or leave without buying a ticket. The value of an offer thus depends
on how customers choose among the alternatives and on what the airline
could earn with the seats it has left.

A dynamic program can in principle balance these considerations, but
even a small network can have too many inventory states to make this
practical. A common alternative is to replace demand by its mean and
solve a fluid linear program (LP) that specifies how long to offer
each assortment. The seller uses this solution to make just one offer.
After observing the customer's choice, the seller updates the
inventories and solves the LP again. This practice of \emph{re-solving}
allows the seller to respond as soon as sales depart from expectations.

We study the regret of re-solving: the expected revenue that a
seller who re-solves the fluid LP loses relative to the optimal
online policy. Under customer choice,
\citet{jasin2012resolving} establish constant regret when the
initial LP is nondegenerate and leave open whether the same
guarantee is attainable in degenerate models.
\citet{vera2021online,vera2026erratum} pursue a constant bound
without assuming nondegeneracy. Their revised assortment result,
however, imposes strong restrictions on how assortments use shared
resources. For each pair of assortments, one must consume at least
as much of every shared resource almost surely and strictly more
in expectation.

For multinomial logit (MNL) choice with known parameters, we
establish constant regret without assuming nondegeneracy or imposing
these ordering restrictions.
First, the fluid LP used in the analysis of \citet{jasin2012resolving}
and the random LP of \citet{vera2021online} can each overstate
optimal online revenue by $\Omega(\sqrt T)$ over $T$ customers.
Comparison with either benchmark then gives a regret bound of
order $\sqrt T$ even for an optimal policy. We develop a
Gaussian-smoothed benchmark that approximates optimal online
revenue to within a constant.
Second, we compare three re-solving policies with the optimal
online policy: Probabilistic Allocation Control (PAC), Re-solve and
Act Based on Bellman Inequalities (RABBI), and a revised version of
RABBI that applies a threshold to assortment durations (RABBI-T).
On a degenerate MNL network, all three incur $\Omega(\sqrt T)$
regret when the seller repeatedly selects a particular
revenue-optimal LP solution with the fewest expected purchases.
We propose the \emph{\textbf{Re}-solving with \textbf{S}ales \textbf{T}ie-break} (REST) policy,
which selects one with the most expected purchases, and show that
it achieves constant regret.
From the proof for REST, we derive the
\emph{\textbf{F}irst-\textbf{O}rder \textbf{S}ales \textbf{T}ie-break}
(FOST) policy, which attains constant regret with one gradient
step per customer and no LP solves.

\hypertarget{data-passes}{The following example shows how two optimal LP solutions can yield different online revenues.}
Suppose a mobile data provider has purchased $T$ GB of data
wholesale to sell to $T$ travelers at one dollar per GB. Each
traveler can buy one data pass for the trip or rely on free Wi-Fi.
A traveler who mainly needs maps may prefer a 1~GB pass, while
one who expects to make video calls may pay more for 2~GB.

We index the 2~GB and 1~GB passes by 1 and 2, respectively.
For simplicity, let both passes and the option to buy nothing
have equal MNL attractions. If the provider offers only the 2~GB
pass, a traveler's demand $D_{\{1\}}$ is equally likely to be zero
or two GB. With both passes available, demand $D_{\{1,2\}}$ is
equally likely to be zero, one, or two GB. Both assortments have mean
demand of one GB, so the fluid LP values both at $T$ dollars.
Adding the 1~GB pass, however, raises the probability of a purchase
from $1/2$ to $2/3$ and lowers the variance of demand from $1$ to
$2/3$, because some travelers now buy exactly the one GB budgeted
for them.

The lower variance matters because each unsold GB costs a dollar,
while demand beyond $T$ GB earns nothing. Let $X_S$ be the total
demand of $T$ travelers offered $S$, and write $x^+=\max\{x,0\}$.
Up to one dollar at the last GB, offering $S$ earns
$T-\mathbb E[(T-X_S)^+]$, and a binomial calculation gives expected
unsold data of $\sqrt{T\Var(D_S)/(2\pi)}+O(1)$
(Appendix~\ref{subsec:second-lp-counterexample}). Offering both
passes therefore earns
\[
 \mathbb E[(T-X_{\{1\}})^+]-\mathbb E[(T-X_{\{1,2\}})^+]
 =\sqrt{\frac{T}{2\pi}}-\sqrt{\frac{T}{3\pi}}+O(1)=\Omega(\sqrt T)
\]
more than offering the 2~GB pass alone. Thus two solutions that tie
in the fluid LP differ in revenue by order $\sqrt T$.

\subsection{Main contributions}
\label{subsec:contributions}

A policy's \emph{regret} is the difference in expected revenue
between the optimal online policy and the policy under study.
Because optimal online revenue is hard to compute, researchers
often subtract the policy's expected revenue from a benchmark
instead. This difference equals the policy's regret plus the
\emph{benchmark gap}, the benchmark value minus optimal online
revenue. If the gap grows as $\sqrt T$, improving the policy alone
cannot yield a constant bound. We therefore develop a tighter
benchmark and use it to design REST. The proof of the regret bound
for REST also yields an LP-free policy.

\vspace{0.1in}
\underline{\emph{A benchmark for attainable revenue.}}
Proposition~\ref{prop:benchmark-gaps} shows why the two existing
benchmarks can overstate optimal online revenue by $\Omega(\sqrt T)$.
By replacing demand with its mean, the fluid LP ignores the cost of
unsold inventory, and demand above capacity cannot offset this
\emph{fluid gap}. The random LP accounts for demand fluctuations but
lets future choices determine the assortments. Even with ample
inventory, knowing which of two equally profitable assortments will
earn more from the arriving customers can be worth $\Omega(\sqrt T)$.

We propose a \emph{Gaussian-smoothed benchmark} that accounts for
demand fluctuations without giving the seller advance information.
We use it only to analyze and evaluate policies. Neither REST nor
FOST computes it. The benchmark tracks how purchases
change which constraint limits revenue. In the data pass example,
inventory limits future revenue if the first traveler buys 2~GB,
whereas the number of remaining travelers limits it if the traveler
buys nothing. In a network, a single purchase can move several
revenue bounds at once. We perturb all bounds with a common Gaussian
draw and take the expected minimum. This benchmark approximates
optimal online revenue to within a constant, uniformly over horizons
and initial inventories (Proposition~\ref{prop:upper}).

\vspace{0.1in}
\underline{\emph{Constant regret with REST.}}
We adapt PAC from \citet{jasin2012resolving}, RABBI from
\citet{vera2021online}, and RABBI-T from \citet{vera2026erratum}
to our discrete-time assortment model.
Proposition~\ref{prop:multiple-plan-regret} gives the degenerate
MNL network on which all three can incur $\Omega(\sqrt T)$ regret.
Like RABBI, REST offers an assortment assigned the most
time. At each re-solve, however, it breaks ties among
revenue-optimal LP solutions by maximizing expected purchases.
Each period requires at most two small LPs and one sort of the
available products. REST achieves constant regret
uniformly over horizons and initial inventories, including those
for which the fluid LP is degenerate (Theorem~\ref{thm:main}).

\vspace{0.1in}
\underline{\emph{An LP-free policy derived from REST.}}
REST chooses the assortment assigned the most time, but the proof
of Theorem~\ref{thm:main} uses only a lower bound on that time.
It suffices to identify an assortment assigned at least a fixed
positive fraction of the remaining time in some revenue-optimal
solution with maximum expected sales (Proposition~\ref{prop:policy}).

Building on the first-order method of \citet{li2026firstorder} for
online resource allocation, we use this observation to develop FOST.
The policy adds a bonus
per sale to the revenue objective and takes one gradient step per
customer to track the set of solutions selected by REST. Once the
tracking error falls below a fixed threshold, a gap between the
updated coordinates identifies an assortment with the required
duration in an exact optimal solution. FOST thus achieves uniform
constant regret without solving any LP
(Section~\ref{sec:lp-free}, Theorem~\ref{thm:lp-free}).

\vspace{0.1in}
\underline{\emph{When the choice of solution matters.}}
We compare the worst-case regret of the three existing offer
rules when initial inventories grow in fixed proportion to the horizon.
In dynamic matching, \citet{gupta2024greedy} uses the general
position gap to measure how much arrival rates can vary while
preserving an optimal basis. Motivated by this stability criterion,
we define a \emph{measure of degeneracy} $\delta\ge0$ using the
basic variables of our normalized fluid LP
(Definition~\ref{def:degeneracy}). This measure equals zero
exactly when the LP is degenerate. Following \citet{li2026infrequent},
we write $O_\delta(f(T))$ when the constant multiplying $f(T)$
contains terms involving $1/\delta$ that diverge as $\delta\downarrow0$.

If the initial fluid LP is nondegenerate, all three rules have
$O_\delta(1)$ worst-case regret, even with multiple optimal solutions
(Proposition~\ref{prop:fixed-ray-interior}).
If the initial LP is degenerate but has a unique primal optimum,
worst-case regret remains $O(1)$ for RABBI and RABBI-T (Corollary~\ref{cor:ray-regret}) but can grow as
$\sqrt T$ for PAC
(Appendix~\ref{subsec:unique-degenerate-example}).
When the initial LP is degenerate and has multiple optimal
solutions, worst-case regret can grow as $\sqrt T$ for all three
rules (Proposition~\ref{prop:multiple-plan-regret}).

\subsection{Related literature}
\label{subsec:literature}

\underline{\emph{Network revenue management under independent demand.}}
In the classical model, each customer requests a specific product,
and the distribution of request types typically has finite support.
The seller observes the revenue and resource requirements of each
request before deciding whether to accept it
\citep{gallego2019revenue}. A fluid LP replaces the
number of requests for each product by its mean and determines
how many requests to accept. When demand and capacity grow in
proportion to $T$, a policy based on a single LP solution can be
asymptotically optimal \citep{cooper2002asymptotic}. Yet the
seller can still lose revenue of order $\sqrt T$ relative to a
seller who knows all requests in advance. \citet{reiman2008asymptotically}
show that PAC with one carefully
timed reoptimization earns within $o(\sqrt T)$ of this hindsight
optimum. For booking limits and bid prices, even frequent
re-solving need not improve the order of the gap
\citep{jasin2013analysis}.

\citet{jasin2012resolving} show that PAC with periodic re-solving
earns within $O_\delta(1)$ of the fluid LP value. They assume
known arrival rates, excess demand,
and a unique nondegenerate initial optimum. Under the same uniqueness
and nondegeneracy assumptions, \citet{chen2024lp} obtain this bound
with unknown arrival probabilities.
Under degeneracy, \citet{bumpensanti2020uniform} show
that PAC with frequent re-solving can incur $\Omega(\sqrt T)$ regret.
By rounding acceptance probabilities near zero or one and re-solving
infrequently, they earn within $O(1)$ of the hindsight optimum even
when the fluid LP overstates optimal online revenue by $\Omega(\sqrt T)$.
\citet{arlotto2019uniformly} and \citet{vera2021bayesian} also obtain
constant bounds against hindsight in the multisecretary problem and
more general allocation models, respectively. The constant can grow exponentially in the
number of resources even when the fluid LP has a unique
nondegenerate optimum \citep{zhang2026exponential}. Recent work reduces the computation needed to achieve constant
regret. With known arrival probabilities, \citet{banerjee2025good}
use $O(\log\log T)$ re-solves in expectation. With finitely many
request types and unknown arrival probabilities, two approaches
achieve constant regret even under degeneracy.
\citet{li2026infrequent} schedule $O(\log\log T)$ LP solves
in advance, and \citet{li2026firstorder} use one gradient update
per period without solving any LP.

With continuously distributed rewards, \citet{jiang2025degeneracy}
obtain an $O((\log T)^2)$ bound under a density lower bound and
an $O(\log T)$ bound under stronger regularity conditions.
\citet{zhang2026tight} shows that the $O((\log T)^2)$ bound
is tight even for one resource. At the critical capacity for a
mixture of two separated uniform distributions, the hindsight
optimum exceeds optimal online revenue by $\Omega((\log T)^2)$.

\vspace{0.1in}
\underline{\emph{Network revenue management under customer choice.}}
Under independent demand, closing a fare class leaves demand for
the other fare classes unchanged. In practice, when an airline
withdraws a discount fare, some travelers may buy a more expensive
ticket on the same flight, while others may leave without booking.
Choice models capture this substitution by making the probability
of purchasing each product depend on the entire assortment.
The seller chooses which products to offer before observing
which product, if any, the customer buys.
\citet{talluri2004revenue} study this substitution effect on a
single flight leg. For networks, \citet{liu2008choice} allocate
selling time across assortments in a fluid LP and establish
asymptotic optimality under proportional scaling. Under MNL
choice, the sales formulation of \citet{gallego2015general}
allows us to recover a solution supported on nested assortments
from a polynomial-size LP.

In PAC, \citet{jasin2012resolving} re-solve the choice-based LP and
sample assortments in proportion to their assigned durations.
With excess demand and a unique nondegenerate initial optimum,
periodic and midpoint PAC both give an $O_\delta(1)$ bound against
the fluid LP.
For MNL assortments with a cardinality constraint,
\citet{chen2026resolving} re-solve after each no-purchase
outcome and obtain an $O_\delta(\log T)$ bound against the fluid LP
under a nondegeneracy assumption.

\citet{vera2021online,vera2026erratum} study assortment optimization
without assuming nondegeneracy. Their revised policy, RABBI-T, randomizes
over assortments whose LP durations meet a threshold. Their
analysis relies on the resource-ordering conditions described in
Section~\ref{sec:intro} (Appendix~\ref{subsec:assortment-ordering}).
The benchmark also raises a difficulty specific to customer
choice. An informed seller can compare how the same customers
would respond to different offers before choosing an assortment.
Even with ample inventory, this information can be worth
$\Omega(\sqrt T)$ (Proposition~\ref{prop:benchmark-gaps}).

Comparing policies directly with the optimal online policy
separates the cost of an offer rule from the benchmark gap.
In continuous pricing, \citet{wang2022price} establish constant
regret even though the fluid gap grows at least logarithmically.
For MNL assortments, we find that re-solving in every period does
not suffice for constant regret. The choice among revenue-optimal
LP solutions also determines the order of regret.

Table~\ref{tab:literature} compares performance guarantees and the worst-case number of LP solves.

\begin{table}[!htbp]
\centering
\caption{Performance guarantees and worst-case LP counts under customer choice.}
\label{tab:literature}
\footnotesize
\renewcommand{\arraystretch}{1.18}
\setlength{\tabcolsep}{2pt}
\begin{tabular*}{\linewidth}{@{\extracolsep{\fill}}llclcc@{}}
\toprule
Study & Choice model & Nondegeneracy & Benchmark & Bound & \# LP solves\\
\midrule
\citet{jasin2012resolving} &
General discrete & Required & Fluid LP & $O_\delta(1)$ & $\Theta(T)$ or $\Theta(\log T)$\\
\citet{vera2021online,vera2026erratum} &
Restricted discrete & Not required & Informed controller & $O(1)$ & $\Theta(T)$\\
\citet{chen2026resolving} &
MNL & Required & Fluid LP & $O_\delta(\log T)$ & $\Theta(T)$\\
\midrule
This paper (REST) & MNL & Not required & Online optimum & $O(1)$ & $\Theta(T)$\\
This paper (FOST) & MNL & Not required & Online optimum & $O(1)$ & $0$\\
\bottomrule
\end{tabular*}
\end{table}

\FloatBarrier
\vspace{0.1in}
\underline{\emph{Gaussian approximations.}}
Diffusion approximations in network revenue management capture
fluctuations around a fluid solution on the scale of $\sqrt T$.
\citet{reiman2008asymptotically} use a Brownian limit for
arrivals to analyze admission decisions. For dynamic pricing,
\citet{atar2012asymptotically} use a Brownian bridge to guide
demand toward a target at the end of the horizon.

Two recent papers use Gaussian approximations to obtain
finite-horizon guarantees. For $N$ homogeneous restless bandits,
\citet{yan2025gaussian} approximate random state transitions by
Gaussian fluctuations and obtain a per-arm optimality gap of
$\widetilde O(1/N)$ under a uniqueness assumption. For a retailer
who chooses inventories before customers arrive,
\citet{zhou2026stockout} approximate expected sales under MNL
substitution after stockouts to within a constant uniformly over
initial stocking decisions.

We use a Gaussian approximation to estimate the optimal revenue
of a seller who revises assortments as inventory changes. The
resulting benchmark is within $O(1)$ of optimal online revenue even
when the fluid LP has multiple optima.

\vspace{0.1in}
\textbf{Organization.}
Section~\ref{sec:model} defines the model and describes PAC, RABBI, and RABBI-T.
Section~\ref{sec:obstacles} shows how a poor choice of solution persists
under re-solving, presents REST, and states the regret
guarantee. Section~\ref{sec:gaussian-construction} constructs the
Gaussian benchmark, and Section~\ref{sec:upper} uses it to prove
the guarantee. Section~\ref{sec:binary-primary-counterexample}
characterizes when the choice of solution matters.
Section~\ref{sec:lp-free} derives FOST from the proof for REST.
Section~\ref{sec:numerics} compares regret in the data pass example
and on an airline network and reports computation times.
Section~\ref{sec:conclusion} concludes.

\FloatBarrier
\section{The online assortment problem}\label{sec:model}

In this section, we define the online optimum, against which we
measure regret, and the fluid LP that guides each offer. The LP
specifies a solution for the remaining selling horizon. The seller, however,
makes one offer at a time and observes its outcome before choosing
the next. We therefore also need a rule that turns a solution into the
next offer (Section~\ref{subsec:policy-without-sales}).

\subsection{Decisions and the online optimum}

A seller has $m$ products and inventories $\mathbf b_0\in\mathbb R_+^d$ of
$d$ nonreplenishable resources. For ease of exposition, we fix
the number of customers at $T$, one per period. Appendix~\ref{app:poisson}
shows that REST and FOST keep constant regret when customers arrive
according to a Poisson process.
Each customer buys at most one product from an \emph{assortment},
a subset of available products chosen by the seller. A sale of product $j$ earns
$r_j\ge0$ and consumes $\mathbf a_j=(a_{ij})_{i=1}^d\in\mathbb R_+^d$.
For example, an airline itinerary uses one seat per flight leg.

Customer choice follows a multinomial logit (MNL) model. Product $j$
has attraction $v_j>0$ relative to the outside option of buying
nothing, whose attraction is one. The resource matrix
$\mathbf A=[\mathbf a_1,\ldots,\mathbf a_m]$, revenue vector
$\mathbf r=(r_j)_{j=1}^m$, and attraction vector
$\mathbf v=(v_j)_{j=1}^m$ are known to the seller. We denote the largest revenue from a
single purchase by $r_{\max}=\max_j r_j$. Inventories and resource requirements may be
fractional.

With $t$ periods and inventory $\mathbf b$ remaining, the seller
chooses an assortment $S\subseteq I(\mathbf b)$, where
$I(\mathbf b)=\{j:\mathbf a_j\le\mathbf b\}$ is the set of available
products and the inequality applies componentwise. Let $J$ be the
customer's choice and write $J=0$ for no purchase. Conditional on the history and
the offer $S$, the choice probabilities are
\begin{equation*}
 p_0(S)=\frac{1}{1+\sum_{j\in S}v_j},\qquad
 p_j(S)=v_jp_0(S)\quad(j\in S).
\end{equation*}
Set $p_j(S)=0$ for every product outside $S$, and set $r_0=0$ and
$\mathbf a_0=\mathbf0$. A policy can use past offers and purchases and
can randomize when selecting $S$. Once the seller observes $J$, it
collects $r_J$ and enters state $(t-1,\mathbf b-\mathbf a_J)$.

Write $V_t^\nu(\mathbf b)$ for the expected revenue of policy $\nu$
and $V_t^*(\mathbf b)$ for the optimum over all such policies.
With $\mathbb E_S$ denoting expectation given the state and offer,
the Bellman equation is
\begin{equation}\label{eq:bellman}
 V_t^*(\mathbf b)=\max_{S\subseteq I(\mathbf b)}
       \mathbb E_S\bigl[r_J+V_{t-1}^*(\mathbf b-\mathbf a_J)\bigr],
 \qquad V_0^*(\mathbf b)=0 .
\end{equation}
We call $V_T^*(\mathbf b_0)-V_T^\nu(\mathbf b_0)$ the \emph{regret} of
$\nu$. We seek a policy whose regret is bounded by a constant that
depends only on $(\mathbf A,\mathbf r,\mathbf v)$. The same bound
must hold for any horizon $T\in\mathbb Z_+$ and any initial
inventory $\mathbf b_0\in\mathbb R_+^d$.

\subsection{Planning with mean demand}
\label{subsec:assortment-fluid}

To avoid valuing inventory after every possible purchase in
\eqref{eq:bellman}, the seller can replace random purchases by
their mean rates. The decision is then how much time to allocate
to each assortment.

Let $I$ be the set of products in the planning problem, initially
$I(\mathbf b_0)$. One period assigned to assortment $S\subseteq I$
earns expected revenue $R(S)$ and uses expected resources $\mathbf a(S)$,
where
\begin{equation}\label{eq:assortment-data}
 R(S)=\sum_{j\in S}p_j(S)r_j,\qquad
 \mathbf a(S)=\sum_{j\in S}p_j(S)\mathbf a_j .
\end{equation}
A \emph{fluid solution} $\mathbf y=(y_S)_{S\subseteq I}$ assigns
$y_S$ periods to each $S$. The seller has $t$ periods to allocate
and must cover the expected resource use with inventory $\mathbf b$.
The maximum planned revenue is
\begin{equation}\label{eq:assortment-lp}
 \begin{aligned}
 \phi_I(t,\mathbf b)=\max_{\mathbf y\ge\mathbf0}\quad
       &\sum_{S\subseteq I}R(S)y_S\\
 \text{subject to}\quad
       &\sum_{S\subseteq I}\mathbf a(S)y_S\le\mathbf b,\qquad
        \sum_{S\subseteq I}y_S=t,
 \end{aligned}
\end{equation}
which is the choice-based deterministic
linear program (CDLP) in \citet{gallego2004flexible} and \citet{liu2008choice}. The LP allows fractional
durations, and we write the time constraint as an equality by assigning
any unused selling time to the empty assortment.
For $t>0$, we call $y_S/t$ the \emph{weight}
of assortment $S$. The solution calls for
$\sum_{S\subseteq I}y_S[1-p_0(S)]$ purchases in expectation.
Throughout the paper, \emph{sales} count purchases, so a customer
buying a 2~GB pass generates one sale and uses two GB of data.

For $t>0$, let $q_j$ and $q_0$ denote the probabilities of selling
product $j$ and of no purchase, respectively, in a uniformly chosen period.
Under MNL, the sales-based LP maximizes revenue per period
over these probabilities,
\begin{equation}\label{eq:probability-lp}
 \begin{aligned}
 \bar R=\max_{q_0,\mathbf q}\quad &\sum_{j\in I}r_jq_j\\
 \text{subject to}\quad
 &\mathbf A_I\mathbf q\le\mathbf b/t,\qquad q_0+\sum_{j\in I}q_j=1,\\
 &0\le q_j\le v_jq_0\qquad(j\in I).
 \end{aligned}
\end{equation}
Here $\mathbf q=(q_j)_{j\in I}$ and $\mathbf A_I$ contains the columns
of $\mathbf A$ indexed by $I$. The following lemma gives the size of
the reduction and the cost of recovering assortment durations.

\begin{lemma}[Equivalent sales-based LP, \citealp{gallego2015general}]\label{lem:decomposition}
For $n=|I|$, \eqref{eq:probability-lp} reduces the $2^n$ variables
in \eqref{eq:assortment-lp} to $n+1$ variables with $O(n+d)$
constraints and satisfies $t\bar R=\phi_I(t,\mathbf b)$.
Given any feasible $(q_0,\mathbf q)$, we can recover the same
purchase probabilities using at most $n+1$ nested assortments
in $O(n\log n)$ time by sorting the ratios $q_j/v_j$.
\end{lemma}

Lemma~\ref{lem:decomposition} lets the seller maximize revenue
and then break ties by maximizing expected sales $t(1-q_0)$
without enumerating all assortments.

The fluid value is an upper bound on expected online revenue.
For any feasible policy using products in $I$, set $y_S$ equal to
the expected number of periods in which the policy offers $S$.
These durations sum to $t$ because the seller offers exactly one
assortment per period, possibly the empty one.
Since the policy respects inventory
constraints on every sample path, the solution satisfies them in
expectation and earns the same expected revenue. The fluid value is
therefore at least the policy's expected revenue.
In Section~\ref{sec:gaussian-construction}, we analyze the gap
between the fluid LP value and optimal online revenue and use
this analysis to construct a tighter Gaussian-smoothed benchmark.

\subsection{Optimal solutions and nondegeneracy}
\label{subsec:degeneracy}

The seller needs a rule for choosing among optimal solutions whenever
the LP has more than one solution that maximizes revenue. This
can happen even when the LP has a nondegenerate optimal basis.

\begin{definition}[Nondegeneracy]\label{def:degeneracy}
Put \eqref{eq:assortment-lp} in standard form by adding resource
slacks. An optimal basis is \emph{nondegenerate} if all its basic
variables are strictly positive. We call the LP \emph{nondegenerate}
if it has at least one such basis and \emph{degenerate} otherwise.

For $t>0$, let $\boldsymbol\rho=\mathbf b/t$ and normalize the LP
to one period while keeping the product set $I$ fixed.
Let $\mathcal B_I^*(\boldsymbol\rho)$ denote the set of optimal
bases of this normalized LP. Identify each basis $B$ with the index
set of its basic variables, including any basic resource slacks.
For $i\in B$, let $x_i^B$ denote the value of variable $i$ in the
corresponding basic solution. We define the \emph{degeneracy measure} by
\[
 \delta=\delta(I,\boldsymbol\rho)
 :=\max_{B\in\mathcal B_I^*(\boldsymbol\rho)}\ \min_{i\in B}x_i^B.
\]
Thus $\delta>0$ if at least one optimal basis is nondegenerate,
and $\delta=0$ if and only if every optimal basis is degenerate.
\end{definition}

\begin{definition}[Primal uniqueness]\label{def:uniqueness}
The fluid LP~\eqref{eq:assortment-lp} satisfies \emph{primal uniqueness}
if exactly one feasible duration vector $\mathbf y$ maximizes expected
revenue.
\end{definition}

A nondegenerate optimal basis uniquely determines the optimal shadow
prices of resources and selling time by complementary slackness.
Even with unique shadow prices, several duration vectors can maximize
revenue. Conversely, a degenerate LP can have a unique optimal duration vector
(Appendix~\ref{subsec:unique-degenerate-example}). \citet{jasin2012resolving}
assume a nondegenerate initial LP with a unique primal optimum and
note that primal uniqueness can be relaxed.

\subsection{From a solution to the next offer}
\label{subsec:policy-without-sales}

At each re-solve, the seller chooses a revenue-optimal solution
on the set of available products $I_a=I\cap I(\mathbf b)$.
We compare how three policies select an assortment from this solution.
\begin{itemize}[leftmargin=*,itemsep=2pt]
\item \emph{Probabilistic Allocation Control (PAC)} \citep{jasin2012resolving}.
In our discrete-time adaptation, the seller offers assortment $S$
with probability $y_S/t$.
\item \emph{Re-solve and Act Based on Bellman Inequalities (RABBI)}
\citep{vera2021online}.
The seller offers an assortment with the largest weight $y_S/t$.
\item \emph{RABBI with thresholding (RABBI-T)}.
We use RABBI-T to denote the revised assortment policy of
\citet{vera2026erratum}. The seller retains only assortments with
$y_S\ge t^{1/2+\varepsilon}$ for a fixed $0<\varepsilon<1/2$ and
samples among them in proportion to their durations. If no
assortment meets the threshold, the seller offers nothing.
\end{itemize}

All three policies leave open which revenue-optimal LP solution to
use. Section~\ref{sec:obstacles} shows that this choice can cost
$\Omega(\sqrt T)$ and develops REST, which maximizes
expected purchases among revenue-optimal solutions before applying
the offer rule of RABBI.

\section{Choosing a solution when re-solving}\label{sec:obstacles}

We first show why re-solving after every customer can fail to
correct a poor choice among optimal LP solutions. We then introduce
REST and state its constant regret guarantee.

\subsection{A poor selection can persist}
\label{subsec:poor-selection}

Return to the \hyperlink{data-passes}{data pass example} in
Section~\ref{sec:intro}. With $b\ge2$ GB and $t$ travelers left,
the provider attains the fluid optimum by assigning $\min\{b,t\}$
periods to the 2~GB pass alone and the rest to the empty assortment.
This solution minimizes expected purchases because each sale earns
the maximum of two dollars.

For even $T$, inventory stays even, so the provider can repeat
this choice until stockout. PAC, RABBI, and RABBI-T may differ
in how often they offer nothing, but none can earn more than
offering the 2~GB pass alone whenever feasible. The next proposition
uses the revenue comparison in Section~\ref{sec:intro} to quantify
what all three policies can lose by repeatedly selecting this solution.

\begin{proposition}
\label{prop:multiple-plan-regret}
There exists a degenerate MNL instance in which, under some
tie-breaking rule for revenue-optimal LP solutions, each policy
$\nu\in\{\text{PAC},\text{RABBI},\text{RABBI-T}\}$ in
Section~\ref{subsec:policy-without-sales} incurs regret
\[
 V_T^*(T)-V_T^\nu(T)=\Omega(\sqrt T)
 \qquad\text{as $T\to\infty$ through even integers.}
\]
\end{proposition}

Proposition~\ref{prop:multiple-plan-regret} shows that even with
re-solving after every customer, none of the three policies guarantees
constant regret if the seller chooses arbitrarily among revenue-optimal
LP solutions. A remedy can keep RABBI's offer rule and add a rule
for choosing among optimal solutions.

\subsection{A re-solving policy that breaks ties by expected sales}
\label{sec:completion}

In the \hyperlink{data-passes}{data pass example}, adding the 1~GB
pass leaves expected revenue unchanged but raises the purchase
probability and lowers the variance of demand. We therefore
propose the Re-solving with Sales Tie-break (REST)
policy in Algorithm~\ref{alg:every-period} and denote it by
$\mathcal{A}$.

At each re-solve, the seller first solves \eqref{eq:probability-lp}
on the available products. If the LP has multiple optimal solutions,
a second LP maximizes expected sales $t(1-q_0)$ while holding
revenue per period at its optimum $\bar R$. The seller then recovers
a nested assortment solution using Lemma~\ref{lem:decomposition}
and follows RABBI by offering an assortment with the largest weight.

REST solves at most $2T$ LPs. If at least
one product is initially available and no customer buys, REST solves
at least one LP in each of the $T$ periods. This gives the
$\Theta(T)$ worst-case count in Table~\ref{tab:literature}. The seller
can always run the second LP if checking uniqueness would itself
require additional optimization.

\begin{algorithm}[!tb]
\caption{The REST policy (Re-solving with Sales Tie-break)}
\label{alg:every-period}
\small
\begin{algorithmic}[1]
\Require Product set $I$, model $(\mathbf A,\mathbf r,\mathbf v)$, horizon $T$,
         initial inventory $\mathbf b_0$, and fixed ordering conventions.
\State Set $\mathbf b\gets\mathbf b_0$ and cumulative revenue $R\gets0$.
\For{$t=T,T-1,\ldots,1$}
    \State Set $I_a\gets I\cap I(\mathbf b)$ and $n\gets |I_a|$.
    \If{$n=0$} \State \Return $R$ \Comment{All remaining offers are empty.} \EndIf
    \State Solve \eqref{eq:probability-lp} on $I_a$ for an optimal solution $(q_0,\mathbf q)$ and its value $\bar R$.
    \If{the first LP has multiple optimal solutions}
        \State Add $\sum_j r_jq_j=\bar R$ to the first LP and maximize $\sum_j q_j$ to update $(q_0,\mathbf q)$.
    \EndIf
    \State Order the available products $j_1,\ldots,j_n$ by nonincreasing $q_j/v_j$.
    \State Set $S_0=\varnothing$, $S_k=\{j_1,\ldots,j_k\}$, $z_0=q_0$, $z_k=q_{j_k}/v_{j_k}$ for $1\le k\le n$, and $z_{n+1}=0$.
    \State Offer a set $S_k$ with largest weight $\alpha_k=(1+\sum_{j\in S_k}v_j)(z_k-z_{k+1})$, $0\le k\le n$.
    \State Observe $J$ and update $R\gets R+r_J$ and $\mathbf b\gets\mathbf b-\mathbf a_J$.
\EndFor
\State \Return $R$.
\end{algorithmic}
\end{algorithm}

Since the nested solution assigns positive weight to at most
$m+1$ assortments, the assortment chosen by Algorithm~\ref{alg:every-period}
accounts for at least $t/(m+1)$ periods. The next theorem shows
that combining RABBI's offer rule with the sales tie-break guarantees
constant regret even when the fluid LP is degenerate.

\begin{theorem}[Uniform constant regret]\label{thm:main}
For any fixed MNL model $(\mathbf A,\mathbf r,\mathbf v)$, there
exists a finite constant $C_{\mathrm{reg}}$ depending only on the
model such that REST satisfies
\begin{equation}\label{eq:main-bound}
 0\le V_T^*(\mathbf b_0)-V_T^{\mathcal{A}}(\mathbf b_0)\le C_{\mathrm{reg}}
 \qquad (T\in\mathbb Z_+,\ \mathbf b_0\in\mathbb R_+^d).
\end{equation}
Each period requires at most two LP solves and one sort. Each LP has
at most $m+1$ variables and $O(m+d)$ constraints, and the sort uses
$O(m\log m)$ comparisons.
\end{theorem}

Together, Proposition~\ref{prop:multiple-plan-regret} and
Theorem~\ref{thm:main} show that changing only how RABBI breaks
ties among optimal LP solutions can reduce regret from
$\Omega(\sqrt T)$ to $O(1)$. Because $C_{\mathrm{reg}}$ depends
only on $(\mathbf A,\mathbf r,\mathbf v)$, the bound also covers
horizons and inventories with $\delta=0$.

We prove Theorem~\ref{thm:main} in two steps.
In Section~\ref{sec:gaussian-construction}, we construct a
Gaussian-smoothed benchmark that accounts for demand fluctuations.
In Section~\ref{sec:upper}, we show that optimal online revenue
and the expected revenue of REST each differ from
this benchmark by at most a constant.

\FloatBarrier

\section{A Gaussian-smoothed benchmark for online revenue}
\label{sec:gaussian-construction}

Comparing a policy directly with the optimal online policy is
difficult because the Bellman recursion must track the inventory
of every resource. A common approach is to compare the policy
with a tractable benchmark $\mathcal B_T$. When $\mathcal B_T$
bounds optimal online revenue from above, the resulting regret
upper bound has two parts,
\[
 \underbrace{\mathcal B_T-V_T^\nu(\mathbf b_0)}_{\text{regret upper bound}}
 =\underbrace{\mathcal B_T-V_T^*(\mathbf b_0)}_{\text{benchmark gap}}
  +\underbrace{V_T^*(\mathbf b_0)-V_T^\nu(\mathbf b_0)}_{\text{regret}}.
\]
Section~\ref{subsec:benchmark-gaps} shows that the benchmark gap
can grow as $\sqrt T$ for both the fluid LP and the random LP.
The rest of this section constructs a Gaussian-smoothed benchmark
that accounts for demand fluctuations without anticipating future
customer choices.

\subsection{The fluid LP and the random LP can overstate revenue}
\label{subsec:benchmark-gaps}

Two examples separate the cost of ignoring demand fluctuations
from the value of knowing future choices. We write $\phi$ for
$\phi_I$ when the product set is clear.

\parhead{The fluid LP ignores the cost of unsold inventory.}
Suppose a product sells for one dollar and each customer buys
with probability $1/2$ when offered the product. For even $T$,
the seller stocks $T/2$ units, exactly enough to meet mean demand.
The optimal policy offers the product until it sells out. With
$N_T\sim\operatorname{Bin}(T,1/2)$ potential buyers, the fluid gap is
\[
 \phi(T,T/2)-V_T^*(T/2)
 =\frac T2-\mathbb E\min\{N_T,T/2\}
 =\mathbb E[(T/2-N_T)^+].
\]
Each unsold unit costs the seller a dollar, and demand above
capacity cannot offset this loss. The expected loss grows with
the standard deviation of demand, which is of order $\sqrt T$.

\parhead{The random LP uses future choices to select assortments.}
Knowing $N_T$ in advance would leave the seller's offer unchanged
in the one-product example. With several products, advance
information can reveal which of two equally profitable assortments
will earn more over the selling horizon.

The random LP of \citet{vera2021online} replaces each choice
probability $p_j(S)$ in \eqref{eq:assortment-data} by the fraction
of the $T$ customers who would choose $j$ if offered $S$. It
chooses assortment durations after observing the matrix
$\mathbf Q(T)$ of these fractions, and its expected optimal value is
the benchmark $\mathcal B_T^Q(\mathbf b_0)$
(Appendix~\ref{subsec:q-benchmark-calculation}). The following
example isolates the value of observing $\mathbf Q(T)$ in advance.

\begin{example}[Ample inventory and information about choices]
\label{ex:offline-information-gap}
Two products have revenues $\mathbf r=(2,1)^\top$ and MNL attractions
$\mathbf v=(1,2)^\top$. Each sale uses one unit of a shared resource.
With $T$ units for $T$ customers, the seller can always offer both
products. The seller earns one dollar in expectation per customer by
offering product~1 alone or by offering both products. No assortment earns
more, so $V_T^*(T)=\phi(T,T)=T$.

Let $R_S$ denote the revenue from offering $S$ to all $T$ customers.
Under the coupling in \citet{vera2021online}, offering both products
earns at least as much as offering product~2 alone on every realization.
The random LP can therefore allocate all $T$ periods to whichever of $\{1\}$ and
$\{1,2\}$ earns more. Since both have expected revenue $T$,
\[
 \mathcal B_T^Q(T)-V_T^*(T)
 =\mathbb E\max\{R_{\{1\}},R_{\{1,2\}}\}-T
 =\tfrac12\mathbb E|R_{\{1\}}-R_{\{1,2\}}|.
\]
The per-customer revenue differences are independent with mean
zero and variance $3/2$, so the expected absolute difference in
total revenue grows as $\sqrt T$.
\end{example}

In Example~\ref{ex:offline-information-gap}, an online seller who
always offers both products incurs zero regret. The entire gap
comes from the random LP's ability to choose the better assortment
in hindsight, even though the example satisfies both resource
ordering conditions in \citet{vera2026erratum}. The next proposition
summarizes the two examples, whose exact leading terms are derived in
Appendices~\ref{subsec:fluid-benchmark-calculation}
and~\ref{subsec:q-benchmark-calculation}.

\begin{proposition}[Gaps above optimal online revenue]\label{prop:benchmark-gaps}
There exists an MNL instance with a fixed inventory ratio
$\mathbf b_0/T=\boldsymbol\rho$ for which the fluid LP gap satisfies
\[
 \phi(T,\mathbf b_0)-V_T^*(\mathbf b_0)=\Omega(\sqrt T)
 \qquad\text{as $T\to\infty$ through even integers.}
\]
There exists another MNL instance with a fixed inventory ratio
for which the random LP gap satisfies
\[
 \mathcal B_T^Q(\mathbf b_0)-V_T^*(\mathbf b_0)=\Omega(\sqrt T)
 \qquad\text{as $T\to\infty$,}
\]
even though $V_T^*(\mathbf b_0)=\phi(T,\mathbf b_0)$ for every $T$.
\end{proposition}

Proposition~\ref{prop:benchmark-gaps} rules out a general constant
regret guarantee based solely on the gap between policy revenue
and either LP value. A tighter benchmark must capture the cost of demand
fluctuations while respecting the information available when the
seller chooses an assortment.

\subsection{Customer choices and the binding constraints}
\label{subsec:bounds-idea}
\label{sec:geometry}
\label{subsec:fixed-universe}
\label{subsec:assortment-duality}
\label{subsec:fluid-increments}

Fix the product set $I$. Charge a price $\lambda_i$ for each unit
of resource $i$ and a price $\theta$ for each period. If these
charges cover the expected revenue of every assortment, then no
feasible solution earns more than
$\boldsymbol\lambda^\top\mathbf b+\theta t$. The
dual of \eqref{eq:assortment-lp} finds the lowest such bound,
\begin{equation*}
 \begin{aligned}
 \phi(t,\mathbf b)=\min_{\boldsymbol\lambda\ge\mathbf0,\,\theta\ge0}\quad
       &\boldsymbol\lambda^\top\mathbf b+\theta t\\
 \text{subject to}\quad
       &\boldsymbol\lambda^\top\mathbf a(S)+\theta\ge R(S)
                          \qquad(S\subseteq I).
 \end{aligned}
\end{equation*}
Only the objective depends on the state. Each vertex $k$ of the dual
feasible set, indexed by $k\in\mathcal D$, gives a revenue bound
\begin{equation*}
 F_k(t,\mathbf b)=\boldsymbol\lambda_k^\top\mathbf b+\theta_k t ,
\end{equation*}
and by strong duality the fluid value is the lowest of these bounds,
\begin{equation}\label{eq:finite-envelope}
 \phi(t,\mathbf b)=\min_{k\in\mathcal D}F_k(t,\mathbf b).
\end{equation}
The dual slack
\begin{equation*}
 \delta_k(S)=\boldsymbol\lambda_k^\top\mathbf a(S)+\theta_k-R(S)\ge0
\end{equation*}
is the amount by which the charges at vertex $k$ exceed the expected
revenue of assortment $S$. We call $S$ \emph{tight} at $k$ when
$\delta_k(S)=0$. By complementary slackness, every assortment used by a
revenue-optimal fluid solution is tight at every currently optimal
vertex.

\parhead{The effect of one customer on the bounds.}
Suppose the seller offers an affordable $S$ in state
$\mathbf s=(t,\mathbf b)$ and the customer's choice $J$ leads to
$\mathbf s_J=(t-1,\mathbf b-\mathbf a_J)$. At vertex $k$, the
revenue earned plus the next bound differs from today's bound by
the net increment $X_k$: the revenue $r_J$ minus the cost of the
resources used and of the period at that vertex's prices. Using
the fluid value as the continuation value in \eqref{eq:bellman} gives
\begin{equation}\label{eq:fluid-step-increments}
 r_J+\phi(\mathbf s_J)=\min_{k\in\mathcal D}\{F_k(\mathbf s)+X_k\},
 \qquad X_k=r_J-\boldsymbol\lambda_k^\top\mathbf a_J-\theta_k .
\end{equation}
The increment $X_k$ has mean $-\delta_k(S)$. Fix a vertex $k$ that
gives the lowest bound today. The expected one-period loss of the
fluid value then splits into two parts,
\begin{equation}\label{eq:repricing}
 e_\phi(\mathbf s;S)
 :=\phi(\mathbf s)-\mathbb E_S[r_J+\phi(\mathbf s_J)]
 =\delta_k(S)+\mathbb E_S[F_k(\mathbf s_J)-\phi(\mathbf s_J)].
\end{equation}
The first part vanishes for an assortment used by an optimal fluid
solution. The second part is the amount by which today's prices
overvalue the inventory and time left after the customer chooses.
It is positive only if some purchase outcome makes another bound
lower than $F_k$. If two bounds $k$ and $k'$ bind today, an outcome
with $X_{k'}<X_k$ makes $k'$ the binding bound, whereas identical
increments keep the two bounds tied. The risk of a change in the
binding constraint therefore depends on the differences between
increments.

\subsection{Expected sales and the variance of revenue bounds}
\label{subsec:increment-moments}

Consider assortments that are tight at all currently optimal dual
vertices. Under MNL, the choice among these assortments affects the
variance of $X_k-X_{k'}$ only through the probability of a purchase.

At vertex $k$, selling product $j$ changes the bound by its adjusted
margin $g_{kj}=r_j-\boldsymbol\lambda_k^\top\mathbf a_j-\theta_k$,
whereas a customer who buys nothing changes it by $-\theta_k$.
Let $c_{kj}=(g_{kj})^+$, and let $\mathbf c_k$ and $\mathbf v$
collect these positive parts and the attractions over $j\in I$.
The MNL dual constraints imply $\theta_k=\mathbf c_k^\top\mathbf v$.
An assortment is tight at $k$ exactly when it includes every product
with a positive adjusted margin and excludes every product with a
negative one (Appendix~\ref{subsec:full-dual-coefficients}). Any
product that can be added without losing tightness therefore has
zero adjusted margin at that vertex.

Now let $S$ be tight at both $k$ and $k'$. The increments have mean
zero, and a sale of $j\in S$ moves the two bounds by $c_{kj}$ and
$c_{k'j}$. Since $p_j(S)=v_jp_0(S)$ on $S$ and $c_{kj}=c_{k'j}=0$
outside $S$, we obtain
\begin{equation}\label{eq:common-tight-moments}
 \begin{aligned}
 \Cov_S(X_k,X_{k'})
   &=p_0(S)\left[\theta_k\theta_{k'}+\sum_{j\in I}v_j c_{kj}c_{k'j}\right]\\
   &=p_0(S)\,\mathbf c_k^\top\boldsymbol\Sigma\,\mathbf c_{k'},
 \qquad \boldsymbol\Sigma=\diag(\mathbf v)+\mathbf v\mathbf v^\top .
 \end{aligned}
\end{equation}
The assortment enters this covariance only through the no-purchase
probability $p_0(S)$, which therefore also scales the variance of
every difference $X_k-X_{k'}$. Among assortments tight at the same
vertices, a higher purchase probability reduces all these variances
by the same proportion. Appendix~\ref{subsec:choice-model} illustrates
the role of MNL choice in this identity.

Every assortment used by a revenue-optimal fluid solution $\mathbf y$
is tight at all currently binding vertices. Weighting the covariances
in \eqref{eq:common-tight-moments} by the assortment durations therefore
gives a single \emph{variance coefficient} for the solution,
\begin{equation*}
 u(\mathbf y)=\sum_{S\subseteq I}y_Sp_0(S)
   =t-\sum_{S\subseteq I}y_S[1-p_0(S)] .
\end{equation*}
This coefficient is the expected number of periods without a
purchase. Among solutions that earn the same optimal fluid revenue,
REST minimizes $u(\mathbf y)$ by maximizing expected sales.

\subsection{Constructing the Gaussian-smoothed benchmark}
\label{subsec:teaching-gaussian}
\label{subsec:variance-coefficient}

To extend the one-period comparison in \eqref{eq:fluid-step-increments}
to the full selling horizon, consider an online policy $\nu$ starting
from $\mathbf s_0=(t,\mathbf b)$.
Let $\mathbf s_\ell$ be the state after customer $\ell$ and let
$R_h=\sum_{\ell=1}^h r_{J_\ell}$ be the revenue from the first $h$
customers. Summing the increments
$X_k^{(\ell)}=r_{J_\ell}+F_k(\mathbf s_\ell)-F_k(\mathbf s_{\ell-1})$
at each vertex before taking the minimum gives
\begin{equation*}
 R_h+\phi_I(\mathbf s_h)
 =\min_{k\in\mathcal D}\left\{F_k(\mathbf s_0)+\sum_{\ell=1}^h X_k^{(\ell)}\right\},
 \qquad 0\le h\le t .
\end{equation*}
At $h=t$, the remaining fluid value vanishes. The expected minimum
on the right then equals the policy's expected revenue.

We replace these sums by a Gaussian vector with the covariance
implied by a revenue-optimal fluid solution $\mathbf y$ and take the
expected minimum. For a vector of bounds
$\mathbf x=(x_k)_{k\in\mathcal D}$, define
\begin{equation}\label{eq:H-variance-family}
 H(u,\mathbf x)=\mathbb E\min_{k\in\mathcal D}
     \{x_k+\sqrt u\,\mathbf c_k^\top\boldsymbol\eta\},
 \qquad \boldsymbol\eta\sim N(\mathbf0,\boldsymbol\Sigma),\quad u\ge0 .
\end{equation}
All bounds use the same Gaussian draw because the same customer
choice moves them all. With $\mathbf c_k^\top$ as the rows of
$\mathbf C$, the covariance of the perturbations is
$u\mathbf C\boldsymbol\Sigma\mathbf C^\top$. At $u=u(\mathbf y)$,
this reproduces the duration-weighted covariances of the binding
bounds. We include every vertex in the minimum because a bound
that is slack today may bind later.

The only feature of the fluid solution that enters $H$ is its
expected number of periods without a purchase. The next lemma
shows how this quantity affects the benchmark.

\begin{lemma}[Monotonicity in the variance coefficient]\label{lem:variance-monotonicity}
For every vector of bounds $\mathbf x$ and all $0\le u_1\le u_2$,
$H(u_2,\mathbf x)\le H(u_1,\mathbf x)$.
\end{lemma}

By Lemma~\ref{lem:variance-monotonicity}, the sales tie-break in
REST maximizes the Gaussian value among revenue-optimal
solutions on the same product set, so the seller never needs to
compute a Gaussian expectation. Writing
$\mathbf F(\mathbf s)=(F_k(\mathbf s))_{k\in\mathcal D}$, we define
the \emph{Gaussian-smoothed benchmark} by
\begin{equation*}
 \kappa(\mathbf s)=
 \min_{\mathbf y\text{ revenue-optimal}} u(\mathbf y),
 \qquad W_I(\mathbf s)=H\bigl(\kappa(\mathbf s),\mathbf F(\mathbf s)\bigr).
\end{equation*}
This definition addresses both errors in
Proposition~\ref{prop:benchmark-gaps}. First, it perturbs the bounds
before taking the minimum, so it accounts for changes in the binding
constraint. Without perturbation, $H(0,\mathbf F)=\phi_I$ is the
fluid value, and $\phi_I-W_I$ estimates the fluid gap. Second,
$\kappa(\mathbf s)$ is fixed at the current state before the Gaussian
draw, so the benchmark reflects past sales without anticipating
future choices.

\parhead{The benchmark in the data pass example.}
\label{subsec:pack-values}
Let $\bar\kappa$ be the largest $u(\mathbf y)$ among revenue-optimal
solutions and write $W_I^{\mathrm{low}}=H(\bar\kappa,\mathbf F)$ for
the Gaussian value at minimum expected sales. In the
\hyperlink{data-passes}{data pass example} with $b=t=T\ge2$, the
dual vertices $(\lambda,\theta)=(1,0)$ and $(0,1)$ give the inventory
and time bounds, with increments $0$ and $D_S-1$ by
\eqref{eq:fluid-step-increments}. Offering only the 2~GB pass gives
$\bar\kappa=T/2$, and offering both passes gives $\kappa=T/3$, so
the Gaussian time bound has variance $T$ or $2T/3$. Since
$\mathbb E\min\{T,T+\sigma Z\}=T-\sigma/\sqrt{2\pi}$ for
$Z\sim N(0,1)$ and $\sigma\ge0$, we obtain
\begin{equation}\label{eq:lower-sales-benchmarks}
 W^{\mathrm{low}}(T,T)=T-\sqrt{T/(2\pi)}
 \quad\text{for }\{1\},\qquad
 W(T,T)=T-\sqrt{T/(3\pi)}
 \quad\text{for }\{1,2\}.
\end{equation}
The two corrections recover the leading terms of expected unsold
data in Section~\ref{sec:intro}.
Appendix~\ref{subsec:second-lp-counterexample} shows that
$V_T^*(T)=W(T,T)+O(1)$, so
\begin{equation}\label{eq:lower-sales-benchmark-gap}
 V_T^*(T)-W^{\mathrm{low}}(T,T)
 =\left(\frac{1}{\sqrt{2\pi}}-\frac{1}{\sqrt{3\pi}}\right)\sqrt T+O(1).
\end{equation}

In this example, maximizing expected sales reduces the approximation
error from order $\sqrt T$ to $O(1)$. To establish a constant
error bound for $W_I$ in a general network, we must account for
how the seller adapts future offers to past sales. We do so by
comparing $W_I$ with the Bellman recursion one customer at a time.

\section{Optimal online revenue and the constant regret guarantee}
\label{sec:upper}

REST re-solves the fluid LP at each state without
computing $W_I(t,\mathbf b)$. As a first step toward proving Theorem~\ref{thm:main},
the next proposition bounds the approximation error at every state.

\begin{proposition}[Gaussian comparison for optimal online revenue]\label{prop:upper}
Fix the MNL model and a product set $I\subseteq\{1,\ldots,m\}$. Let
$V_t^*(\mathbf b)$ be optimal online revenue when the seller
may offer any subset of $I\cap I(\mathbf b)$ at each state
$(t,\mathbf b)$. There exist finite constants $C_{\mathrm{up}}$
and $C_{\mathrm{pol}}$ depending only on the model such that
\begin{equation*}
 W_I(t,\mathbf b)-C_{\mathrm{pol}}
 \ \le\ V_t^*(\mathbf b)\ \le\ W_I(t,\mathbf b)+C_{\mathrm{up}}
 \qquad(t\in\mathbb Z_+,\ \mathbf b\in\mathbb R_+^d).
\end{equation*}
\end{proposition}

Proposition~\ref{prop:upper} lets us estimate the fluid gap by
$\phi_I-W_I$ with a bounded error even when the gap grows as
$\sqrt t$. It also reduces the proof of constant regret to showing
that REST earns at least $W_I$ minus a constant.

\parhead{Comparing revenues one customer at a time.}
Suppose the seller values the remaining inventory and time at $U$.
Offering $S$ at $\mathbf s=(t,\mathbf b)$ earns $r_J$ and leaves
state $\mathbf s_J=(t-1,\mathbf b-\mathbf a_J)$. The Bellman
residual measures the difference between the current valuation
and the expected sum of immediate revenue and continuation value,
\begin{equation*}
 e_U(\mathbf s;S)=U(\mathbf s)-\mathbb E_S[r_J+U(\mathbf s_J)] .
\end{equation*}
After $h$ customers, policy $\nu$ has earned $R_h$ and chooses
$S_{h+1}$ at inventory $\mathbf b_h$. Each continuation value
becomes the next initial value, so for $0\le n\le T$,
\begin{equation}\label{eq:overview-telescope}
 U(T,\mathbf b_0)-\mathbb E_\nu\!\left[R_{T-n}+U(n,\mathbf b_{T-n})\right]
 =\mathbb E_\nu\sum_{h=0}^{T-n-1} e_U(T-h,\mathbf b_h;S_{h+1}).
\end{equation}
For $n=0$ and $U(0,\cdot)=0$, the left side equals
$U(T,\mathbf b_0)-V_T^\nu$. If every affordable assortment has
residual at least $-\varepsilon_t$, then
$V_T^\nu\le U(T,\mathbf b_0)+\sum_t\varepsilon_t$ for every policy.
Thus to bound optimal revenue from
above, we limit the expected gain over $U$ from
\emph{any} affordable assortment. For the lower bound it suffices to
bound the expected sum of the Bellman residuals from above
under the offers the policy chooses.

First, we expand the residual of $W_I$
for one customer and show that its leading terms cancel when the
expected change in planned no-purchases equals $p_0(S)$
(Section~\ref{subsec:clock-choice}). Second, we add two bounded
corrections to $W_I$ so that, for large $t$, the residual of any
assortment is at least $-Ct^{-3/2}$. Summing over the horizon then gives the upper bound
(Section~\ref{subsec:upper-corrections}). Third, we state a lower
bound for a seller who chooses an assortment of long duration in a solution at either
sales extreme (Section~\ref{sec:policy-comparison}). Lastly, we prove
this lower bound by the same telescoping argument and complete the
proof of Theorem~\ref{thm:main} (Section~\ref{subsec:pol-corrections}).

\subsection{Matching the variance in one Bellman step}
\label{subsec:clock-choice}
\label{subsec:network-summary}
\label{subsec:upper-expansion}

By Gaussian addition, one customer's share of the uncertainty
can be separated out without changing the expected minimum. For
$0\le w\le u$,
\begin{equation*}
 H(u,\mathbf x)=\mathbb E_{\boldsymbol\eta}
 H(u-w,\mathbf x+\sqrt w\,\mathbf C\boldsymbol\eta).
\end{equation*}
Taking $w=p_0(S)$ matches the mean and covariance of the customer's
increments at all vertices tight for $S$ by
\eqref{eq:common-tight-moments}. This split requires
$p_0(S)\le u$, which holds for $u=\kappa$ and large $t$ because
$\kappa\ge\underline p\,t$ for a fixed $\underline p>0$.

In an actual transaction, however, the increments $\mathbf X_J$ in
\eqref{eq:fluid-step-increments} are discrete, and the decrease
$h_J=\kappa(\mathbf s)-\kappa(\mathbf s_J)$ in planned no-purchases
depends on which product sells. Write $W=W_I$,
$\kappa=\kappa(\mathbf s)$ and $\mathbf F=\mathbf F(\mathbf s)$,
holding $I$ fixed even when some products become unaffordable.
Adding $r_J$ to every next bound gives
\begin{equation*}
 W(\mathbf s)=H(\kappa,\mathbf F),\qquad
 r_J+W(\mathbf s_J)=H(\kappa-h_J,\mathbf F+\mathbf X_J).
\end{equation*}

Even the expected decrease in $\kappa$ can differ from $p_0(S)$.
Suppose the provider offers both \hyperlink{data-passes}{data passes}
at $b=t\ge4$, so $\kappa=t/3$. After a 1~GB sale or no sale, the
solution still offers both passes throughout, so $h_J=1/3$. After a
2~GB sale, $t-2$ GB remain for $t-1$ periods. The sales-maximizing
solution saves one GB by offering the 1~GB pass alone for two
periods and both passes for the remaining $t-3$. The expected number of periods
without a purchase stays at $(t-3)/3+1=t/3$, so $h_J=0$. Hence
$\mathbb E_Sh_J=2/9$, whereas $p_0(S)=1/3$.

\begin{figure}[!htbp]
\centering
\includegraphics[width=\textwidth]{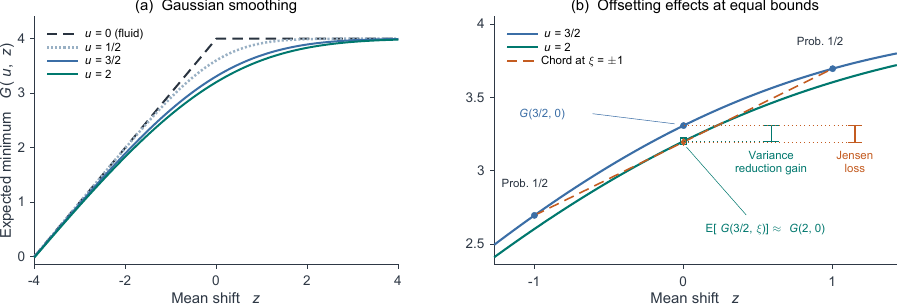}
\caption{Gaussian smoothing for
$G(u,z)=\mathbb E\min\{4,4+z+\sqrt{2u}\,Z\}$ with $Z\sim N(0,1)$.
(a) Variance has the largest effect where the two bounds coincide.
(b) Reducing $u$ from $2$ to $3/2$ raises $G$ at $z=0$. Averaging
over $\xi=\pm1$ lowers it to the chord midpoint, which nearly
equals $G(2,0)$.}
\label{fig:gaussian-smoothing}
\end{figure}

\parhead{The cancellation.}
Figure~\ref{fig:gaussian-smoothing} illustrates two opposing effects.
A random shift of the bounds lowers their expected minimum, and a
smaller remaining variance raises it. To compare them, temporarily restrict
the minimum to a nonempty set of vertices tight for $S$, keeping the
full LP's $\kappa$ at each state. On these vertices
$\mathbf X_J=\mathbf C\boldsymbol\xi_J$, where
$\boldsymbol\xi_j=\mathbf e_j$ after a sale of $j$ and
$\boldsymbol\xi_0=-\mathbf v$ after no purchase. Let
$G(u,\mathbf z)=H(u,\mathbf F+\mathbf C\mathbf z)$ denote this
restricted Gaussian value.

For $t>1$, expand $G(\kappa-h_J,\boldsymbol\xi_J)$ around
$(\kappa,\mathbf0)$. Omitted products have zero columns in
$\mathbf C$, and the offered coordinates of $\boldsymbol\xi_J$ have
mean zero and second moments $p_0(S)\Sigma_{ij}$. The linear term
therefore averages to zero. By covariance matching and the heat
equation \eqref{eq:variance-derivative-convention}, the quadratic
term averages to $p_0(S)\partial_uG$. The drop in the variance
coefficient contributes $-(\mathbb E_Sh_J)\partial_uG$. Collecting
the remaining terms in $R_J$ gives, for the restricted benchmark,
\begin{equation}\label{eq:teaching-taylor-cancellation}
 e_W(\mathbf s;S)=\bigl(\mathbb E_Sh_J-p_0(S)\bigr)
              \partial_uG(\kappa,\mathbf0)-\mathbb E_SR_J .
\end{equation}
The two leading terms cancel when the decrease in planned
no-purchases averages $p_0(S)$.

\parhead{The residual for any assortment.}
We now restore all vertices to the minimum. To measure the
discrepancy $\mathbb E_Sh_J-p_0(S)$ in
\eqref{eq:teaching-taylor-cancellation}, let $\phi_z$ be the fluid
value when each sale earns a bonus $z$, and let $e_{\phi_z}$ be its
residual with reward $r_J+z\mathbf1_{\{J\ne0\}}$.
By Lemma~\ref{lem:perturbation}, one sufficiently small
$\zeta>0$ selects maximum sales among revenue optima at every
state. The bonus then raises the fluid value by $\zeta$ times
expected sales, so
\begin{equation}\label{eq:clock}
 \kappa(t,\mathbf b)=t-
   \frac{\phi_\zeta(t,\mathbf b)-\phi(t,\mathbf b)}{\zeta}.
\end{equation}
Differencing between consecutive states gives
$\mathbb E_Sh_J-p_0(S)=(e_\phi-e_{\phi_\zeta})/\zeta$.

An offer can also omit a product with a positive adjusted margin
at some vertex or include one with a negative margin. Either
departure makes the offer earn less than the bounds predict. It
only raises the residual and so helps the upper bound.
For $u>0$, let $Q_{\mathbf s}(u)=-\partial_u H(u,\mathbf F)\ge0$
measure sensitivity to variance. For $t>1$, Lemmas~\ref{prop:clock-control}
and~\ref{prop:residual-expansion} in Appendix~\ref{app:upper} give
\begin{equation}\label{eq:main-W-expansion}
 e_W(\mathbf s;S)=A_S(\kappa)+K
   +\frac{Q_{\mathbf s}(\kappa)}{\zeta}
       (e_{\phi_\zeta}-e_\phi)+E .
\end{equation}
The nonnegative terms $A_S(\kappa)$ and $K$ account for omitted
products and for offered products with negative margins. The Taylor
remainder $E$ includes the interaction between the purchase and the
change in planned sales.

\subsection{Two bounded corrections for the upper bound}
\label{subsec:upper-corrections}
\label{subsec:upper-induction}

For the upper bound, the residuals in \eqref{eq:main-W-expansion}
must sum to at least a negative constant. Only two terms can be
negative. When several bounds nearly coincide,
$-Q_{\mathbf s}(\kappa)e_\phi/\zeta$ can be of order $t^{-1/2}$.
Even if the fluid residuals cancel, the usual derivative estimates
give $|E|=O(t^{-1})$ (Appendix~\ref{subsec:gaussian-insight}).
Summing the second estimate alone would leave a logarithmic error.

We can improve the one-period bound by adjusting $W$ at a
constant total cost. Adding a bounded function $B$ changes the
residual by $\Delta_S B=B(\mathbf s)-\mathbb E_SB(\mathbf s_J)$.
In \eqref{eq:overview-telescope} these changes telescope, so only
the values of $B$ at the two endpoints affect the total.

The first correction uses the smoothing loss $D=\phi-W$.
Since $\Delta_S D=e_\phi-e_W$, adding a multiple of $D/\sqrt t$
supplies a positive multiple of $e_\phi/\sqrt t$. Because
$Q_{\mathbf s}(\kappa)\le C/\sqrt t$, a large enough multiple offsets
the negative term in $e_\phi$. The correction stays bounded because
$D=O(\sqrt t)$.

The second correction exploits how the Taylor error varies with
inventory. In the data pass example with $b=t$, a single sale can
determine which bound is lower. When $b$ greatly exceeds $t$, the
time bound almost surely stays lower, the Gaussian average is nearly
linear, and the error is small. The sensitivity
$\mathcal Q=Q_{\mathbf s}(\beta\kappa)$, with a slightly enlarged
variance $\beta>1$ that covers all one-period shifts, captures this
dependence.

After the first correction, the residual is at least
$-C\mathcal Q/\sqrt t$. The second correction adds a multiple of
$\sqrt t\,\mathcal Q$, which is bounded. Since $\sqrt t$ falls by
about $1/(2\sqrt t)$ per period, this term decreases by order
$\mathcal Q/\sqrt t$ as the horizon shortens, which offsets the
error. Lemma~\ref{prop:upper-corrections}
accounts for the simultaneous change in $\mathcal Q$ and shows
that suitable multiples of the two corrections give a value
$\widetilde W$ satisfying, for large $t$ and every affordable $S$,
\[
 0\le\widetilde W-W\le C,\qquad e_{\widetilde W}(\mathbf s;S)\ge-Ct^{-3/2}.
\]

\begin{proof}[Proof of the upper bound in Proposition~\ref{prop:upper}]
Apply \eqref{eq:overview-telescope} to $\widetilde W$ under an
optimal policy, stopping when a fixed number of periods remain
or immediately if the horizon is shorter. Choose the cutoff so
that \eqref{eq:main-upper-residual} applies before stopping.
The sum of residuals is bounded below by $-C\sum_{t\ge1}t^{-3/2}$.
At the cutoff, remaining revenue and the Gaussian value are
uniformly bounded, since the fluid value is at most $tr_{\max}$
and $\phi-W=O(\sqrt t)$ by \eqref{eq:basic-heat-bounds}.
Combining the residual and terminal bounds gives
$V_T^*(\mathbf b_0)\le\widetilde W(T,\mathbf b_0)+O(1)
\le W_I(T,\mathbf b_0)+O(1)$.
\end{proof}

\subsection{Policy revenue at the two extreme sales levels}
\label{sec:policy-comparison}
\label{subsec:pol-common-tight}

For the lower bound, we show that REST earns at least $W_I$
minus a constant. Section~\ref{sec:binary-primary-counterexample}
also needs the revenue of a seller who minimizes sales, so we
consider two sellers who both choose assortments of long duration. At
every re-solve, one maximizes sales among revenue-optimal solutions
and the other minimizes them. By Lemma~\ref{lem:perturbation},
adding $\tau=\zeta$ or $\tau=-\zeta$ per purchase to the planning
objective implements the respective selection. The adjustment
changes only the variance coefficient in the revenue comparison,
\[
 \kappa_\tau=t-\frac{\phi_\tau-\phi}{\tau},\qquad
 W^{(\tau)}=H(\kappa_\tau,\mathbf F).
\]
Maximizing sales gives $\kappa_\zeta=\kappa$ and $W^{(\zeta)}=W_I$,
while minimizing sales gives $\kappa_{-\zeta}=\bar\kappa$ and
$W^{(-\zeta)}=W_I^{\mathrm{low}}$.
The next proposition gives a condition on assortment durations under
which each seller earns within a constant of the corresponding
Gaussian value.

\begin{proposition}[Revenue at the two extreme sales levels]\label{prop:policy}
Fix $\tau\in\{-\zeta,\zeta\}$, $c>0$, $1/2<a\le1$, and an
integer $N\ge0$. Use the same product set $I$ for the policy
and the benchmark. Whenever $t>N$, let policy $\nu$ choose an
assortment of duration at least $ct^a$ in a solution attaining $\phi_\tau$
on $I_a=I\cap I(\mathbf b)$. Then
\begin{equation}\label{eq:extreme-policy-value}
 \big|V_T^\nu(\mathbf b_0)-W^{(\tau)}(T,\mathbf b_0)\big|\le C_{\mathrm{pol}} .
\end{equation}
The constant can depend on the model and $c,a,N$, and is uniform
over $I,T,\mathbf b_0$ and all policies satisfying the condition.
\end{proposition}

To apply Proposition~\ref{prop:policy} to REST, it suffices
to bound the weight of the assortment offered at each re-solve.
In Algorithm~\ref{alg:every-period} at most $n+1$ assortments have
positive weight, where $n=|I_a|$. The chosen offer
therefore satisfies
\begin{equation}\label{eq:full-largest-share}
 y_{S^{\mathcal{A}}}/t=\max_{S\subseteq I_a}y_S/t
       \ge 1/(n+1)\ge 1/(m+1).
\end{equation}
Thus $\tau=\zeta$, $a=1$, $c=1/(m+1)$ and $N=0$ give the lower
bound needed for Proposition~\ref{prop:upper}. We use
$C_{\mathrm{pol}}$ for this choice there.

\subsection{From the chosen offer to constant regret}
\label{subsec:pol-corrections}
\label{subsec:policy-deletions}

The proof of Proposition~\ref{prop:policy} follows the steps of the
upper bound, with two differences. First, the nonnegative terms
$A_S$ and $K$ helped the upper bound but now work against the lower
bound, so we must show that they are small. Second, the discrepancy
in the variance coefficient can now have either sign. The duration
condition handles the first difference. The fluid residual for the
adjusted rewards, $e_{\phi_\tau}$, handles the second.

\parhead{Assortments of long duration are tight at nearby vertices.}
Complementary slackness gives tightness at optimal prices on
$I_a$, but the Gaussian minimum can involve other dual
vertices on $I$. Each unavailable product accounts for less than one expected
sale in a feasible fluid solution, so removing all such products
costs only a constant. If the chosen offer $S$ has slack
$\delta_k(S)>0$ at a vertex $k$, then up to this constant $F_k$
exceeds the fluid value by at least $ct^a\delta_k(S)$. The model
admits only finitely many slacks at dual vertices, so positive
slacks are bounded away from zero. Thus the offer is tight at every
vertex within a fixed multiple of $t^a$ of the optimum on $I$
(Lemma~\ref{prop:common-tightness}). A more distant bound can
affect the minimum only if a Gaussian shock of standard deviation
$O(\sqrt t)$ closes this gap. The probability is at most
$C\exp(-c_*t^{2a-1})$ for some $c_*>0$, which is summable
because $a>1/2$.

\parhead{Controlling the variance discrepancy.}
As the 2~GB sale illustrates, the change in planned sales can
differ from $p_0(S)$. For $u_\star=\kappa_\tau(\mathbf s)$ and
$h_J=u_\star-\kappa_\tau(\mathbf s_J)$, we have
$\mathbb E_Sh_J-p_0(S)=(e_\phi-e_{\phi_\tau})/\tau$.
Doubling the bonus or penalty leaves the selected solutions
unchanged, so the adjusted value is linear in the adjustment up to
$2\tau$, and $2\phi_\tau=\phi+\phi_{2\tau}$. The current rewards are
also linear in the adjustment, so the residuals satisfy the same
identity. Since all fluid residuals are nonnegative,
\begin{equation}\label{eq:bonus-residual-domination}
 2e_{\phi_\tau}=e_\phi+e_{\phi_{2\tau}},\qquad
 |e_{\phi_\tau}-e_\phi|\le e_{\phi_\tau}.
\end{equation}
We can therefore control the variance discrepancy in either
direction with the single residual $e_{\phi_\tau}$. Applying the first correction
to the adjusted rewards supplies $e_{\phi_\tau}$, and the second
controls the Taylor errors for both reward vectors.
Lemma~\ref{prop:lower-corrections} in Appendix~\ref{app:policy}
gives a bounded nonnegative $B$ such that, for large $t$,
\[
 |e_{W^{(\tau)}}(\mathbf s;S)|\le\Delta_S B+Ct^{-3/2}.
\]

\begin{proof}[Proof of Proposition~\ref{prop:policy}]
Fix $N'\ge N$ large enough for \eqref{eq:main-policy-lower-contract}
to hold whenever $t>N'$. We apply the telescoping identity
\eqref{eq:overview-telescope} to $W^{(\tau)}$ with $n=\min\{N',T\}$.
Since the corrections telescope,
the expected sum of absolute residuals is bounded by
$C+C\sum_{t>N'}t^{-3/2}$. Remaining revenue and the terminal
benchmark are uniformly bounded as in the upper bound, which
completes the proof of \eqref{eq:extreme-policy-value}. Taking $\tau=\zeta$
and using \eqref{eq:full-largest-share} gives
$V_T^*\ge V_T^{\mathcal{A}}\ge W_I-C_{\mathrm{pol}}$, completing the proof
of Proposition~\ref{prop:upper}.
\end{proof}

\begin{proof}[Proof of Theorem~\ref{thm:main}]
Taking $I=I(\mathbf b_0)$ preserves all feasible policies since
inventories only decrease. The preceding lower bound for $V_T^{\mathcal{A}}$
and Proposition~\ref{prop:upper} give \eqref{eq:main-bound} with
$C_{\mathrm{reg}}=C_{\mathrm{up}}+C_{\mathrm{pol}}$, uniformly
over all product sets. Both revenues vanish if $T=0$ or $I$ is
empty. Lemma~\ref{lem:decomposition} gives the LP dimensions and
the cost of recovering the nested solution. The second LP adds
only the constraint fixing revenue at its optimal value.
\end{proof}

\section{When the choice of solution matters}
\label{sec:binary-primary-counterexample}

Theorem~\ref{thm:main} guarantees constant regret for REST
(Algorithm~\ref{alg:every-period}). This section
studies when the second LP can be omitted, that is, when every
selection among revenue-optimal solutions performs well.
Section~\ref{subsec:fixed-ray-regimes} gives a sufficient condition
for all three offer rules. For RABBI and RABBI-T, Section~\ref{subsec:selection-cost} shows that the Gaussian
values at the two sales extremes estimate the worst regret over solution
selections. Section~\ref{subsec:fluid-gap-cost} applies this
estimate along a fixed inventory ratio.
Section~\ref{subsec:window} applies it to inventories that approach
a change in the binding resources as the horizon grows.

Return to the \hyperlink{data-passes}{data pass example}
with $T$ GB and $T$ travelers. Both policies in
Table~\ref{tab:pack-costs} re-solve after every customer and use the
offer rule of RABBI. They differ only in how they break ties among
revenue-optimal solutions. Let $c_1=1/\sqrt{3\pi}$ and
$c_2=1/\sqrt{2\pi}$. By \eqref{eq:lower-sales-benchmarks} and
Proposition~\ref{prop:policy}, both face the same fluid gap of
$c_1\sqrt T+O(1)$. Maximizing expected purchases leaves only bounded
regret, whereas minimizing them costs an additional
$(c_2-c_1)\sqrt T+O(1)$. This difference
remains of order $\sqrt T$ even when the initial inventory differs
from $T$ by $O(\sqrt T)$ (Corollary~\ref{cor:window}).

\begin{table}[!htbp]
\centering
\caption{Decomposition of the fluid LP upper bound on regret in the data pass example at $b=T$, up to $O(1)$ terms.}
\label{tab:pack-costs}
\small
\renewcommand{\arraystretch}{1.22}
\setlength{\tabcolsep}{5pt}
\begin{tabular}{@{}lccc@{}}
\toprule
Expected purchases & Fluid gap & Regret & Upper bound on regret\\
\midrule
Maximum & $c_1\sqrt T$ & $O(1)$ & $c_1\sqrt T$\\
Minimum & $c_1\sqrt T$ & $(c_2-c_1)\sqrt T$ & $c_2\sqrt T$\\
\bottomrule
\end{tabular}
\end{table}

\subsection{A nondegenerate optimal basis suffices for all three rules}
\label{subsec:fixed-ray-regimes}

In the data pass example, give the provider $3T/2$ GB
of data. Only time now binds, and both the 2~GB pass alone and the
full assortment still earn $T$ and maximize fluid revenue. Allocating
all $T$ periods to the 2~GB pass alone leaves $T/2$ GB of slack.
The duration and the slack form a positive optimal basis, so the
same prices remain optimal under small changes in inventory.

More generally, fix an inventory ray $\mathbf b_0=T\boldsymbol\rho$.
Remove resources with $\rho_i=0$ and all products requiring them.
Keep the remaining product set $I$ when normalizing the LP to
$(1,\boldsymbol\rho)$. A product can require more than one period's
share of inventory and still be affordable for large $T$.
If the normalized LP is nondegenerate, the seller can leave the
choice among optimal solutions to the LP solver.

\begin{proposition}[A nondegenerate initial optimal basis]\label{prop:fixed-ray-interior}
Suppose the normalized LP is nondegenerate, so that
$\delta(I,\boldsymbol\rho)>0$ by Definition~\ref{def:degeneracy}.
For each $\nu\in\{\text{PAC},\text{RABBI},\text{RABBI-T}\}$,
with fixed $0<\varepsilon<1/2$ for RABBI-T,
\[
 0\le \phi_I(T,T\boldsymbol\rho)-V_T^\nu(T\boldsymbol\rho)
       \le C_{\boldsymbol\rho}.
\]
The constant may depend on the model, $\boldsymbol\rho$, and
$\varepsilon$, but is independent of $T$ and the choice among optimal solutions.
\end{proposition}

Since the fluid LP bounds optimal online revenue from above,
Proposition~\ref{prop:fixed-ray-interior} guarantees $O_\delta(1)$
regret for all three policies without requiring a unique primal
optimum.
A positive optimal basis determines a unique set of
initial dual prices even when the seller has several optimal solutions.
Under PAC, these prices remain optimal until only a bounded number
of periods remain in expectation (Appendix~\ref{subsec:fixed-ray-interior}).
For RABBI and RABBI-T, uniqueness of the
initial prices suffices, since it makes the constant
$\gamma_{\boldsymbol\rho}$ in Corollary~\ref{cor:ray-regret} zero.
\citet{jasin2012resolving} also discuss
relaxing primal uniqueness in their continuous-time model.

\subsection{The cost of leaving the choice of solution open}
\label{subsec:selection-cost}

When the initial LP is degenerate, different selections can lead
to very different revenues. We quantify the most the seller can
lose by leaving the choice of solution open.

For any horizon $T$ and initial inventory $\mathbf b_0$, take
$I=I(\mathbf b_0)$ as the initial product set.
Choose either RABBI or RABBI-T and, for RABBI-T, fix
$0<\varepsilon<1/2$. Let $\mathcal P$ consist of all policies
that use this rule and select a revenue-optimal solution on
$I_a$ at each re-solve. Selections can depend on the
history and can randomize. RABBI may break ties among assortments
of largest weight arbitrarily. The next proposition bounds the
regret of any policy that chooses assortments of sufficiently long
duration and identifies the worst regret for each of the two rules.

\begin{proposition}[Worst regret over optimal solution selections]
\label{prop:variance-range}
Fix the MNL model, $c>0$, $1/2<a\le1$, and an integer $N\ge0$. Suppose
that for $t>N$ each assortment offered by policy $\nu$ has duration
at least $ct^a$ in some revenue-optimal solution on the available
products. Then
\begin{equation}\label{eq:variance-range-regret}
 0\le V_T^*(\mathbf b_0)-V_T^\nu(\mathbf b_0)
 \le H(\kappa,\mathbf F)-H(\bar\kappa,\mathbf F)+C .
\end{equation}
For each of the two classes $\mathcal P$ separately,
\begin{equation}\label{eq:extreme-worst-regret}
 \sup_{\nu\in\mathcal P}
 \{V_T^*(\mathbf b_0)-V_T^\nu(\mathbf b_0)\}
 =H(\kappa,\mathbf F)-H(\bar\kappa,\mathbf F)+O(1).
\end{equation}
Both Gaussian values use the initial state. For fixed parameters
the errors are uniform over horizons, inventories and selections.
Selecting minimum sales at every re-solve attains the supremum
to within a constant.
\end{proposition}

By Proposition~\ref{prop:variance-range}, the seller can estimate
the cost of leaving the choice of solution open from the initial
LP alone, even if later selections depend on the entire sales history.
In the data pass example with $b=t=T$, the two extreme solutions leave $T/3$
and $T/2$ periods without a purchase in expectation. By
\eqref{eq:lower-sales-benchmarks}, the difference in
\eqref{eq:extreme-worst-regret} is
$(1/\sqrt{2\pi}-1/\sqrt{3\pi})\sqrt T$. Whenever
all initial optima agree on expected sales, $\kappa=\bar\kappa$
and the two Gaussian values coincide. Since
\eqref{eq:variance-range-regret} depends only on the initial state,
the seller can then accept any optimal solution at every subsequent
re-solve, even if later optima differ in sales.

By Proposition~\ref{prop:policy}, always choosing a minimum-sales
solution earns $W^{\mathrm{low}}+O(1)$. Other selections need a
separate argument, because the assortments offered under them can have positive slack
under the sales penalty that defines $\bar\kappa$. In the one-sided
bound, however, the penalized fluid residual enters with a negative
sign and offsets the variance error, so tightness for the revenue
objective suffices (Appendix~\ref{subsec:fixed-ray-unique}).

RABBI and RABBI-T satisfy the duration condition for large $t$. PAC can
sample even an assortment of very short duration, so it does not. In Appendix~\ref{subsec:unique-degenerate-example}
it incurs square-root regret for every selection in two examples,
one with a unique initial solution and one with several that agree on sales.

\subsection{The fluid gap determines the cost of solution selection}
\label{subsec:fluid-gap-cost}

In the data pass example, the provider can vary expected sales over
the same range at $T$ and $3T/2$ GB. At $3T/2$ GB the inventory
bound lies far above the time bound, so only time matters. At $T$
GB a single purchase can change which bound binds. Along a fixed inventory ray
where initial optima differ in sales, the worst regret grows as
$\sqrt T$ exactly when the fluid gap does.

To quantify the effect, let $\kappa_{\boldsymbol\rho}$ and
$\bar\kappa_{\boldsymbol\rho}$ be the smallest and largest expected
no-purchase counts in the normalized revenue LP of
Section~\ref{subsec:fixed-ray-regimes}, restricted to its optimal
solutions. Write $\mathcal D^*(\boldsymbol\rho)$ for its optimal dual
vertices and set
\[
 \gamma_{\boldsymbol\rho}=-\mathbb E
   \min_{k\in\mathcal D^*(\boldsymbol\rho)}
                 \mathbf c_k^\top\boldsymbol\eta .
\]
At a variance coefficient of one, $\gamma_{\boldsymbol\rho}$ is
the expected loss from taking the lowest of the perturbed binding
bounds. The next corollary shows how this quantity determines
both the fluid gap and the worst regret along the ray.

\begin{corollary}[When all solution selections have constant regret]
\label{cor:ray-regret}
Fix an inventory ray and either RABBI or RABBI-T. As $T$ grows,
\begin{align}
 \phi_I(T,T\boldsymbol\rho)-V_T^*(T\boldsymbol\rho)
   &=\gamma_{\boldsymbol\rho}\sqrt{\kappa_{\boldsymbol\rho}T}+O(1),
       \label{eq:ray-fluid}\\
 \sup_{\nu\in\mathcal P}
 \{V_T^*(T\boldsymbol\rho)-V_T^\nu(T\boldsymbol\rho)\}
   &=\gamma_{\boldsymbol\rho}
   \bigl(\sqrt{\bar\kappa_{\boldsymbol\rho}}-
          \sqrt{\kappa_{\boldsymbol\rho}}\bigr)\sqrt T+O(1).
       \label{eq:ray-worst}
\end{align}
Worst regret is bounded if and only if all initial optimal solutions
agree on expected sales or all optimal dual vertices have the same
coefficient vector $\mathbf c_k$. The constants may depend on the
ray and the fixed rule.
\end{corollary}

Corollary~\ref{cor:ray-regret}, proved in
Appendix~\ref{subsec:corollary-proofs}, shows that even when the
fluid gap grows as $\sqrt T$, every selection gives constant regret
if all initial revenue optima agree on expected sales.

Since $\kappa_{\boldsymbol\rho}\ge\underline p>0$, the fluid gap
grows as $\sqrt T$ exactly when $\gamma_{\boldsymbol\rho}>0$.
In this case the seller can estimate the worst regret
relative to the fluid gap using only the two sales levels.
Dividing \eqref{eq:ray-worst} by \eqref{eq:ray-fluid} cancels
$\gamma_{\boldsymbol\rho}$ and gives
\begin{equation}\label{eq:relative-cost}
 \lim_{T\to\infty}
 \frac{\sup_{\nu\in\mathcal P}
       \{V_T^*(T\boldsymbol\rho)-V_T^\nu(T\boldsymbol\rho)\}}
      {\phi_I(T,T\boldsymbol\rho)-V_T^*(T\boldsymbol\rho)}
 =\sqrt{\frac{\bar\kappa_{\boldsymbol\rho}}{\kappa_{\boldsymbol\rho}}}-1 .
\end{equation}

The two sales levels alone do not determine the order of regret.
To show this, we compare Example~\ref{ex:offline-information-gap} with
a network in which an individual sale uses one of two resources
and a bundle sale uses both.

\begin{example}[A bundle and two individual products]\label{ex:bundle}
Suppose the seller has $T/2$ units of each of two resources, with
$T$ even. Product~1 bundles the two resources for two dollars.
Products~2 and~3 sell them separately for one dollar each.
All three products and the outside option have unit attraction.
Table~\ref{tab:bundle-offers} compares two solutions that each
assign all $T$ periods to a single assortment.
\begin{table}[H]
\centering
\caption{Revenue, resource use, and purchase probability per customer in the bundle example.}
\label{tab:bundle-offers}
\small
\setlength{\tabcolsep}{4pt}
\renewcommand{\arraystretch}{1.15}
\begin{tabular}{@{}lcccc@{}}
\toprule
Assortment & Mean revenue & Mean use per resource & Sale probability & Revenue variance\\
\midrule
Bundle alone & $1$ & $1/2$ & $1/2$ & $1$\\
Full assortment & $1$ & $1/2$ & $3/4$ & $1/2$\\
\bottomrule
\end{tabular}
\end{table}
Every dollar of revenue requires one unit of stock, and the total
stock is $T$ units. Both solutions earn one dollar per period and
therefore attain the fluid optimum of $T$. Yet the second solution cuts the variance of revenue in half.
\end{example}

Examples~\ref{ex:offline-information-gap} and~\ref{ex:bundle}
have the same extreme no-purchase rates of $1/4$ and $1/2$.
In Example~\ref{ex:offline-information-gap} stock is ample, so only
time binds and $\gamma_{\boldsymbol\rho}=0$. The random LP gains
order $\sqrt T$ from advance information, yet the fluid gap is zero
and every selection has bounded regret.

In the bundle example the time bound fluctuates while the binding
inventory bound stays fixed, so $\gamma_{\boldsymbol\rho}>0$. The
solution that assigns $\min\{2b,t\}$ periods to the bundle alone
and the rest to the empty assortment minimizes sales whenever each
resource has $b$ units left. Selling only the bundle keeps the two
stocks equal (Appendix~\ref{subsec:binary-regret-upper}).
By \eqref{eq:relative-cost}, along even horizons its regret under
either rule is asymptotically $\sqrt2-1$ times the fluid gap.
Table~\ref{tab:fixed-ray-regimes} summarizes how degeneracy and
uniqueness affect worst-case regret along a fixed inventory ray.
Under either rule, maximizing expected sales gives $O(1)$ regret in
every case.
Appendix~\ref{subsec:equal-coefficients} illustrates how distinct
optimal prices can generate identical shocks even when solutions
differ in sales.

\begin{table}[!htbp]
\centering
\caption{Worst regret under RABBI or RABBI-T over solution selections on a fixed inventory ray.}
\label{tab:fixed-ray-regimes}
\small
\renewcommand{\arraystretch}{1.12}
\setlength{\tabcolsep}{5pt}
\begin{tabular}{@{}llcl@{}}
\toprule
Expected sales & Binding bounds & Worst regret & Illustration\\
\midrule
Same across solutions & Any & $O(1)$ & Appendix~\ref{subsec:unique-degenerate-example}\\
Vary across solutions & Identical $\mathbf c_k$ & $O(1)$ & Example~\ref{ex:offline-information-gap}, Appendix~\ref{subsec:equal-coefficients}\\
Vary across solutions & Distinct $\mathbf c_k$ exist & $\Theta(\sqrt T)$ & Section~\ref{sec:intro}, Example~\ref{ex:bundle}\\
\bottomrule
\end{tabular}
\end{table}

\subsection{Inventories near a change in the binding constraint}
\label{subsec:window}

A nondegenerate optimal basis for each horizon need not give a
bound that holds across horizons. In the data pass example,
any inventory strictly above $T$ gives a nondegenerate optimal
basis, yet a surplus of order $\sqrt T$ can be small relative to
the variation in demand. The next corollary quantifies the cost of
solution selection throughout this range.

\begin{corollary}[Inventories within $O(\sqrt T)$ of balance]
\label{cor:window}
Fix either rule in Proposition~\ref{prop:variance-range}. In the data pass example,
write $b=T+h\sqrt T$ and let $\varphi$ and $\Phi$
be the standard normal density and distribution function. Define
$g_\sigma(x)=\sigma\varphi(x/\sigma)-x\Phi(-x/\sigma)$ for $x\ge0$
and $\sigma>0$. Uniformly over $|h|\le M$ for any fixed $0\le M<\infty$,
\[
 \sup_{\nu\in\mathcal P}\{V_T^*(b)-V_T^\nu(b)\}
 =\sqrt T\,\bigl[g_1(|h|)-g_{\sqrt{2/3}}(|h|)\bigr]+O_M(1).
\]
In particular, the regret of the minimum-sales selection is
$\Theta(\sqrt T)$ throughout this range.
\end{corollary}

Corollary~\ref{cor:window} shows that a surplus of $h\sqrt T$ GB
for any fixed $h>0$ makes the initial LP nondegenerate for every
$T$, yet worst regret still grows as $\sqrt T$
(Appendix~\ref{subsec:corollary-proofs}).

\FloatBarrier

\section{An LP-free policy}\label{sec:lp-free}

The proof of Theorem~\ref{thm:main} uses the two decisions in REST
for different purposes. Maximizing sales among revenue-optimal
solutions minimizes the expected number of periods without a
purchase, which sets the variance coefficient in the Gaussian
benchmark $W_I$. Offering an assortment of largest weight ensures
that the chosen assortment receives at least $t/(m+1)$ periods in
that solution, by \eqref{eq:full-largest-share}.

The proof uses the largest weight only through this lower bound.
By Proposition~\ref{prop:policy} with $\tau=\zeta$ and $a=1$, it
suffices at each decision to find an assortment $S$ with $y_S\ge ct$
in some revenue-optimal solution with maximum sales, where $c>0$
does not depend on the state or the horizon. This section shows
that the seller can find such an assortment without solving either LP.

The nested decomposition of Algorithm~\ref{alg:every-period} shows
how to obtain this bound without the largest weight. Move a threshold
from zero to $q_0$. Between consecutive
levels of $q_j/v_j$ (including the endpoints), the set $S$ of products
above the threshold stays fixed. A gap of width $w$ gives $S$ a time
share $y_S/t=(1+\sum_{j\in S}v_j)w$. REST maximizes this share.
Since the multiplier is at least one, $w\ge c$ alone ensures
$y_S\ge ct$. FOST uses the midpoint of a bin containing no estimated
ratios. For small errors, every threshold in the middle half of
the bin selects the same assortment in a nearby exact solution.

\subsection{Tracking the solutions selected by REST}\label{subsec:lp-free-policy}

Number customers by $k=1,\ldots,T$ and write $t=T-k+1$. For remaining
inventory $\mathbf b$, write $x_j=q_j/v_j$ in
\eqref{eq:probability-lp}, extending unavailable products by zeros.
Then $q_0=1-\mathbf v^\top\mathbf x$ and the demand constraints are
$x_j+\mathbf v^\top\mathbf x\le1$. Let $\mathbf D=\diag(\mathbf v)$,
$\bar a_i=\max_j a_{ij}$, and $\mathbf g=\mathbf D\mathbf r/\max\{1,r_{\max}\}$.
For a fixed capacity penalty $\gamma>0$, define
\[
 \mathbf B=\begin{bmatrix}\sqrt\gamma\,\mathbf A\mathbf D\\
      \mathbf I_m+\mathbf 1\mathbf v^\top\end{bmatrix},\qquad
 \mathbf h_k=\begin{bmatrix}\sqrt\gamma\,\min\{\mathbf b/t,\bar{\mathbf a}\}\\
      \mathbf1\end{bmatrix}.
\]
Write $\mathcal X_k=\{\mathbf x\in[0,1]^m:x_j=0\text{ if }j\notin I(\mathbf b)\}$.
Since a customer buys at most one product, expected use of resource
$i$ cannot exceed $\bar a_i$. Scaling the two sides of a capacity
constraint by $\sqrt\gamma$ preserves its feasible points. Thus
$\mathcal P_k=\{\mathbf x\in\mathcal X_k:\mathbf B\mathbf x\le\mathbf h_k\}$
is the same feasible set for every $\gamma>0$.

REST first maximizes $\mathbf g^\top\mathbf x$ over $\mathcal P_k$
and then maximizes $\mathbf v^\top\mathbf x$ among the revenue
maximizers. Denote the resulting set of solutions by $\mathcal F_k$.
To track $\mathcal F_k$, we combine the two objectives by adding
a bonus $z_k$ per sale in normalized revenue units. For sufficiently
small positive $z_k$, the maximizers of the combined objective over
$\mathcal P_k$ are exactly $\mathcal F_k$
(Lemma~\ref{lem:lp-free-gap}).

Following \citet{li2026firstorder}, we penalize constraint violations
and take one gradient step per customer. The sales bonus is needed
under choice. In the data pass example, the 2~GB pass alone and both
passes generate the same mean revenue and consumption, yet offering
both increases sales. Updating assortment shares using only these
means can keep the two shares equal and lead to $\Omega(\sqrt T)$
regret when ties favor the 2~GB pass alone
(Appendix~\ref{app:lp-free-means}).

At customer $k$, let $\ell_k=\min\{k,t\}$,
$\eta_k=c_\eta\ell_k^{-1/2}$ and $z_k=c_z\ell_k^{-1/4}$.
FOST takes one projected gradient ascent step for
\begin{equation}\label{eq:lp-free-penalty}
 \eta_k(\mathbf g+z_k\mathbf v)^\top\mathbf x
 -\tfrac12\|[\mathbf B\mathbf x-\mathbf h_k]_+\|_2^2,
 \qquad \mathbf x\in\mathcal X_k .
\end{equation}
Increasing $\gamma$ places more weight on capacity violations
relative to demand violations. The coefficient $c_\eta$ controls
the weight on the objective relative to both penalties, and $c_z$
controls the sales bonus relative to revenue. The regret guarantee
holds for any fixed positive values of these three constants.
The step size is $1/L$, where the squared spectral norm
$L=\|\mathbf B\|_2^2$ bounds the Lipschitz constant of the gradient
because the positive part is nonexpansive. The projection $\Pi_k$ clips available coordinates
to $[0,1]$ and sets the rest to zero. The positive part and minimum
apply componentwise.

\parhead{Initialization.}
For $T>0$, put $\underline p=(1+\sum_j v_j)^{-1}$, let
$\bar x_j=\underline p\,\mathbb I_{\{j\in I(\mathbf b_0)\}}$,
and write $\boldsymbol\mu=\mathbf A\mathbf D\bar{\mathbf x}$.
Set
\[
 \rho=\min\bigl(\{1\}\cup\{b_{0,i}/(T\mu_i):\mu_i>0\}\bigr),
 \qquad \mathbf x_0=\rho\bar{\mathbf x}.
\]
Thus $\rho$ is the largest number in $[0,1]$ for which the initial
point satisfies every capacity constraint. The demand constraints hold because $\bar x_j+\mathbf v^\top\bar{\mathbf x}\le1$.
Subsequent iterates may violate the LP constraints, so we recover
an offer from a gap in the coordinates.

\begin{algorithm}[H]
\caption{The FOST policy (First-Order Sales Tie-break)}\label{alg:lp-free}
\small
\definecolor{FOSTcomment}{gray}{0.40}
\begin{algorithmic}[1]
\Require Model $(\mathbf A,\mathbf r,\mathbf v)$, horizon $T$, inventory
$\mathbf b_0$, and fixed $c_\eta,c_z,\gamma>0$.
\State If $T=0$, stop. Set $\mathbf b\gets\mathbf b_0$ and $\underline p\gets(1+\sum_j v_j)^{-1}$.
\State Set $\mathbf x_0\gets\rho\bar{\mathbf x}$ as above, $L\gets\|\mathbf B\|_2^2$, and $\Delta\gets\underline p/(m+1)$.
\For{$k=1,\ldots,T$}
  \State Set $t\gets T-k+1$, $\ell_k\gets\min\{k,t\}$,
  $\eta_k\gets c_\eta\ell_k^{-1/2}$, and $z_k\gets c_z\ell_k^{-1/4}$.
  \State Form $\mathbf h_k$ and $\mathcal X_k$ at $(t,\mathbf b)$.
  Set $\widetilde{\mathbf x}_k\gets\Pi_k\mathbf x_{k-1}$.
  \State Set $\mathbf w_k\gets[\mathbf B\widetilde{\mathbf x}_k-\mathbf h_k]_+$.
  \State Set $\mathbf x_k\gets\Pi_k\big(\widetilde{\mathbf x}_k+
      [\eta_k(\mathbf g+z_k\mathbf v)-\mathbf B^\top\mathbf w_k]/L\big)$.
  {\color{FOSTcomment}\Comment{$x_{k,j}$ estimates $q_j/v_j$ in a REST solution.}}
  \State Start with unmarked bins $0,\ldots,m$. For each
  $x_{k,j}<\underline p$, mark bin $\lfloor x_{k,j}/\Delta\rfloor$.
  \State Let $i$ be the largest index of an unmarked bin. Offer
  $S_k=\{j:x_{k,j}>(i+1/2)\Delta\}$.
  \Statex \hspace{\algorithmicindent}\textcolor{FOSTcomment}{$\triangleright$ With errors $\le\Delta/4$, the bin's middle half still selects $S_k$, giving it at least $t\Delta/2$ periods.}
  \State Observe $J$, collect $r_J$, and set
  $\mathbf b\gets\mathbf b-\mathbf a_J$.
\EndFor
\end{algorithmic}
\end{algorithm}

\subsection{Recovering an assortment of long duration}\label{subsec:lp-free-bound}

Since every exact solution has $q_0\ge\underline p$, we search for
a gap in $[0,\underline p)$. The $m$ updated coordinates leave at
least one of the $m+1$ bins empty. Its midpoint lies at least
$\Delta/2$ from every coordinate and excludes unavailable products
because the cutoff is positive. Every empty bin gives the
same duration guarantee below. FOST chooses the one with the largest index,
which gives the smallest assortment among these candidates.
When many estimates are small and positive, the lowest empty bin
would put nearly all products above the cutoff.

Suppose $\mathbf x_k$ is within $\Delta/4$ of some
$\mathbf u\in\mathcal F_k$ in maximum norm. Every threshold in the
open middle half of the empty bin then selects the same $S_k$ from
$\mathbf u$ as the midpoint selects from $\mathbf x_k$. By the
nested decomposition, the exact solution $\mathbf u$ assigns
\[
  \frac{y_{S_k}}{t}\ \ge\
  \left(1+\sum_{j\in S_k}v_j\right)\frac{\Delta}{2}
  \ \ge\ \frac{\underline p}{2(m+1)} .
\]
This is the duration bound that replaces \eqref{eq:full-largest-share}
in the proof of constant regret.

REST and FOST can make different offers even at the same exact
solution. In the data pass example with $t=10$ and $b=8$, the
maximum-sales revenue optimum is $\mathbf u=(1/5,2/5)^\top$.
Its nested solution assigns six periods to both passes and four to
the 1~GB pass alone. REST offers both passes. Applied to $\mathbf u$,
FOST selects the empty bin $[2/9,1/3)$ and offers only the 1~GB
pass. Either assortment satisfies the duration condition.

\begin{theorem}[Uniform regret without LP solves]\label{thm:lp-free}
For each fixed MNL model $(\mathbf A,\mathbf r,\mathbf v)$ and fixed
$c_\eta,c_z,\gamma>0$, there is a finite constant $C$ depending only
on the model and these parameters such that
FOST (Algorithm~\ref{alg:lp-free}), denoted by $\pi$, satisfies
\[
 0\le V_T^*(\mathbf b_0)-V_T^\pi(\mathbf b_0)\le C
 \qquad
 (T\in\mathbb Z_+,\ \mathbf b_0\in\mathbb R_+^d,\ \mathbf x_0\in[0,1]^m).
\]
The same $C$ applies to all these initializations. FOST requires no LP solves. After computing $L$ once,
each decision takes $O(dm+m+d)$ operations and $O(m+d)$ working
space beyond the input.
\end{theorem}

One step per customer suffices because the target set moves
slowly. Along every feasible purchase path, the Hausdorff distance between consecutive sets $\mathcal F_k$
and $\mathcal F_{k+1}$ is $O(1/t)$, even at a stockout
(Lemma~\ref{lem:lp-free-motion}). For large $\ell_k$, whenever
$\operatorname{dist}(\widetilde{\mathbf x}_k,\mathcal F_k)$
exceeds a constant times $\eta_k/z_k$,
the step reduces that distance by at least a constant times
$\eta_k z_k=c_\eta c_z\ell_k^{-3/4}$. This decrease dominates the movement
of the set since $t\ge\ell_k$. Lemma~\ref{lem:lp-free-tracking}
then gives $\operatorname{dist}(\mathbf x_k,\mathcal F_k)\le
K\ell_k^{-1/4}$ for a fixed $K$. Only a bounded number
of customers at either end of the horizon can fall outside the
$\Delta/4$ tolerance.

After conditioning on the initial customers, we can apply
Proposition~\ref{prop:policy} with $c=\underline p/[2(m+1)]$ and the
same $\tau=\zeta$ and $a=1$ as for REST. The proposition allows a
bounded terminal interval, and the initial customers change $W_I$
by at most a constant. Both policies therefore earn within a constant
of the same Gaussian benchmark. Proposition~\ref{prop:upper} gives
the regret bound. Appendix~\ref{app:lp-free} supplies the details.

\FloatBarrier
\newcommand{\LongRevenueRest}{120{,}401.57}
\newcommand{\LongRevenueFost}{120{,}400.54}
\newcommand{\NetFirst}{22}
\newcommand{\NetActive}{59{,}796}
\newcommand{\NetFull}{86}
\newcommand{\StartFull}{275.85}
\newcommand{\StartZero}{275.84}
\newcommand{\NewZero}{10.25}
\newcommand{\StartFinal}{8.16}
\newcommand{\HoldGain}{267.69}
\newcommand{\HoldError}{0.14}
\newcommand{\OtherPilot}{9.21}
\newcommand{\OtherFinal}{9.61}
\newcommand{\OtherDiff}{0.41}
\newcommand{\OtherSE}{0.13}
\newcommand{\LastSetup}{2.28}
\newcommand{\LastFost}{7.578}
\newcommand{\FirstSavings}{9.16}
\newcommand{\LastSavings}{332.24}
\newcommand{\LongRest}{391.71}
\newcommand{\LongFost}{1.151}
\newcommand{\MaxRevenuePct}{0.37}
\newcommand{\MaxTimePct}{0.64}
\newcommand{\LastDP}{0.040}
\section{Numerical experiments}\label{sec:numerics}

We first use the data pass example to measure how solution selection
and the offer rule affect regret. We then compare REST and FOST
over the same horizons on an airline network and examine how
computation time varies with network size. FOST uses
$(c_\eta,c_z,\gamma)=(100,0.01,400)$ throughout, so the coefficients
on normalized revenue and sales in \eqref{eq:lp-free-penalty} are
$100/\sqrt{\ell_k}$ and $\ell_k^{-3/4}$, respectively.
Appendix~\ref{subsec:timing-protocol} explains how we chose these
values and how much the results change under other choices.

\subsection{Regret in the data pass example}\label{subsec:numerical-regret}

We set $b_0=T$ and vary $T$ from $400$ to $100{,}000$. PAC, RABBI,
and RABBI-T ($\varepsilon=1/4$) use the default LP solution under a
fixed constraint order. This solution initially offers only the 2~GB pass.
REST and Sales + PAC use the maximum-sales solution and initially
offer both passes. Both assortments consume one GB in expectation,
violating the resource conditions of
\citet{vera2021online,vera2026erratum}. For FOST, $\rho=1$ gives
$\mathbf x_0=(1/3,1/3)^\top$. Both coordinates exceed the highest
bin midpoint after the first update, so FOST also offers both passes.

We compute the optimal online value and the expected revenues of
all five re-solving policies by exact backward recursion
(Appendix~\ref{subsec:numerical-N-details}). We subtract each
policy's expected revenue from the optimum to obtain regret.
FOST's offer depends on its past updates as well as the state, so
we estimate its regret by averaging cumulative Bellman residuals of the optimal value
over 2,000 simulated paths per horizon
(Appendix~\ref{app:lp-free-evaluation}).

Across the eight horizons in Table~\ref{tab:secondary-lp-all-policies}(a),
REST regret stays below $0.31$ and estimated FOST regret stays
below $0.05$. At $T=100{,}000$ the values are $0.302$ and
$\LastDP$, respectively. Regret for the other four policies grows
roughly in proportion to $\sqrt T$.

\parhead{Solution selection and the offer rule.}
At $T=100{,}000$, maximizing sales lowers regret from $23.19$ to
$0.302$ under the RABBI offer rule and from $51.12$ to $22.81$
under PAC sampling. With sales maximized, offering the largest-weight
assortment lowers regret from $22.81$ to $0.302$.

\begin{table}[!tbp]
\centering
\caption{Data pass example with $b_0=T$. Gaps in panel (b) are computed
before rounding. Table~\ref{tab:lp-free-check} reports standard errors for FOST.}
\label{tab:secondary-lp-all-policies}
\small
\setlength{\tabcolsep}{3pt}
\renewcommand{\arraystretch}{1.05}
\begin{tabular*}{\linewidth}{@{\extracolsep{\fill}}rrrrrrr@{}}
\toprule
\multicolumn{7}{c}{(a) Policy regret}\\
\midrule
$T$ & PAC & RABBI & RABBI-T & Sales + PAC & REST & FOST\\
\midrule
400 & 3.13 & 1.50 & 1.62 & 1.36 & 0.254 & 0.032 \\
1,000 & 5.02 & 2.36 & 2.48 & 2.21 & 0.272 & 0.034 \\
2,000 & 7.15 & 3.32 & 3.44 & 3.16 & 0.282 & 0.037 \\
5,000 & 11.37 & 5.22 & 5.35 & 5.04 & 0.291 & 0.041 \\
10,000 & 16.12 & 7.36 & 7.49 & 7.16 & 0.295 & 0.041 \\
20,000 & 22.82 & 10.40 & 10.53 & 10.16 & 0.298 & 0.044 \\
50,000 & 36.13 & 16.41 & 16.55 & 16.11 & 0.301 & 0.042 \\
100,000 & 51.12 & 23.19 & 23.33 & 22.81 & 0.302 & 0.040 \\
\bottomrule
\end{tabular*}\par
\medskip
\begin{tabular*}{\linewidth}{@{\extracolsep{\fill}}rrrrr@{}}
\toprule
\multicolumn{5}{c}{(b) Benchmark values and gaps relative to the optimal online value}\\
\midrule
Fluid optimum $T$ & Online optimum & Gaussian benchmark & Fluid gap & Gaussian gap\\
\midrule
400 & 393.48 & 393.49 & 6.52 & 0.007 \\
1,000 & 989.69 & 989.70 & 10.31 & 0.004 \\
2,000 & 1,985.43 & 1,985.43 & 14.57 & 0.003 \\
5,000 & 4,976.97 & 4,976.97 & 23.03 & 0.002 \\
10,000 & 9,967.43 & 9,967.43 & 32.57 & 0.001 \\
20,000 & 19,953.93 & 19,953.93 & 46.07 & 0.001 \\
50,000 & 49,927.16 & 49,927.16 & 72.84 & 0.001 \\
100,000 & 99,896.99 & 99,896.99 & 103.01 & 0.000 \\
\bottomrule
\end{tabular*}
\end{table}

\parhead{Benchmark accuracy.}
Table~\ref{tab:secondary-lp-all-policies}(b) subtracts $V_T^*(T)$
from the fluid optimum $\phi(T,T)=T$ and the Gaussian benchmark
$W(T,T)=T-\sqrt{T/(3\pi)}$ in \eqref{eq:lower-sales-benchmarks}.
The fluid gap rises from
$6.52$ to $103.01$, roughly in proportion to $\sqrt T$, while the
Gaussian gap falls from $7.10\times 10^{-3}$ to $4.51\times 10^{-4}$.
The product $\sqrt T[W(T,T)-V_T^*(T)]$ rounds to $0.14$ at every
horizon, suggesting $T^{-1/2}$ decay here. At $T=100{,}000$, regret accounts for only
$0.302$ of REST's $103.31$ shortfall from the fluid value.

\parhead{Sensitivity to the choice of solution.}
Reordering the LP constraints (Appendix~\ref{subsec:numerical-N-details})
to minimize or maximize sales at every state gives RABBI regrets
of $23.24$ and $0.302$ at $T=100{,}000$. The former is close to
the Gaussian estimate $23.15$ in \eqref{eq:extreme-worst-regret}
and equals $22.57\%$ of the fluid gap, close to the limit $22.47\%$
in \eqref{eq:relative-cost}.

\subsection{Revenue gaps and computation time on airline networks}\label{subsec:decision-times}

\parhead{Revenue gaps and computation time as the horizon grows.}
We use the same eight horizons on a fixed network with $d=10$ legs
and $m=50$ products. Each product uses one leg or two distinct legs with
equal probability. Leg fares are uniform on $[1,2]$. A product earns
the sum of its leg fares times a factor uniform on $[0.8,1.2]$.
Attractions are uniform on $[2/m,6/m]$. Each leg starts with $60\%$
of its expected use over $T$ customers under the full assortment,
rounded down.

In Table~\ref{tab:secondary-lp-all-policies}(b), the Gaussian
benchmark is closer to the online optimum than the fluid LP at every
horizon. We do not compute the optimal online value on the airline
network, so Table~\ref{tab:network-horizons} reports estimated gaps
$W_I(T,\mathbf b_0)-V_T^\nu(\mathbf b_0)$ from 30 paired paths.
By Proposition~\ref{prop:upper}, these gaps approximate regret to
within an additive constant. We estimate $W_I$ offline from 10,000
independent pairs of antithetic draws. The standard errors in
Table~\ref{tab:lp-free-check} include the simulation noise in both
$W_I$ and policy revenue.

\begin{table}[!tbp]
\begin{minipage}[t]{0.55\linewidth}
\centering
\caption{Gaps to the Gaussian benchmark and total computation times on the network with 10 legs and 50 products.}
\label{tab:network-horizons}
\small
\setlength{\tabcolsep}{5pt}
\renewcommand{\arraystretch}{1.12}
\begin{tabular}{@{}rrrrr@{}}
\toprule
&\multicolumn{2}{c}{Gap to $W_I$}&\multicolumn{2}{c}{Total time (seconds)}\\
\cmidrule(lr){2-3}\cmidrule(l){4-5}
$T$ & REST & FOST & REST & FOST\\
\midrule
400 & 3.57 & 5.50 & 2.68 & 0.011 \\
1,000 & 5.81 & 6.01 & 4.54 & 0.014 \\
2,000 & 6.71 & 6.99 & 9.22 & 0.059 \\
5,000 & 6.25 & 7.39 & 21.36 & 0.089 \\
10,000 & 7.37 & 8.03 & 40.32 & 0.117 \\
20,000 & 7.35 & 6.88 & 80.49 & 0.247 \\
50,000 & 7.13 & 8.79 & 192.29 & 0.583 \\
100,000 & 5.07 & 5.42 & 391.71 & 1.151 \\
\bottomrule
\end{tabular}
\end{minipage}\hfill
\begin{minipage}[t]{0.41\linewidth}
\centering
\caption{Total computation time in seconds for $T=2{,}000$ customers.
We report one REST run and the median of five FOST runs.}
\label{tab:lp-free-results}
\small
\setlength{\tabcolsep}{5pt}
\renewcommand{\arraystretch}{1.12}
\begin{tabular}{@{}rrrr@{}}
\toprule
Legs $d$ & Products $m$ & REST & FOST\\
\midrule
10 & 50 & 9.22 & 0.059 \\
30 & 300 & 25.41 & 0.157 \\
100 & 1,000 & 94.08 & 0.813 \\
300 & 3,000 & 339.82 & 7.578 \\
\bottomrule
\end{tabular}
\end{minipage}
\end{table}

Across the eight horizons, FOST's mean realized revenue stays
within $\MaxRevenuePct\%$ of REST's, while FOST uses at most
$\MaxTimePct\%$ of REST's computation time. At $T=100{,}000$,
REST earns $\LongRevenueRest$ on average and FOST earns
$\LongRevenueFost$. Total computation time falls from $\LongRest$
seconds for REST to $\LongFost$ seconds for FOST. We time initialization
and all $T$ decisions on a common inventory path, reporting one REST
run and the median of five FOST runs (Appendix~\ref{subsec:timing-protocol}).

\parhead{Computation time as the network grows.}
Table~\ref{tab:lp-free-results} fixes $T=2{,}000$ and varies the
number of legs and products. The first row repeats the timing results
for this horizon in Table~\ref{tab:network-horizons}. The time saved by
FOST rises from $\FirstSavings$ to $\LastSavings$ seconds.

On the largest network, FOST takes $\LastFost$ seconds in total.
Computing the initial point and the spectral norm alone takes
a median of $\LastSetup$ seconds. This one-time cost is separate
from the per-customer bound in Theorem~\ref{thm:lp-free}.

\section{Conclusion}\label{sec:conclusion}

Two fluid solutions can promise the same revenue and use the same
resources in expectation yet expose the seller to different risks.
Under MNL choice, the covariance of the revenue bounds tight for an
assortment is its no-purchase probability times a fixed matrix. This
identity gives both a benchmark for optimal online revenue and a
rule for selecting a solution. The benchmark is an expected minimum, so
a smaller variance raises it, and among revenue-optimal solutions the
one with the most expected purchases has the smallest variance. Offering an assortment assigned
the most time lets the seller revise short allocations before
implementing them.

At a fixed inventory ratio, the worst regret under RABBI or RABBI-T grows as $\sqrt T$ precisely when optimal solutions
differ in expected sales and two initially binding bounds respond
differently to a purchase outcome. Otherwise, the seller can leave
the choice to the solver and retain constant regret under either rule.

The proof for REST also shows that the seller need only identify
one assortment with a sufficiently long duration in a revenue-optimal
solution with maximum sales. A fixed accuracy in the normalized
purchase probabilities suffices for this, so FOST applies the sales
tie-break with one gradient step per customer and no LP solves.

\clearpage

\bibliographystyle{informs2014}
\bibliography{reference}

\clearpage

\renewcommand{\thepage}{EC.\arabic{page}}
\setcounter{page}{1}

\begin{APPENDICES}
\pdfbookmark[0]{Electronic Companion}{appendix-title}
{\centering\large\bfseries Electronic Companion to\\[3pt]
\fontsize{14}{17}\selectfont
Constant Regret in Network Revenue Management\\
with Multinomial Logit Choice\par}
\medskip
The appendices are organized as follows.
Appendix~\ref{app:network-identities} derives the Gaussian and dual
identities behind the benchmark. Appendix~\ref{app:lexicographic}
shows that a small bonus per sale implements the sales tie-break and
works out the policy examples. Appendices~\ref{app:upper}
and~\ref{app:policy} prove the upper and lower Bellman comparisons,
using the Gaussian estimates in Appendix~\ref{sec:analytic}.
Appendix~\ref{subsec:benchmark-discussion} proves the
benchmark gaps and compares our setting with the informed benchmark.
Appendix~\ref{app:numerical-details} describes how we evaluate
regret and measure computation times in Section~\ref{sec:numerics}.
Appendix~\ref{app:lp-free} proves Theorem~\ref{thm:lp-free} for FOST.
Appendix~\ref{app:poisson} adapts both policies to Poisson arrivals
and proves their regret bounds.

Table~\ref{tab:companion-notation} summarizes the notation used in the proofs.
\begin{table}[H]
\centering
\caption{Notation for the fluid LP, Gaussian benchmarks, and Bellman comparisons.}
\label{tab:companion-notation}
\small
\renewcommand{\arraystretch}{1.15}
\begin{tabularx}{\linewidth}{@{}lX@{}}
\toprule
Notation & Meaning\\
\midrule
$\mathcal{A},\ \pi$ & REST (Algorithm~\ref{alg:every-period}) and FOST (Algorithm~\ref{alg:lp-free}), respectively\\
$\mathbf s=(t,\mathbf b),\ I(\mathbf b)$ & Remaining customers, inventory and affordable products\\
$\mathbf A,\mathbf r,\mathbf v$ & Resource requirements, revenues and MNL attractions\\
$\mathbf y,\mathbf q,q_0$ & Assortment durations, purchase probabilities and no-purchase probability\\
$\phi,\ F_k,\ \delta_k(S)$ & Fluid value, bound at dual vertex $k$ and slack for assortment $S$\\
$\mathbf C,\boldsymbol\Sigma$ & Positive adjusted margins by vertex and covariance of $\boldsymbol\eta$\\
$\kappa,\bar\kappa$ & Fewest and most expected no-purchase periods among optimal solutions\\
$H(u,\mathbf F), Q_{\mathbf s}(u)$ & Gaussian minimum in expectation and its negative variance derivative\\
$W, W^{\mathrm{low}}$ & Gaussian benchmarks at $\kappa$ and $\bar\kappa$, respectively\\
$\tau,\phi_\tau$ & Per-sale adjustment and fluid value with adjusted revenues\\
$e_U,\Delta_S B$ & Bellman residual of $U$ and expected decrease of correction $B$\\
\bottomrule
\end{tabularx}
\end{table}
\section{Dual vertices, Gaussian smoothing, and covariance matching}
\label{app:network-identities}

We derive the Gaussian and dual identities behind the benchmark.
The case of two competing bounds illustrates the smoothing loss
and shows which errors remain after matching covariances.

\subsection{Gaussian averaging and the heat equation}
\label{subsec:gaussian-heat}

\begin{proof}[Proof of Lemma~\ref{lem:variance-monotonicity}]
Let $\boldsymbol\eta'$ be an independent copy of $\boldsymbol\eta$ in
\eqref{eq:H-variance-family}. Set
$\mathbf Y=\mathbf x+\sqrt{u_1}\,\mathbf C\boldsymbol\eta$ and
$\mathbf Z=\sqrt{u_2-u_1}\,\mathbf C\boldsymbol\eta'$.
By Gaussian addition, $\mathbf Y+\mathbf Z$ has the law of the
perturbed bounds at $u_2$. Since $\mathbb E[\mathbf Z\mid\mathbf Y]=\mathbf0$
and the minimum is concave, conditional Jensen's inequality gives
\[
 \mathbb E\!\left[\min_k(Y_k+Z_k)\mid\mathbf Y\right]
 \le \min_k\mathbb E[Y_k+Z_k\mid\mathbf Y]=\min_k Y_k .
\]
Taking expectations over $\mathbf Y$ gives the desired inequality
$H(u_2,\mathbf x)\le H(u_1,\mathbf x)$.
\end{proof}

\paragraph{Covariance matching gives the variance derivative.}
For a fixed state and a nonempty product set, define
$f(\mathbf z)=\min_k\{F_k+\mathbf c_k^\top\mathbf z\}$.
Since $\boldsymbol\Sigma=\diag(\mathbf v)+\mathbf v\mathbf v^\top$
is positive definite, $N(\mathbf0,u\boldsymbol\Sigma)$ has a
density $p_u$ for $u>0$. Differentiating this density with
respect to $u$ gives $\partial_up_u=\tfrac12\sum_{i,j}\Sigma_{ij}\partial_{ij}p_u$.
The function $f$ grows at most linearly and all density derivatives
have Gaussian tails. Differentiating the convolution
$G(u,\mathbf z)=\int f(\mathbf y)p_u(\mathbf y-\mathbf z)\,d\mathbf y$
therefore gives
\begin{equation}\label{eq:variance-derivative-convention}
 G(u,\mathbf z)=H(u,\mathbf F+\mathbf C\mathbf z),
 \qquad \partial_uG(u,\mathbf z)
  =\tfrac12\sum_{i,j\in I}\Sigma_{ij}\partial_{z_i z_j}G(u,\mathbf z).
\end{equation}
We take the second derivatives in product coordinates because
$\mathbf C\boldsymbol\Sigma\mathbf C^\top$ may be singular.
The argument requires no smoothness in individual bound offsets.
The same identity holds for any nonempty subset of the vertices.

\subsection{Dual prices and tight assortments}
\label{subsec:full-dual-coefficients}

Fix a reward vector $\mathbf w$, allowing negative entries. At prices
$(\boldsymbol\lambda,\theta)$, the adjusted margin on product $j$ is
$w_j-\boldsymbol\lambda^\top\mathbf a_j-\theta$. Divide each dual
constraint by $p_0(S)$ and maximize the resulting sum of weighted
margins over $S$. The assortment constraints reduce to
\begin{equation*}
 \sum_{j\in I}v_j(w_j-\boldsymbol\lambda^\top\mathbf a_j-\theta)^+
 \le\theta .
\end{equation*}
The maximizing sets include every product with positive margin,
exclude every product with negative margin, and may include any
zero-margin product. At a vertex $k$ this inequality must bind.
Otherwise $\theta_k>0$, and one could perturb $\theta_k$ in both
directions while keeping $\boldsymbol\lambda_k$ fixed, so $k$ would
not be a vertex. Evaluating the binding constraint at $k$ gives
\begin{equation}\label{eq:vertex-balance}
 \theta_k=\sum_{j\in I}v_j(w_j-\boldsymbol\lambda_k^\top\mathbf a_j-\theta_k)^+.
\end{equation}
In particular, for the revenue LP, the no-purchase change is
$-\theta_k=-\mathbf c_k^\top\mathbf v$ at every vertex.

Denote the adjusted margin of product $j$ at vertex $k$ by
$g_{kj}=w_j-\boldsymbol\lambda_k^\top\mathbf a_j-\theta_k$.
For any $S$, the dual constraint has slack
$\delta_k(S)=p_0(S)(\theta_k-\sum_{j\in S}v_jg_{kj})$. Substituting
\eqref{eq:vertex-balance} gives
\begin{equation}\label{eq:pol-slack-identity}
 \frac{\delta_k(S)}{p_0(S)}
 =\sum_{j\notin S}v_j(g_{kj})^+ + \sum_{j\in S}v_j(-g_{kj})^+.
\end{equation}
Since every summand is nonnegative and $v_j>0$, an assortment
is tight exactly when $g_{kj}\ge0$ on $S$ and $g_{kj}\le0$ outside $S$.
For the revenue LP this shows that $X_k=\mathbf c_k^\top\boldsymbol\xi_J$
under a tight assortment and that $c_{kj}=0$ for every excluded product.

\subsection{Gaussian smoothing of two affine functions}
\label{subsec:two-face}

Suppose the Gaussian minimum has two bounds. At the fixed state
$\mathbf s$, abbreviate their values as $F_k$ and $F_{k'}$. The
difference between their Gaussian shocks has variance $u\sigma^2$, where
\[
 \sigma^2=(\mathbf c_k-\mathbf c_{k'})^\top\boldsymbol\Sigma
                         (\mathbf c_k-\mathbf c_{k'}).
\]
For $u>0$ and $\sigma>0$, let
$\chi=(F_{k'}-F_k)/(\sigma\sqrt u)$ be the gap between the bounds in
standard deviations. The perturbed bound at $k$ is smaller with
probability $\Phi(\chi)$, where $\Phi$ and $\varphi$ are the standard
normal distribution function and density. Integrating over the two
possible minimizing vertices yields
\begin{equation*}
 H(u,\mathbf F)=F_k\Phi(\chi)+F_{k'}\Phi(-\chi)
                         -\sigma\sqrt u\,\varphi(\chi).
\end{equation*}
Differentiating this expression with respect to $u$ gives
$\partial_uH(u,\mathbf F)=-\sigma\varphi(\chi)/(2\sqrt u)$.
For $\sigma>0$, the sensitivity $Q_{\mathbf s}(u)=-\partial_u H(u,\mathbf F)$
is proportional to $u^{-1/2}$ when both bounds bind. For fixed $u$ it decreases
as $|F_k-F_{k'}|$ increases. For $\sigma=0$ the shocks coincide and
have mean zero, so $H(u,\mathbf F)=\min\{F_k,F_{k'}\}$ for every $u$.

When both bounds bind, the correction is
\begin{equation*}
 F_k(\mathbf s)=F_{k'}(\mathbf s)=\phi(\mathbf s)
 \quad\Longrightarrow\quad
 W(\mathbf s)=\phi(\mathbf s)-\sigma\sqrt{\kappa(\mathbf s)/(2\pi)} .
\end{equation*}

\subsection{Higher moments after covariance matching}
\label{subsec:gaussian-insight}

For a minimum restricted to vertices tight for $S$, $A_S=K=0$.
Even if $\mathbb E_S h_J=p_0(S)$, the change in variance $h_J$
can be correlated with $\boldsymbol\xi_J$. The Taylor remainder in
Appendix~\ref{app:upper} must therefore include the mixed derivative.
Lemma~\ref{lem:heat}, bounded one-period changes, and
$\underline p\,t\le\kappa\le t$ give the derivative orders
\[
 \nabla_{\mathbf z}\partial_u G=O(t^{-1}),\qquad
 D_{\mathbf z}^3G=O(t^{-1}),\qquad
 \partial_u^2G=O(t^{-3/2}).
\]
Summing either of the first two uniform bounds over the horizon
gives a harmonic sum. Appendices~\ref{app:upper}
and~\ref{subsec:pol-residual} control those terms by bounded
corrections and account for vertices outside the tight set.

\subsection{Variance comparisons under Markov chain choice}
\label{subsec:choice-model}
\label{rem:choice-model}

Under Markov chain choice, two revenue-optimal solutions with the
same expected sales can minimize different variances.

Suppose two goods sell for one dollar per unit, singly or in packs
of two. A customer selects either good with equal probability and
buys a single if offered. Otherwise the customer moves to the pack
of that good with probability $1/2$ and exits with probability $1/2$,
buying the pack only if offered. Each single also uses one unit of a
shared resource. Set both goods' stocks $b_1,b_2$ and the shared
stock to $t/2$. Expected unit sales of each good are at most $1/2$
per period, so $t$, $b_1+t/2$ and $b_2+t/2$ all bound revenue.
Offering both packs and just one of the singles throughout attains
all three bounds in the fluid LP, whichever single the seller chooses.

Every revenue optimum must sell $1/2$ unit of each good in expectation
under every assortment it uses. The change in $t-(b_i+t/2)$ equals units
sold of good $i$ minus $1/2$. Its variance is $1/4$ with the single
and $3/4$ with the pack alone. Each solution minimizes a different
variance. Both maximize expected purchases at $3t/4$, since at most
$t/2$ of the $t$ units can sell as singles in the fluid LP. Minimizing
both variances would require offering both singles throughout, using
$t$ units of the shared resource in expectation, twice its capacity.

\section{The sales tie-break and examples of policy regret}\label{app:lexicographic}

The examples in this appendix separate the cost of selecting a fluid
solution from the cost of sampling its offers. We first show that a
single adjustment per sale can resolve ties in the desired direction
at every state without sacrificing fluid revenue.

\begin{lemma}[Uniform lexicographic perturbation]\label{lem:perturbation}
There exists $\zeta>0$ depending only on the model such that for
every product set, every state and $0<|z|\le2\zeta$, maximizing
$\sum_S\{R(S)+z[1-p_0(S)]\}y_S$ in \eqref{eq:assortment-lp}
selects exactly the revenue optima with maximum sales for $z>0$
and minimum sales for $z<0$. Write $\phi_z$ for the adjusted
value and $\phi_0=\phi$. The expected number of periods without
a purchase under the selected solution satisfies
\begin{equation}\label{eq:clock-bounds}
 \underline p\,t\le\kappa_z=t-(\phi_z-\phi)/z\le t,\qquad
 \underline p=(1+\textstyle\sum_{j=1}^m v_j)^{-1}>0.
\end{equation}
For fixed $I$ and $z$, $\phi_z$ and $\kappa_z$ are continuous,
piecewise linear functions of the state. Their one-step changes
are bounded uniformly over states, product sets and these perturbations.
\end{lemma}

Lemma~\ref{lem:perturbation} allows us to use the same bonus or
penalty throughout the selling horizon, even as products become
unavailable. REST
optimizes sales in a separate LP when needed, so the seller need
not compute $\zeta$.

\begin{proof}
Changing inventory or time changes only the right-hand side of
the LP. After adding resource slacks, each edge direction lies in
the one-dimensional nullspace obtained by fixing the coordinates
that vanish along the edge. Thus for each $I$ only finitely many
unit edge directions are possible across all states.

Let $\mathbf c_{\mathrm{rev}}$ and $\mathbf c_{\mathrm{sale}}$ denote
the revenue and sales objectives, both zero on slacks. Choose
$\zeta>0$ small enough that
\[
 2\zeta\,|\mathbf c_{\mathrm{sale}}^\top\mathbf g|
 < |\mathbf c_{\mathrm{rev}}^\top\mathbf g|
 \quad\text{whenever }\mathbf c_{\mathrm{rev}}^\top\mathbf g\ne0
\]
for every such direction $\mathbf g$ and all finitely many $I$.
Any vertex below maximum revenue has an incident edge that improves
revenue, since the edge directions generate the tangent cone.
The perturbation preserves this improvement, so every
adjusted-optimal vertex maximizes revenue. The feasible polytope is
bounded by time and inventories, so all adjusted optima lie on the
revenue-optimal face. There the sign of $z$ ranks solutions by sales.

The selected solution has $(\phi_z-\phi)/z$ expected sales, hence
$\kappa_z$ expected no-purchases. The bounds in \eqref{eq:clock-bounds}
follow because every assortment satisfies $p_0(S)\ge\underline p$. For each sign the count is independent
of $|z|$, so it suffices to compute it at $z=\pm\zeta$. Each of
$\phi,\phi_{\zeta},\phi_{-\zeta}$ is a finite minimum of linear
functions by \eqref{eq:finite-envelope}. Thus $\kappa_z$ and
$\phi_z=\phi+z(t-\kappa_z)$ are piecewise linear and uniformly
Lipschitz. One-step state changes belong to the finite set
$\{(-1,-\mathbf a_j):0\le j\le m\}$.
\end{proof}

\subsection{Square-root regret for PAC when all initial optima agree on sales}
\label{subsec:unique-degenerate-example}

In the two degenerate instances below, all initial optimal solutions
agree on sales. Proposition~\ref{prop:variance-range} therefore
guarantees constant regret for RABBI and RABBI-T. Near the
initial inventory ratios, the optimal solutions also agree on expected
resource use. In these instances that fixes the law of the PAC
inventory process, so one calculation gives square-root regret
for every selection of optimal solutions.

\paragraph{A unique initial solution.}
Products $P,L_1,L_2$ have unit attractions, unit resource requirements
and revenues $2,3/2,3/2$, respectively. The seller starts with $b_0=n$ units of inventory
for a horizon of $T=2n$ periods.
For sales rate $s$, \eqref{eq:probability-lp} gives $s\le3/4$ and
$q_P\le\min\{s,1-s\}$. Mixing $\{P\}$ with the empty set below
$s=1/2$ and with the full assortment above $s=1/2$ attains the
bound on $q_P$. The resulting revenue rate $3s/2+q_P/2$ increases
strictly in $s$. Thus every optimum has $s=\min\{b/t,3/4\}$ and
\[
 \phi(t,b)=\min\{2b,\ b+t/2,\ 5t/4\}.
\]
Initially $q_P=s=1/2$, so only the solution offering $P$ alone is
optimal. Several solutions can be optimal after just one customer. If the customer
buys nothing, $t=T-1$ and $b=(t+1)/2$. For $t\ge3$, allocating
$t-3$ periods to $\{P\}$ and three to $\{P,L_i\}$ attains $b+t/2$
for either $i=1$ or $2$.

\paragraph{Multiple initial solutions with equal sales.}
\label{par:equal-sales-pac}
Consider products $A_1,A_2,P,L$, in that order, with
\[
 \mathbf A=\begin{pmatrix}1&1&1&1\\1&1&0&0\end{pmatrix},\qquad
 \mathbf r=(3,3,2,3/2)^\top,\qquad
 \mathbf v=(1,1,1,1)^\top .
\]
For a horizon of $T=3n$ periods, take $\mathbf b_0=(2n,n)^\top$
as the initial inventory and write $\mathbf b=(b,c)^\top$ for
the remaining stocks. Let $s$ be total sales
per period and $h=q_{A_1}+q_{A_2}$ the rate of sales using the
second resource. Since $q_P\le1-s$, the revenue rate satisfies
\[
 2s+h-\tfrac12 q_L
 \le 2s+h-\tfrac12(2s-h-1)^+ .
\]
The bound increases strictly in both $s$ and $h$. Near the initial
ratios $(2/3,1/3)$ it is attainable at $s=b/t$, $h=c/t$.
To attain the bound, set $q_{A_1}=q_{A_2}=h/2$, $q_L=(2s-h-1)^+$ and
$q_P=\min\{s-h,1-s\}$. At the initial ratios $h/2=1/6$ and
$q_L=0$, both strictly below $1-s$. These inequalities and
$q_P>0$ persist locally, giving feasibility in \eqref{eq:probability-lp}.
Thus every optimal solution exhausts both budgets locally and
\[
 \phi(t,\mathbf b)=\min\{2b+c,\ b+3c/2+t/2\}.
\]
Initially, either $\{P,A_1\}$ or $\{P,A_2\}$ used throughout earns
$5n$. Every optimum has $2n$ expected sales.

\paragraph{The online optimum in both instances.}
In the first instance set $c=0$ and omit the second resource price.
In both instances the initial optimal dual prices satisfy
\[
 \lambda_1=2-2\theta,\qquad \lambda_2=1+\theta
 \ \text{(when present)},\qquad 0\le\theta\le1/2.
\]
Indeed, $\{P\}$ is tight in both cases. In the second instance,
an optimal solution uses $\{P\}$ one-third of the time and
$\{P,A_1,A_2\}$ otherwise. Tightness of $\{P\}$ and, when present,
$\{P,A_1\}$ determines the resource prices. The constraint for
$\{P,L_i\}$ or $\{P,L\}$ gives $\theta\le1/2$. Conversely, after
charging for resources and time the margin is $\theta$ on $P$ and
nonpositive elsewhere. These prices are feasible and give the
initial fluid value. The endpoints are distinct optimal vertices,
so every optimal basis is degenerate. A positive basic solution
would determine a unique dual optimum by complementary slackness.

In both instances the variance coefficient is $\kappa=n$.
The two endpoint coefficient vectors
are $\mathbf0$ and $\mathbf e_P/2$, where $\mathbf e_P$ is the unit
vector for $P$. Since $\Sigma_{PP}=2$, the shock difference has
standard deviation $\sqrt{2n}/2$. Equation~\eqref{eq:ray-fluid} gives
\begin{equation}\label{eq:unique-degenerate-online}
 \phi(T,\mathbf b_0)-V_T^*(\mathbf b_0)
 =\frac{\sqrt{2n}}{2\sqrt{2\pi}}+O(1).
\end{equation}

\paragraph{The cost of sampling under PAC.}
Writing $G=2b-c-t$, we can express the fluid value near either
initial ratio as
$2b+c-G^+/2$. Under any optimal solution PAC consumes $b/t$ and $c/t$
units in expectation. Thus no purchase, a sale using only the first
resource and a sale using both resources have respective probabilities
\[
 \frac{t-b}{t},\qquad \frac{b-c}{t},\qquad \frac ct .
\]
The corresponding changes in $G$ are $+1,-1,0$, respectively. Since $G$ is integral,
the active affine bound can change strictly only when the two bounds coincide at
$G=0$, provided all successor states stay in the neighborhood.
Every assortment that PAC offers is tight at the current optimal prices.
By \eqref{eq:repricing}, the mean fluid residual therefore vanishes
away from zero. At zero, taking $2b+c$ as the current bound gives
a residual equal to half the probability of a $+1$ step.

To count these steps from zero, permute $n$ plus signs, $n$ minus
signs and $T-2n$ zeros uniformly at random. Reading the symbols
as changes in $G$ leaves counts $t-b,b-c,c$ with $t$ periods left.
Thus $G$ is the number of remaining minus signs less the number of
remaining plus signs. Sampling without replacement
therefore gives exactly the PAC transition probabilities. Conditional
on each symbol, draw the offer and purchase from their joint PAC
law given that outcome and the history. This preserves the policy's
law under history-dependent selections.

Stop the coupling when the inventory ratios leave a smaller fixed
neighborhood of their initial values or $N$ periods remain.
Choose $N$ large enough that before stopping all products are
available and every successor stays in the larger neighborhood.
The remaining counts in the full ordering are hypergeometric.
By Hoeffding's inequality for sampling without replacement, the
probability of an exit with $t>N$ periods left is at most $Ce^{-dt}$
for some $C,d>0$. The expected remaining time at the stop is at most
$N+\sum_{t>N}Ct e^{-dt}=O(1)$. Hence extending the step count to
the full ordering and omitting the PAC residuals after stopping
each cost $O(1)$ in expectation, by Lemma~\ref{prop:clock-control}.

Deleting the zeros preserves the count and leaves a uniform ordering
of $n$ signs of each type. With $2i$ signs left, $G=0$ precisely
when $i$ of each remain. Then the next sign is positive with
probability $1/2$. Summing the residuals by \eqref{eq:overview-telescope}
gives
\[
 \phi(T,\mathbf b_0)-V_T^{\mathrm{PAC}}(\mathbf b_0)
 =\frac14\sum_{i=1}^n
   \frac{\binom{2i}{i}\binom{2n-2i}{n-i}}{\binom{2n}{n}}+O(1)
 =\frac{4^n}{4\binom{2n}{n}}+O(1).
\]
Including $i=0$ adds a constant and makes the numerator sum the
coefficient of $z^n$ in $[(1-4z)^{-1/2}]^2$.
Stirling's formula and \eqref{eq:unique-degenerate-online} yield
\begin{align*}
 V_{2n}^*(n)-V_{2n}^{\mathrm{PAC}}(n)
 &=\frac{\pi-2}{4\sqrt{2\pi}}\sqrt{2n}+O(1),\\
 V_{3n}^*(\mathbf b_0)-V_{3n}^{\mathrm{PAC}}(\mathbf b_0)
 &=\frac{\pi-2}{4\sqrt{2\pi}}\sqrt{2n}+O(1)
 \qquad\bigl(\mathbf b_0=(2n,n)^\top\bigr).
\end{align*}

\subsection{Square-root regret from minimizing expected purchases}
\label{subsec:binary-regret-upper}

We first prove the result for the data passes in Section~\ref{sec:intro}.
We then show that the same mechanism applies to the two-resource
network in Example~\ref{ex:bundle}.

\begin{proof}[Proof of Proposition~\ref{prop:multiple-plan-regret}]
At $b=t=T$, both the 2~GB pass alone and the full assortment earn
one dollar per period and use one GB on average. Either assortment can
therefore fill the entire horizon in an optimal solution. Pricing
inventory at one dollar per GB or time at one dollar per period
gives two distinct optimal dual solutions, so the LP is degenerate.

For even $T$, inventory stays even under the minimum-sales solution.
Couple each traveler with an independent potential purchase of the
2~GB pass with probability $1/2$. Ignoring these purchases on empty
offers can only reduce revenue. Offering both passes until fewer
than two GB remain, on the other hand, earns at least the capped
demand for both passes less one dollar. By Section~\ref{sec:intro},
\[
 \begin{aligned}
 V_T^*(T)-V_T^\nu(T)
 &\ge \mathbb E\min\{T,X_{\{1,2\}}\}
       -\mathbb E\min\{T,X_{\{1\}}\}-1\\
 &= \left(\frac1{\sqrt{2\pi}}-\frac1{\sqrt{3\pi}}\right)\sqrt T+O(1).
 \end{aligned}
\]

To bound the loss from above, let $R_k$ be revenue after $k$ periods,
$N_k$ the number of nonempty offers, and $I_k=k-N_k$ the number of
empty offers. Then $M_k=R_k-N_k$ is a martingale whose increments
are equally likely to be $1$ or $-1$ on a nonempty offer and zero
otherwise. Thus $\mathbb E M_T^2=\mathbb E N_T\le T$.

All three policies offer the 2~GB pass with certainty whenever
remaining inventory covers the remaining periods. An empty offer
in period $k+1$ thus requires $T-R_k<T-k$, or $I_k<M_k$. By
integrality, each increase in $I_k$ leaves $I_{k+1}\le M_k$.
Doob's $L^2$ inequality gives
\[
 V_T^*(T)-V_T^\nu(T)
 \le T-\mathbb E R_T=\mathbb E I_T
 \le\mathbb E\max_{0\le k\le T}|M_k|
 \le2\sqrt{\mathbb E M_T^2}\le2\sqrt T .
\]
Together the two bounds establish the claim for all three policies.
\end{proof}

\paragraph{Extension to binary resource requirements.}
Let product~1 bundle the two resources and products~2 and~3 sell
them separately. For even $T$ take $\mathbf b_0=(T/2,T/2)^\top$ and
\[
 \mathbf A=\begin{pmatrix}1&1&0\\1&0&1\end{pmatrix},\qquad
 \mathbf r=(2,1,1)^\top,\qquad
 \mathbf v=(1,1,1)^\top.
\]

To check the scope of the comparison, consider the overlap
conditions of \citet{vera2026erratum}. Expected use
changes from $(1/2,1/2)^\top$ under $\{1\}$ to
$(2/3,1/3)^\top$ under $\{1,2\}$. The two resources move in
opposite directions, precluding the common direction of almost
sure dominance in their Eq.~(4). Equal expected use under $\{1\}$
and the full assortment violates the strict ordering in their
Eq.~(5).

\paragraph{A common minimum-sales solution.}
Any assortment containing the bundle earns one dollar in expectation.
Other assortments earn at most $2/3$. Each sale earns the number of
units consumed, so fluid revenue cannot exceed time or total stock.
At equal integer stocks $\mathbf b=(b,b)^\top$, choose the solution
with weights
\begin{equation}\label{eq:binary-bad-allocation}
 \alpha_{\{1\}}=\min\{2b/t,1\},\qquad
 \alpha_\varnothing=1-\alpha_{\{1\}},
 \qquad \alpha_S=0\quad(S\notin\{\varnothing,\{1\}\}).
\end{equation}
It earns $\min\{2b,t\}$ and minimizes sales among revenue optima
because each purchase earns the maximum of two dollars.

Initially the bundle alone and the full assortment both attain $T$,
with sales rates $1/2$ and $3/4$. Every optimal solution exhausts both
budgets and uses only assortments earning one dollar in expectation.
On the positive columns the time row thus equals the sum of the
resource rows. Their rank is at most two, below the standard-form
rank of three, so every optimal basis is degenerate.

Under \eqref{eq:binary-bad-allocation} each of the three rules can
offer only the bundle or nothing. At equal weights, favor the bundle. Stocks remain equal and the selection stays feasible
and optimal. Whenever $2b\ge t\ge1$, all three rules offer the
bundle with certainty since its full duration $t$ meets the threshold.

\paragraph{A lower bound from balancing stocks.}
An alternative policy offers the bundle and the individual product
using the more abundant resource, choosing either at equal stocks.
It offers the last unit alone and stops at zero. Starting from
equal stocks, a bundle sale preserves the difference and an individual
sale reduces it or moves equal stocks one unit apart. The stocks thus remain within one
unit, so the two-product assortment is feasible whenever at least two
units remain.

Couple potential revenues under this policy to independent $X_k$
uniform on $\{0,1,2\}$. It realizes these draws until total stock
falls below two, at which point it has earned at least $T-1$.
For a rule $\nu$ using \eqref{eq:binary-bad-allocation}, assign
independent Bernoulli$(1/2)$ draws to all periods and ignore the
draws on empty offers. With $D_T=\sum_{k=1}^T X_k$, we have
\begin{equation}\label{eq:binary-policy-comparison}
 \begin{aligned}
 V_T^{\nu}(\mathbf b_0)
  &\le\mathbb E\min\{T,2\operatorname{Bin}(T,1/2)\},\\
 V_T^*(\mathbf b_0)
  &\ge\mathbb E\min\{T,D_T\}-1.
 \end{aligned}
\end{equation}
Both potential revenue streams have mean one per period. Adding
the individual product lowers the variance from one to $2/3$.
For either total $Y$, the difference between the fluid value $T$
and expected capped revenue is
$T-\mathbb E\min\{T,Y\}=\mathbb E[(T-Y)^+]$.
We apply the central limit theorem to $(Y-T)/\sqrt T$.
Bounded second moments ensure uniform integrability, so the
expected negative parts converge as well. Evaluating the expected
negative parts of the two limiting normal variables gives
\begin{equation}\label{eq:binary-clt-revenue-loss}
 \begin{aligned}
 \mathbb E\min\{T,2\operatorname{Bin}(T,1/2)\}
   &=T-\sqrt{T/(2\pi)}+o(\sqrt T),\\
 \mathbb E\min\{T,D_T\}
   &=T-\sqrt{T/(3\pi)}+o(\sqrt T).
 \end{aligned}
\end{equation}
Combining \eqref{eq:binary-policy-comparison} and
\eqref{eq:binary-clt-revenue-loss} gives
\begin{equation*}
 \liminf_{\substack{T\to\infty\\T\text{ even}}}
 \frac{V_T^*(\mathbf b_0)-V_T^{\nu}(\mathbf b_0)}{\sqrt T}
 \ge\frac1{\sqrt{2\pi}}-\frac1{\sqrt{3\pi}}>0.
\end{equation*}

For the upper bound, identify total stock $2b$ with the remaining
GB in the data pass example. Under
\eqref{eq:binary-bad-allocation}, the bundle has the same weight as
the 2~GB pass and a sale has the same probability, revenue, and
effect on total stock. Each policy therefore has the same revenue
distribution in the two instances. The bound
$T-\mathbb E R_T\le 2\sqrt T$ from the proof of
Proposition~\ref{prop:multiple-plan-regret} applies unchanged.

\subsection{Optimal revenue and policy regret in the one-resource instance}
\label{subsec:second-lp-counterexample}

\paragraph{Optimal online revenue in the data pass example.}
Let $D_t$ be the sum of $t$ independent potential revenues from
offering both products, each uniform on $\{0,1,2\}$.
We cap this sum at the available stock and write
$U_t(b)=\mathbb E\min\{b,D_t\}$ for its expectation.
For fixed future revenue $s$, the function $f(d)=\min\{b,d+s\}$
is nondecreasing and concave in current revenue $d$.
Since $2f(1)\ge f(0)+f(2)$, offering both products gives at least
as large an expected $f(d)$ as product~1 alone. Its revenue also
stochastically dominates that from product~2 alone or nothing.
Averaging over $s=D_{t-1}$ gives
$\mathbb E_S[r_J+U_{t-1}(b-r_J)]\le U_t(b)$ for every feasible $S$.
Since $U_0=0$, induction in \eqref{eq:bellman} gives $V_t^*(b)\le U_t(b)$.

Starting with $b=T\ge2$, offer both products while at least two
units remain and product~2 alone at one unit. This policy realizes
the draws in $D_T$ until inventory falls below two, by which time
it has earned at least $T-1$. Combining this policy's guarantee
with the upper bound gives
\[
 U_T(T)-1\le V_T^*(T)\le U_T(T),\qquad
 U_T(T)=T-\tfrac12\mathbb E|D_T-T|.
\]
To evaluate this loss to constant accuracy, condition on the number
$N\sim\operatorname{Bin}(T,2/3)$ of nonzero steps in $D_T-T$.
The nonzero steps form a simple symmetric random walk. For $n\ge1$
the binomial formula and Stirling's approximation give
\[
 \mathbb E[|D_T-T|\mid N=n]
 = n\,2^{1-n}\binom{n-1}{\lfloor(n-1)/2\rfloor}
 = \sqrt{2n/\pi}+O(1).
\]
Since $\mathbb E|\sqrt N-\sqrt{\mathbb E N}|\le
\sqrt{\Var(N)/\mathbb E N}=1/\sqrt3$, averaging gives
$V_T^*(T)=T-\sqrt{T/(3\pi)}+O(1)$, proving
\eqref{eq:lower-sales-benchmark-gap}.

The same calculation gives the expected unsold data in
Section~\ref{sec:intro}. Offering both passes leaves
$\tfrac12\mathbb E|D_T-T|=\sqrt{T/(3\pi)}+O(1)$ GB unsold in
expectation. If every traveler is offered only the 2~GB pass, each
traveler moves the walk by $\pm1$, so $N=T$ and expected unsold data
is $\sqrt{T/(2\pi)}+O(1)$. Both values equal
$\sqrt{T\Var(D_S)/(2\pi)}+O(1)$.

\paragraph{The minimum-sales policy.}
For $b\ge2$, assigning weight $\min\{b/t,1\}$ to $\{1\}$ and the
rest to the empty set earns $\min\{b,t\}$ with the fewest sales,
as each purchase earns two dollars. At $b=1$ only product~2 is
available. For RABBI or RABBI-T with this selection at every
state, Proposition~\ref{prop:policy} and
\eqref{eq:lower-sales-benchmark-gap} give
\[
 V_T^*(T)-V_T^\nu(T)
 =\left(\frac1{\sqrt{2\pi}}-\frac1{\sqrt{3\pi}}\right)\sqrt T+O(1).
\]

\subsection{A direct update of assortment shares can fail}
\label{app:lp-free-means}

Consider the data pass example with even $T$ and $b_0=T$.
Apply the single-type update of \citet[Algorithm 1]{li2026firstorder}
using mean revenues and resource requirements for the three actions
$\{1\},\{2\},\{1,2\}$, in that order. Start their shares at zero,
assign the residual share to the empty assortment and choose a largest
share, favoring the earliest nonempty action among tied nonempty actions.
We show that the regret of this adaptation is at least
\[
 \left(\frac1{\sqrt{2\pi}}-\frac1{\sqrt{3\pi}}\right)\sqrt T-O(1).
\]

Both the mean revenue vector and the mean consumption vector equal
$\mathbf w=(1,1/2,1)^\top$. Until fewer than two units remain,
the revenue and penalty terms of the update are both proportional to
$\mathbf w$. The update therefore projects $\mathbf y+\lambda\mathbf w$
onto $\{\mathbf y\ge\mathbf0:\mathbf1^\top\mathbf y\le1\}$ for a scalar
$\lambda$ of either sign. The projection subtracts a common
$\theta\ge0$ and takes positive parts, by the optimality conditions.
Hence $y_1=y_3$ and $y_2\le y_1/2$ are preserved, since
\[
 [y_2+\lambda/2-\theta]_+
 \le\tfrac12[y_1+\lambda-2\theta]_+
 \le\tfrac12[y_1+\lambda-\theta]_+ .
\]
Only $\{1\}$ or the empty assortment can be selected. Stock remains even
and the seller never offers the 1~GB pass. Coupling with one potential
two-unit purchase of probability $1/2$ per period bounds expected
revenue above by $\mathbb E\min\{T,2\operatorname{Bin}(T,1/2)\}$.
The two estimates in Appendix~\ref{subsec:second-lp-counterexample}
give the claimed lower bound. The argument concerns this particular
use of mean outcomes and this tie-breaking rule.

\section{Bounding optimal online revenue from above}\label{app:upper}

We prove the one-period comparison used in Section~\ref{sec:upper}.
We first separate the effect of revising the fluid solution from the
effect of offering a product with a negative margin or omitting
one with a positive margin. A single Taylor expansion then controls
both the residual of $W$ and the change in its sensitivity to variance.

\subsection{The variance coefficient and the one-period residual}
\label{subsec:upper-residual-ec}

We keep the product set $I$ fixed throughout this appendix. At $\mathbf s=(t,\mathbf b)$,
take an affordable $S\subseteq I\cap I(\mathbf b)$ and write
$p_j=p_j(S)$, $\mathbf s_j=(t-1,\mathbf b-\mathbf a_j)$,
$\kappa=\kappa(\mathbf s)$, $h_j=\kappa-\kappa(\mathbf s_j)$
and $\bar h=\sum_jp_jh_j$. We sum over outcomes in $S\cup\{0\}$ and use the adjusted reward
$r_J+z\mathbf1_{\{J\ne0\}}$ when computing the residual of $\phi_z$.
The next lemma explains why the expected decrease in $\kappa$
can differ from the probability of no purchase.

\begin{lemma}[Change in the variance coefficient]\label{prop:clock-control}
For every affordable $S$, $t\ge1$ and $|z|\le2\zeta$,
$0\le e_{\phi_z}\le C_{\mathrm{fl}}$ for a model constant $C_{\mathrm{fl}}$.
The difference between the two fluid residuals determines the
expected change in the variance coefficient through the identity
\begin{equation}\label{eq:main-clock-identity}
 \mathbb E_Sh_J-p_0(S)=\frac{e_\phi-e_{\phi_\zeta}}{\zeta}.
\end{equation}
\end{lemma}

By Lemma~\ref{prop:clock-control}, the leading variance terms
in the Bellman expansion cancel whenever the two fluid residuals
agree. Since $e_{\phi_\zeta}\ge0$, the expected decrease in
$\kappa$ can exceed $p_0(S)$ by at most $e_\phi/\zeta$.

\begin{proof}
The slack decomposition \eqref{eq:repricing} applies to the adjusted
rewards and implies $e_{\phi_z}\ge0$ even if some rewards are negative.
Bounded rewards and the uniform bound on one-period changes
in Lemma~\ref{lem:perturbation} give the upper bound.
Subtracting \eqref{eq:clock} at consecutive states gives
\[
 \zeta(1-\bar h)=e_{\phi_\zeta}-e_\phi+\zeta(1-p_0),
\]
which proves \eqref{eq:main-clock-identity}.
\end{proof}

\parhead{Extending the covariance calculation to every assortment.}
Since the residual vanishes for the empty product set, we consider
$1\le n=|I|\le m$ and $t>1$. The $h_j$ are uniformly bounded by
Lemma~\ref{lem:perturbation}. With all dual vertices included, set
\[
 f_{\mathbf s}(\mathbf z)=\min_k\{F_k(\mathbf s)+\mathbf c_k^\top\mathbf z\},
 \qquad G(u,\mathbf z)=\mathbb E f_{\mathbf s}(\mathbf z+\sqrt u\,\boldsymbol\eta),
 \qquad Q_{\mathbf s}(u)=-\partial_u G(u,\mathbf0).
\]
Evaluating these functions at zero shift gives
$f_{\mathbf s}(\mathbf0)=\phi(\mathbf s)$ and
$G(\kappa,\mathbf0)=W(\mathbf s)$. We compare each outcome with
the shift $\boldsymbol\xi_j=\mathbf e_j$ for $j\in I$ or
$\boldsymbol\xi_0=-\mathbf v$ for no purchase.

First, replacing each purchase increment by its positive part
raises some bounds, since
\begin{equation}\label{eq:upper-dual-slack}
 r_j+F_k(\mathbf s_j)=F_k(\mathbf s)+c_{kj}
              -(\boldsymbol\lambda_k^\top\mathbf a_j+\theta_k-r_j)^+ .
\end{equation}
For a no-purchase outcome, the shift reproduces the exact increment
$\mathbf c_k^\top(-\mathbf v)=-\theta_k$.
Thus the difference
\[
 \mathcal L_j(\mathbf z)=f_{\mathbf s}(\mathbf z+\boldsymbol\xi_j)
          -r_j-f_{\mathbf s_j}(\mathbf z)
\]
vanishes for $j=0$ and otherwise lies between zero and
$\max_k(\boldsymbol\lambda_k^\top\mathbf a_j+\theta_k-r_j)^+$.
We denote the expected discrepancy under the Gaussian perturbation
by $K_j(u)=\mathbb E\mathcal L_j(\sqrt u\,\boldsymbol\eta)$.
For $\alpha\ge1$ and $u$ near $\alpha\kappa$ define
\begin{align}
 K^\alpha(u)&=\sum_jp_jK_j(u-\alpha h_j),\notag\\
 R^\alpha(u)&=G(u,\mathbf0)-
      \sum_jp_jG(u-\alpha h_j,\boldsymbol\xi_j)+K^\alpha(u).
 \label{eq:upper-aux-residual}
\end{align}
These variances are positive since $\kappa-h_j\ge\underline p(t-1)$.
At $\alpha=1$, the term $K=K^1(\kappa)$ restores the actual
purchase increments, giving $R^1(\kappa)=e_W$. We also need
$\alpha=\beta>1$ so that the next variance at $u=\beta\kappa$
equals $\beta\kappa(\mathbf s_j)$ for each $j$.

Second, complete the set of product shifts by including each
omitted product at the current variance. Their contribution is
\begin{equation*}
 A_S(u)=p_0\sum_{j\in I\setminus S}v_j
                [G(u,\mathbf e_j)-G(u,\mathbf0)]\ge0 ,
\end{equation*}
where the inequality follows from $\mathbf C\mathbf e_j\ge\mathbf0$.
Set $\mu_0=p_0$, $\mu_j=p_0v_j$ for $j\in I$, and let
$d_j=\alpha h_j$ on $S\cup\{0\}$ and $d_j=0$ on $I\setminus S$.
The resulting weights need not sum to one because each added
shift enters through a difference. Combining the original and
added shifts in a single sum gives
\[
 R^\alpha(u)-K^\alpha(u)-A_S(u)
 =\sum_{j\in I\cup\{0\}}\mu_j
     [G(u,\mathbf0)-G(u-d_j,\boldsymbol\xi_j)].
\]

Write $\mathcal R_u(d,\mathbf x)$ for the remainder defined by
\[
 G(u-d,\mathbf x)
 =G-d\partial_uG+\mathbf x^\top\nabla_{\mathbf z}G
    +\tfrac12\mathbf x^\top(\nabla_{\mathbf z}^2G)\mathbf x
    +\mathcal R_u(d,\mathbf x),
\]
where unmarked derivatives are evaluated at $(u,\mathbf0)$.
We collect the weighted remainders in
$E_\alpha(u)=-\sum_{j\in I\cup\{0\}}\mu_j
\mathcal R_u(d_j,\boldsymbol\xi_j)$ and write $E=E_1(\kappa)$.
We now separate the effect of changing the variance coefficient
from the effects of omitting or including individual products.

\begin{lemma}[One-period decomposition]\label{prop:residual-expansion}
For $t>1$, every affordable assortment $S$, and $u$ near $\alpha\kappa$,
\begin{equation}\label{eq:upper-expansion}
 R^\alpha(u)=A_S(u)+K^\alpha(u)
             -(\alpha\bar h-p_0)Q_{\mathbf s}(u)+E_\alpha(u).
\end{equation}
In particular, the Bellman residual $e_W$ satisfies
\eqref{eq:main-W-expansion} with $A_S(\kappa),K\ge0$.
\end{lemma}

Lemma~\ref{prop:residual-expansion} lets us discard $A_S(\kappa)$
and $K$ when bounding $e_W$ from below. Only the variance
discrepancy and the Taylor remainder can cause the benchmark
to understate the value of an offer.

\begin{proof}
Summing over $I\cup\{0\}$ gives
\[
 \sum_j\mu_j\boldsymbol\xi_j=\mathbf0,\qquad
 \sum_j\mu_j\boldsymbol\xi_j\boldsymbol\xi_j^\top=p_0\boldsymbol\Sigma,
 \qquad\sum_j\mu_jd_j=\alpha\bar h.
\]
Thus the linear term in the shift vanishes. By
\eqref{eq:variance-derivative-convention}, the quadratic term
sums to $p_0\partial_uG$. Substituting in the difference above
gives \eqref{eq:upper-expansion}. Setting $(\alpha,u)=(1,\kappa)$
and using Lemma~\ref{prop:clock-control} gives \eqref{eq:main-W-expansion}.
\end{proof}

\subsection{Uniform bounds for the two corrections}
\label{subsec:upper-corrections-ec}

The two corrections use the smoothing loss $D=\phi-W$ and the
sensitivity $\mathcal Q=Q_{\mathbf s}(\beta\kappa)$. For $t\ge1$ put
\[
 B_1=a_1D/\sqrt t,\qquad B_2=a_2\sqrt t\,\mathcal Q,\qquad
 \widetilde W=W+B_1+B_2 ,
\]
and set all three to zero at $t=0$. We choose the correction
weights so that the negative part of the residual is summable
over the selling horizon.

\begin{lemma}[Bounded upper corrections]\label{prop:upper-corrections}
There exist $\beta>1$, $a_1,a_2>0$, an integer $t_0$, and finite
model constants $C_B,C_R$ such that, uniformly over product sets
and inventories,
\begin{equation}\label{eq:main-upper-residual}
 \begin{aligned}
  0\le\widetilde W-W&\le C_B &&(t\ge0),\\
  e_{\widetilde W}(\mathbf s;S)&\ge-C_Rt^{-3/2}
        &&(t>t_0,\ S\text{ affordable}).
 \end{aligned}
\end{equation}
\end{lemma}

Summing the residual bound in Lemma~\ref{prop:upper-corrections}
costs at most a constant under any policy because
$\sum_{t>t_0}t^{-3/2}$ is finite. The correction and the revenue
in the last $t_0$ periods are also bounded, so optimal online
revenue exceeds $W$ by at most a constant.

\begin{proof}
We first bound the Taylor remainder by the local sensitivity,
then use the expected change in sensitivity to offset that error.

\parhead{The smoothing loss and the Taylor error.}
For rewards adjusted by $0$ or $\pm\zeta$, the slopes in product
coordinate $j$ lie in $[0,r_j+\zeta]$, so
$\mathbb E\max_k|\mathbf c_k^\top\boldsymbol\eta|\le L_{\mathrm G}$
with $L_{\mathrm G}=\sqrt{2/\pi}\sum_j(r_j+\zeta)\sqrt{v_j+v_j^2}$.
Coupling at two variances gives
$|G(u,\mathbf0)-G(u',\mathbf0)|\le L_{\mathrm G}|\sqrt u-\sqrt{u'}|$.
Together with Lemma~\ref{lem:heat} this yields
\begin{align}
 0\le D&\le 2\kappa Q_{\mathbf s}(\kappa)\le L_{\mathrm G}\sqrt t ,
 &0\le Q_{\mathbf s}(u)&\le L_{\mathrm G}/(2\sqrt u),
 \label{eq:basic-heat-bounds}\\
 Q_{\mathbf s}(u)&\le\beta^{n/2}Q_{\mathbf s}(\beta u),
 &Q_{\mathbf s}'(u)&\ge-\frac{n}{2u}Q_{\mathbf s}(u).
 \label{eq:upper-curvature-comparison}
\end{align}
Choose $1<\beta\le9/8$ such that
\begin{equation}\label{eq:upper-beta-choice}
 (\beta-1)m/(\beta\underline p)\le1/2.
\end{equation}
For the remainder estimates below, set $\mathcal Q=Q_{\mathbf s}(\beta\kappa)$ and
$C_Q=L_{\mathrm G}/(2\sqrt{\underline p})$. For sufficiently large
$t$, the following inequalities hold with fixed model constants.
\begin{equation}\label{eq:upper-remainder}
 |E_1(\kappa)|\le C_{\mathrm{Tay}}\mathcal Q/\sqrt t,\qquad
 |E_\beta'(\beta\kappa)|\le C_{\mathrm{E,d}}t^{-2},\qquad
 |Q_{\mathbf s}'(\beta\kappa)|\le C_{\mathrm{Q,d}}t^{-3/2}.
\end{equation}
Indeed, expanding first in variance at fixed $\mathbf x$ and then in
the mean gives
\[
 \mathcal R_u(d,\mathbf x)
 =\int_0^1\!\left[
 \tfrac{(1-s)^2}{2}D_{\mathbf z}^3G(u,s\mathbf x)[\mathbf x,\mathbf x,\mathbf x]
 -d\mathbf x^\top\nabla_{\mathbf z}\partial_uG(u,s\mathbf x)
 +d^2(1-s)\partial_{uu}G(u-sd,\mathbf x)\right]ds .
\]
The middle term allows the variance change to depend on the purchase.
Counting each variance derivative twice gives orders $3,3,4$
for the three derivatives at bounded shifts in mean and variance. By
\eqref{eq:heat-localized} with enlargement $\beta$ and
$\kappa\ge\underline p\,t$, each derivative is $O(\mathcal Q/\sqrt t)$
even for products omitted from the offer. Differentiating at fixed $h_j$
raises the orders to $5,5,6$, so \eqref{eq:heat-global} gives
the second bound. Applying the same estimate at order $4$
gives the third bound.

\parhead{The first correction.}
Since $\Delta_S D=e_\phi-e_W$, we have
\begin{equation}\label{eq:main-upper-B1-identity}
 e_{W+B_1}=\left(1-\frac{a_1}{\sqrt{t-1}}\right)e_W
   +\frac{a_1}{\sqrt{t-1}}e_\phi
   -a_1D\left(\frac1{\sqrt{t-1}}-\frac1{\sqrt t}\right).
\end{equation}
Collect the nonnegative terms in \eqref{eq:main-W-expansion} in
\[
 Z=A_S(\kappa)+K^1(\kappa)
              +\frac{Q_{\mathbf s}(\kappa)}{\zeta}e_{\phi_\zeta}.
\]
The Taylor remainder bound in \eqref{eq:upper-remainder} implies
$e_W\ge Z-Q_{\mathbf s}(\kappa)e_\phi/\zeta-C_{\mathrm{Tay}}\mathcal Q/\sqrt t$.
Choose $a_1=2C_Q/\zeta+1$ and take $t$ large enough that
$1-a_1/\sqrt{t-1}\ge1/2$. In \eqref{eq:main-upper-B1-identity}
the coefficient of $e_\phi$ is then at least
$(a_1-C_Q/\zeta)/\sqrt t\ge a_1/(2\sqrt t)$.
Also $D\le2t\beta^{m/2}\mathcal Q$, and
$t(1/\sqrt{t-1}-1/\sqrt t)\le1/\sqrt t$ for $t\ge2$.
Substituting these bounds into \eqref{eq:main-upper-B1-identity} gives
\begin{equation}\label{eq:upper-U1-residual}
 e_{W+B_1}\ge\tfrac12 Z+\frac{a_1e_\phi}{2\sqrt t}
      -C_{\mathrm{curv}}\frac{\mathcal Q}{\sqrt t},
 \qquad C_{\mathrm{curv}}=C_{\mathrm{Tay}}+2a_1\beta^{m/2}.
\end{equation}

\parhead{The second correction.}
By the definition of $K_j$,
$G(u-\beta h_j,\boldsymbol\xi_j)-K_j(u-\beta h_j)$ is the
next Gaussian value at variance $u-\beta h_j$ plus $r_j$.
Differentiating \eqref{eq:upper-aux-residual} at fixed states
and $h_j$ therefore gives
$-(R^\beta)'(\beta\kappa)=\mathcal Q-\sum_jp_jQ_{\mathbf s_j}(\beta\kappa(\mathbf s_j))$.
By \eqref{eq:upper-expansion} and \eqref{eq:main-clock-identity},
\[
 \frac{\Delta_S B_2}{a_2}=(\sqrt t-\sqrt{t-1})\mathcal Q
   +\sqrt{t-1}\bigg[-A_S'-(K^\beta)'-E_\beta'
     +\left((\beta-1)p_0+\frac{\beta}{\zeta}
          (e_\phi-e_{\phi_\zeta})\right)Q_{\mathbf s}'\bigg]_{u=\beta\kappa}.
\]
The decrease in $\sqrt t$ covers the cost of enlarging the variance.
Indeed, by \eqref{eq:upper-curvature-comparison},
\eqref{eq:upper-beta-choice}, and $\kappa\ge\underline p\,t$,
\begin{equation*}
 (\sqrt t-\sqrt{t-1})\mathcal Q
   +\sqrt{t-1}(\beta-1)p_0Q_{\mathbf s}'(\beta\kappa)
 \ge\frac{\mathcal Q}{2\sqrt t}-\frac{(\beta-1)n\sqrt{t-1}}{2\beta\kappa}\mathcal Q
 \ge\frac{\mathcal Q}{4\sqrt t}.
\end{equation*}
To control the derivatives of the nonnegative terms in $Z$, use
Lemma~\ref{lem:relative}. In $A_S$, the shifts
$f_{\mathbf s}(\mathbf z+\mathbf e_j)-f_{\mathbf s}(\mathbf z)$
are bounded and nonnegative. In each $K_j$, the same holds for
$\mathcal L_j$, with base variance $\kappa-h_j\ge\underline p(t-1)$.
Applying the lemma term by term and to $Q_{\mathbf s}$ gives,
for any $\omega>0$ and sufficiently large $t$,
\begin{align*}
 \sqrt{t-1}\big[|A_S'(\beta\kappa)|+|(K^\beta)'(\beta\kappa)|\big]
  &\le\omega[A_S(\kappa)+K^1(\kappa)]+C_{\mathrm{slack}}(\omega)t^{-3/2},\\
 \sqrt{t-1}|Q_{\mathbf s}'(\beta\kappa)|
  &\le\omega Q_{\mathbf s}(\kappa)+C_{\mathrm{sens}}(\omega)t^{-3/2}.
\end{align*}
Use the second inequality for the term in $e_{\phi_\zeta}$.
For $e_\phi$ use the absolute bound on $Q_{\mathbf s}'$ in
\eqref{eq:upper-remainder}, since \eqref{eq:upper-U1-residual}
retains a multiple of $e_\phi/\sqrt t$. With
$0\le e_{\phi_\zeta}\le C_{\mathrm{fl}}$ by
Lemma~\ref{prop:clock-control}, we obtain
\begin{equation}\label{eq:upper-B2-bound}
 \frac{\Delta_S B_2}{a_2}\ge\frac{\mathcal Q}{4\sqrt t}-\beta\omega Z
       -C_{\mathrm{drift}}\frac{e_\phi}{t}
       -C_{\mathrm{tail}}(\omega)t^{-3/2},
\end{equation}
where $C_{\mathrm{drift}}=\beta C_{\mathrm{Q,d}}/\zeta$ and
$C_{\mathrm{tail}}(\omega)=C_{\mathrm{slack}}(\omega)+
(\beta C_{\mathrm{fl}}/\zeta)C_{\mathrm{sens}}(\omega)+C_{\mathrm{E,d}}$.

Adding \eqref{eq:upper-U1-residual} to $a_2$ times
\eqref{eq:upper-B2-bound} leaves coefficients
\[
 \tfrac12-a_2\beta\omega,\qquad
 a_1/2-a_2C_{\mathrm{drift}}/\sqrt t,\qquad
 a_2/4-C_{\mathrm{curv}}
\]
on $Z$, $e_\phi/\sqrt t$, and $\mathcal Q/\sqrt t$, respectively.
Choose $a_2=\max\{1,4C_{\mathrm{curv}}\}$, then
$\omega=1/(4a_2\beta)$, and finally $t_0$ large enough that all three
are nonnegative. With these choices, the corrected residual satisfies
$e_{\widetilde W}\ge-C_Rt^{-3/2}$
with $C_R=a_2 C_{\mathrm{tail}}(\omega)$.
Finally, \eqref{eq:basic-heat-bounds} bounds $B_1+B_2$ between zero
and $C_B=a_1L_{\mathrm G}+a_2C_Q/\sqrt\beta$.
\end{proof}

\section{Revenue under different selections of optimal solutions}
\label{app:policy}

The proofs depend on which optimality conditions the chosen
offer satisfies. A solution at either sales extreme maximizes both
revenue and the corresponding adjusted objective. An arbitrary
revenue-optimal solution need satisfy only the first condition.
We therefore derive each estimate for one objective before
combining the estimates for the two sales extremes.

\subsection{A residual estimate for one objective}
\label{subsec:pol-tightness-proof}

For a fixed $\tau\in\{-\zeta,\zeta\}$ and each $z\in\{0,\tau\}$, use rewards
$r_j+z$ on purchases and zero on no purchase. Let $\phi_z$ be
the corresponding fluid value on $I$, and write $F_k^z$ and
$\delta_k^z(S)$ for the dual bound and slack at vertex $k$.
All constants may depend on the fixed model and the parameters
in the hypotheses, and $C$ may change between inequalities.
The next lemma links the duration of the chosen offer to its
dual slack at vertices whose bounds are close to the fluid value.

\begin{lemma}[Tightness at nearby dual vertices]\label{prop:common-tightness}
Fix $c>0$, $1/2<a\le1$, and a reward adjustment $z\in\{0,\tau\}$.
Suppose the seller chooses an assortment $S$ with duration at least
$ct^a$ in a solution maximizing the objective for $z$ on
$I_a=I\cap I(\mathbf b)$. There exists $d_*>0$
such that, for all sufficiently large $t$, at $\mathbf s=(t,\mathbf b)$,
\begin{equation}\label{eq:stopped-near-tight}
 F_k^z(\mathbf s)-\phi_z(\mathbf s)\le 2d_*t^a
 \quad\Longrightarrow\quad \delta_k^z(S)=0
 \qquad\text{for every dual vertex }k.
\end{equation}
The constant and the threshold for $t$ are uniform over states,
product sets, assortments and the three reward vectors.
\end{lemma}

By Lemma~\ref{prop:common-tightness}, the revenue bound at any
vertex where the offer has positive slack exceeds the minimum by
more than $2d_*t^a$.
Since $a>1/2$, the probability that a Gaussian perturbation makes
such a vertex binding decays faster than any power of $1/t$.

\begin{proof}
Write $\mathbf w=\mathbf r+z\mathbf1$ and denote the fluid value
on any product set $I'$ by $\phi_{I'}^{\mathbf w}$.
In an optimal solution on $I$, let $x_j$ be expected sales of product
$j$. For an unavailable product, $a_{\ell j}x_j\le b_\ell<a_{\ell j}$
for some resource $\ell$, so $x_j<1$. Setting all such $x_j$ to
zero frees resources and increases $x_0=t-\sum_jx_j$, preserving
$x_j\le v_jx_0$ for the other products. By Lemma~\ref{lem:decomposition}, the seller can realize
these counts using only assortments in $I_a$.
Conversely, every solution on that set extends to $I$.
Since each unavailable product accounts for less than one
expected sale, restricting the product set costs at most
\begin{equation*}
 0\le \phi_I^{\mathbf w}-\phi_{I_a}^{\mathbf w}
 \le\sum_{j\in I\setminus I_a}(w_j)^+
 \le K_{\mathrm{avail}},\qquad K_{\mathrm{avail}}=m(r_{\max}+\zeta).
\end{equation*}
For any solution attaining $\phi_{I_a}^{\mathbf w}$, the gap
$F_k^z-\phi_{I_a}^{\mathbf w}$ equals the sum of
the dual slacks weighted by durations and the value of unused
resources at the vertex prices. All terms are nonnegative, so
retaining just the term for the chosen offer gives
\begin{equation*}
 F_k^z-\phi_z\ge y_S\delta_k^z(S)-K_{\mathrm{avail}}
             \ge ct^a\delta_k^z(S)-K_{\mathrm{avail}} .
\end{equation*}
The set of slacks is finite over all vertices, product sets,
assortments and rewards. If any are positive, let $\gamma$ be their
positive minimum and set $d_*=c\gamma/4$. A positive slack then
forces $F_k^z-\phi_z>2d_*t^a$ for all large $t$. If all slacks
vanish, any $d_*>0$ works.
\end{proof}

\parhead{A common variance coefficient.}
To evaluate revenue at either sales extreme, hold the variance
coefficient fixed across the two reward objectives. Denote its
current value by $u_\star=\kappa_\tau(\mathbf s)$ and its decrease
after outcome $j$ by $h_j=u_\star-\kappa_\tau(\mathbf s_j)$. As in
\eqref{eq:main-clock-identity}, for any affordable $S$,
\[
 \Delta_h:=p_0(S)-\mathbb E_Sh_J=(e_{\phi_\tau}-e_\phi)/\tau .
\]
Let $H_z$ denote the Gaussian average for the adjusted rewards
and $\mathbf F_z$ the vector of current bounds. With $\beta$
from \eqref{eq:upper-beta-choice}, define
\[
 W_z=H_z(u_\star,\mathbf F_z),\quad D_z=\phi_z-W_z,\quad
 Q_z(u)=-\partial_u H_z(u,\mathbf F_z),\quad
 \mathcal Q^{(z)}=Q_z(\beta u_\star).
\]
The target $W_0=W^{(\tau)}$ values actual revenue. The auxiliary
value $W_\tau$ includes the adjustment in every bound. Both
$e_{W_z}$ and $e_{\phi_z}$ use the reward for $z$, so that
$\Delta_S D_z=e_{\phi_z}-e_{W_z}$.
We next estimate the Bellman residual and the expected change in
the variance correction using tightness for just one objective.

\begin{lemma}[Residual and drift under one tightness condition]\label{lem:policy-lower}
For fixed $1/2<a\le1$ and $d_*>0$, suppose the affordable assortment
$S$ satisfies \eqref{eq:stopped-near-tight} at a given $z\in\{0,\tau\}$.
For all sufficiently large $t$, uniformly in the state and assortment,
\begin{align}
 |e_{W_z}-Q_z(u_\star)\Delta_h|
 &\le C_1\mathcal Q^{(z)}/\sqrt t+Ct^{-3/2},\label{eq:pol-lower-residual-expansion}\\
 \Delta_S(\sqrt t\,\mathcal Q^{(z)})
 &\ge\frac{\mathcal Q^{(z)}}{4\sqrt t}
       -\beta\sqrt{t-1}\,\Delta_h Q_z'(\beta u_\star)-Ct^{-3/2}.
 \label{eq:extreme-drift}
\end{align}
No tightness condition is required for the other objective.
\end{lemma}

For an assortment of sufficiently long duration in a revenue-optimal
solution, Lemma~\ref{lem:policy-lower} applies with $z=0$ even if
the solution fails to optimize adjusted revenue. At either sales
extreme, we can also apply the lemma with $z=\tau$.

\begin{proof}
Both inequalities are immediate for empty $I$. Otherwise,
$\underline p\,t\le u_\star\le t$ and $|h_j|\le C$ by
Lemma~\ref{lem:perturbation}. Apply \eqref{eq:upper-expansion}
at the rewards for $z$ with the common changes $h_j$, writing a
subscript $z$ on the resulting terms. The expansion needs only
the first two moments of the completed set of product shifts.
Since the slopes at these rewards lie in $[0,r_j+\zeta]$, the
estimates \eqref{eq:basic-heat-bounds}--\eqref{eq:upper-remainder}
apply with $\kappa$ replaced by $u_\star$. In particular,
\[
 0\le Q_z(u_\star)\le C_0/\sqrt t,\qquad
 0\le D_z\le 2t\beta^{m/2}\mathcal Q^{(z)},\qquad
 |E_{z,1}(u_\star)|\le C_1\mathcal Q^{(z)}/\sqrt t.
\]
Writing $p_0=p_0(S)$ and substituting $\mathbb E_Sh_J=p_0-\Delta_h$
gives
\[
 R_z^\alpha(u)=A_{z,S}(u)+K_z^\alpha(u)
  +[\alpha\Delta_h-(\alpha-1)p_0]Q_z(u)+E_{z,\alpha}(u).
\]

\parhead{Slack terms.}
At a vertex in the premise of \eqref{eq:stopped-near-tight},
write $g_{kj}^z=r_j+z-\boldsymbol\lambda_k^\top\mathbf a_j-\theta_k$
for its adjusted margin. By \eqref{eq:pol-slack-identity},
\begin{equation}\label{eq:pol-tight-products}
 (g_{kj}^z)^+=0\quad(j\in I\setminus S),\qquad
 (-g_{kj}^z)^+=0\quad(j\in S).
\end{equation}
Other vertices start more than $2d_*t^a$ above the minimum.
On $\|\mathbf x\|_\infty\le b_*t^a$, the perturbation and the
shifts in \eqref{eq:upper-dual-slack} change each gap by at most
$C(1+b_*t^a)$. For small fixed $b_*>0$ and large $t$, only the
vertices in \eqref{eq:pol-tight-products} can therefore minimize.
It follows from \eqref{eq:pol-tight-products} that omitted
shifts leave the minimum unchanged on this cube and that replacing
offered margins by their positive parts does the same. Both
differences are uniformly bounded outside the cube. At variances $\alpha u_\star$ and $\alpha(u_\star-h_j)$,
$\alpha\in\{1,\beta\}$, its complement has Gaussian probability
at most $C\exp(-c_*t^{2a-1})$. A variance derivative of the density
adds at most a polynomial factor to the tail estimate. Since $a>1/2$,
\begin{equation}\label{eq:extreme-tail}
 A_{z,S}(u_\star)+K_z^1(u_\star)+\sqrt t\,
 \bigl(|A_{z,S}'(\beta u_\star)|+|(K_z^\beta)'(\beta u_\star)|\bigr)
 \le Ct^{-3/2}.
\end{equation}
Substituting $R_z^1(u_\star)=e_{W_z}$ into the residual expansion
now proves \eqref{eq:pol-lower-residual-expansion}.

\parhead{Sensitivity to variance.}
Differentiating $R_z^\beta$ at $\beta u_\star$ while holding
the $h_j$ fixed gives
\[
 \Delta_S(\sqrt t\,\mathcal Q^{(z)})
 =(\sqrt t-\sqrt{t-1})\mathcal Q^{(z)}-\sqrt{t-1}(R_z^\beta)'(\beta u_\star).
\]
The first term is at least $\mathcal Q^{(z)}/(2\sqrt t)$. By
\eqref{eq:upper-curvature-comparison} and \eqref{eq:upper-beta-choice},
the contribution of $(\beta-1)p_0 Q_z'(\beta u_\star)$ after multiplication
by $\sqrt{t-1}$ is at least $-\mathcal Q^{(z)}/(4\sqrt t)$. Using
\eqref{eq:extreme-tail} and $|E_{z,\beta}'(\beta u_\star)|\le Ct^{-2}$
leaves \eqref{eq:extreme-drift}.
\end{proof}

Both applications use the same first correction. For $d>0$ and
$b_t=d/\sqrt{t-1}$, the identity for $\Delta_S D_z$ gives
\[
 \Delta_S(dD_z/\sqrt t)
 = b_t(e_{\phi_z}-e_{W_z})
   -dD_z\bigl((t-1)^{-1/2}-t^{-1/2}\bigr).
\]
The last term has magnitude at most $2d\beta^{m/2}\mathcal Q^{(z)}/\sqrt t$ for $t\ge2$.

\subsection{A two-sided comparison at both extreme sales levels}
\label{subsec:pol-residual}

For either sales extreme we can use both objectives. The adjusted
smoothing loss $D_\tau$ controls the change in planned sales, while
the sum of the two sensitivities controls the two Taylor errors.
The next lemma combines these quantities into a single bounded
correction that controls the absolute Bellman residual.

\begin{lemma}[Bounded corrections for the chosen offer]\label{prop:lower-corrections}
Under the conditions of Proposition~\ref{prop:policy}, let
$\mathcal Q=\mathcal Q^{(0)}+\mathcal Q^{(\tau)}$.
There are constants $\ell_1,\ell_2>0$ and $C$ such that
\[
 B=\ell_1D_\tau/\sqrt t+\ell_2\sqrt t\,\mathcal Q\quad (t\ge1),
 \qquad B=0\quad(t=0)
\]
satisfies $0\le B\le C$ at all states and, for each chosen offer
when $t$ is sufficiently large,
\begin{equation}\label{eq:main-policy-lower-contract}
 |e_{W^{(\tau)}}(\mathbf s;S)|
 \le B(\mathbf s)-\mathbb E_SB(\mathbf s_J)+Ct^{-3/2}.
\end{equation}
The constants and time threshold are uniform over the product
set, the sign of $\tau$ and the policies in that proposition.
\end{lemma}

When we sum the bound in Lemma~\ref{prop:lower-corrections} along
the policy's trajectory, the expected changes in $B$ telescope.
The remaining errors sum to a constant, so the Gaussian value
approximates policy revenue to within a constant at either sales
extreme.

\begin{proof}
Lemma~\ref{lem:perturbation} implies that the solution on
$I_a$ is optimal for both $z=0$ and $z=\tau$. By
Lemma~\ref{prop:common-tightness} the chosen offer satisfies
\eqref{eq:stopped-near-tight} for each of these objectives. Apply
Lemma~\ref{lem:policy-lower} separately to the two, using
$|\Delta_h|\le e_{\phi_\tau}/\zeta$ from
\eqref{eq:bonus-residual-domination}. For either $z$,
\[
 |e_{W_z}|\le C_0e_{\phi_\tau}/(\zeta\sqrt t)
          +C_1\mathcal Q^{(z)}/\sqrt t+Ct^{-3/2}.
\]
Set $\ell_1=\max\{1,4C_0/\zeta\}$ and apply the first correction
with $z=\tau$, $d=\ell_1$ and $t$ large enough
that $b_t\le1$. Bounding $|e_{W_0}|+b_t|e_{W_\tau}|$ as above gives
\begin{equation}\label{eq:pol-lower-first-bound}
 |e_{W_0}|-\Delta_S(\ell_1D_\tau/\sqrt t)
 \le -\frac{\ell_1 e_{\phi_\tau}}{2\sqrt t}
       +C_2\frac{\mathcal Q}{\sqrt t}+Ct^{-3/2}.
\end{equation}
Since $|Q_z'(\beta u_\star)|\le Ct^{-3/2}$, adding the two instances
of \eqref{eq:extreme-drift} gives
\begin{equation}\label{eq:pol-lower-second-bound}
 \Delta_S(\sqrt t\,\mathcal Q)\ge\frac{\mathcal Q}{4\sqrt t}
       -C_3\frac{e_{\phi_\tau}}t-Ct^{-3/2}.
\end{equation}
Choose $\ell_2=\max\{1,4C_2\}$ and take $t$ large enough that
$\ell_2 C_3/\sqrt t\le\ell_1/2$. Subtracting $\ell_2$ times
\eqref{eq:pol-lower-second-bound} from \eqref{eq:pol-lower-first-bound}
proves \eqref{eq:main-policy-lower-contract}. Both corrections
are bounded since $D_\tau=O(\sqrt t)$ and $\mathcal Q=O(t^{-1/2})$.
\end{proof}

\subsection{The range of revenue over optimal solution selections}
\label{subsec:fixed-ray-unique}

\begin{proof}[Proof of Proposition~\ref{prop:variance-range}]
Take $I=I(\mathbf b_0)$ and $\tau=-\zeta$, so $u_\star=\bar\kappa$ and
$W_0=W_I^{\mathrm{low}}$. The result is immediate if $T=0$ or $I$ is empty.
For large $t$ the duration hypothesis and Lemma~\ref{prop:common-tightness} give
\eqref{eq:stopped-near-tight} for $z=0$. We do not assume it for
$z=-\zeta$, since the offer may have positive slack at penalized
prices. We need only an
upper bound on $e_{W_0}$, so we can keep the sign of that penalty's
contribution.

\parhead{A lower bound for every selection.}
Writing $e_-=e_{\phi_{-\zeta}}$ for the adjusted fluid residual,
we have $\Delta_h=(e_\phi-e_-)/\zeta$. By
Lemma~\ref{prop:clock-control}, this residual satisfies $0\le e_-\le C_{\mathrm{fl}}$. Applying Lemma~\ref{lem:policy-lower}
only at $z=0$ yields
\[
 e_{W_0}\le \frac{Q_0(u_\star)}{\zeta}(e_\phi-e_-)
           +C_1 \mathcal Q^{(0)}/\sqrt t+Ct^{-3/2}.
\]
For the first correction, set $d_1=\max\{1,4C_0/\zeta\}$ and
$U_1=W_0-d_1D_0/\sqrt t$.
Apply the first correction identity with $d=d_1$ for $t$ large
enough that $b_t\le1$.
The coefficient of $e_\phi$ is at most
$(1+b_t)C_0/(\zeta\sqrt t)-b_t\le-d_1/(2\sqrt t)$, so
\begin{equation}\label{eq:largest-clock-first}
 e_{U_1}\le-\frac{d_1e_\phi}{2\sqrt t}
        -\frac{Q_0(u_\star)}{\zeta}e_-
        +C_4\frac{\mathcal Q^{(0)}}{\sqrt t}+Ct^{-3/2}.
\end{equation}

The negative term in $e_-$ offsets the change in sensitivity
induced by the penalty. In \eqref{eq:extreme-drift}, bound
$|Q_0'(\beta u_\star)|$ by $Ct^{-3/2}$ for the $e_\phi$ term.
For the $e_-$ term use Lemma~\ref{lem:relative}, which gives
$\sqrt{t-1}|Q_0'(\beta u_\star)|\le\omega Q_0(u_\star)+C_\omega t^{-3/2}$
for each $\omega>0$ and large $t$. Since $e_-$ is bounded,
\[
 \Delta_S(\sqrt t\,\mathcal Q^{(0)})
 \ge\frac{\mathcal Q^{(0)}}{4\sqrt t}-C_5\frac{e_\phi}{t}
       -\frac{\beta\omega}{\zeta}Q_0(u_\star)e_- -C_\omega t^{-3/2}.
\]
Set $d_2=\max\{1,4C_4\}$ and subtract $d_2$ times this
lower bound from \eqref{eq:largest-clock-first}. Taking $\omega=1/(\beta d_2)$
cancels the $Q_0(u_\star)e_-$ term. For $d_2 C_5/\sqrt t\le d_1/2$
both remaining coefficients are nonpositive. The corrected benchmark
$U=U_1-d_2\sqrt t\,\mathcal Q^{(0)}$ therefore satisfies $e_U\le Ct^{-3/2}$.

Since both corrections are bounded, replacing $W_I^{\mathrm{low}}$
by $U$ changes the endpoint values by at most a constant.
Choose a fixed $n\ge N$ above all thresholds. Summing \eqref{eq:overview-telescope} until
$\min\{n,T\}$ periods remain costs at most $C\sum_{t>n}t^{-3/2}$.
The terminal Gaussian value is at most $nr_{\max}$ and remaining
revenue is nonnegative. Accounting for these terminal values
and the bounded corrections gives
\begin{equation}\label{eq:heavy-primary-lower}
 W^{\mathrm{low}}_I(T,\mathbf b_0)-C_{\mathrm{low}}\le V_T^\nu(\mathbf b_0).
\end{equation}
All estimates hold conditionally on the history and the executed
offer, uniformly over solution selections. Combining this lower bound with Proposition~\ref{prop:upper}
gives \eqref{eq:variance-range-regret}.

\parhead{Attainment.}
Every solution has a duration of at least $t/2^m$. RABBI thus qualifies with $(c,a)=(2^{-m},1)$. For fixed
$0<\varepsilon<1/2$, $t/2^m\ge t^{1/2+\varepsilon}$ eventually,
so RABBI-T qualifies with $(c,a)=(1,1/2+\varepsilon)$.
Under either rule, selecting minimum sales at each re-solve gives
$V_T^\nu=W_I^{\mathrm{low}}+O(1)$ by
\eqref{eq:extreme-policy-value}. Combining this with
\eqref{eq:heavy-primary-lower} and $V_T^*=W_I+O(1)$ proves
\eqref{eq:extreme-worst-regret}.
\end{proof}

\subsection{Proofs of Corollaries~\ref{cor:ray-regret} and~\ref{cor:window}}
\label{subsec:corollary-proofs}

\begin{proof}[Proof of Corollary~\ref{cor:ray-regret}]
For large $T$ every product in $I$ is available initially. Scaling
the normalized LP by $T$ multiplies its value and both no-purchase
counts by $T$. For $0\le u\le T$, the expected minimum over active
vertices is exactly $\phi_I-\gamma_{\boldsymbol\rho}\sqrt u$.
Each inactive bound starts above a fixed active bound by a positive
multiple of $T$. Their shock difference has standard deviation
$O(\sqrt T)$. A Gaussian tail bound on the expected positive part
of the reversed difference, summed over finitely many inactive
vertices, bounds the effect of including them by
$C\sqrt T\exp(-cT)$. Substituting the two counts into
Propositions~\ref{prop:upper} and~\ref{prop:variance-range} gives
the expansions.

Identical coefficient vectors give one common mean-zero shock, so
$\gamma_{\boldsymbol\rho}=0$. If two active vectors differ, set
$\mathbf d=\mathbf c_k-\mathbf c_{k'}$. The expected minimum
of just these two shocks is $-\mathbb E|\mathbf d^\top\boldsymbol\eta|/2$.
Since $\boldsymbol\Sigma$ is positive definite, we obtain
$\gamma_{\boldsymbol\rho}\ge
\sqrt{\mathbf d^\top\boldsymbol\Sigma\mathbf d/(2\pi)}>0$. Substituting this characterization of
$\gamma_{\boldsymbol\rho}>0$ into \eqref{eq:ray-worst} proves the equivalence.
\end{proof}

\begin{proof}[Proof of Corollary~\ref{cor:window}]
For sufficiently large $T$, the initial inventory satisfies $b\ge T/2$.
If $b\ge T$, the extreme no-purchase
counts are $T/3$ and $T/2$. For $b<T$ they are $(2T-b)/3$ and
$T-b/2$, respectively. To verify these counts, observe that every assortment satisfies
$R(S)/2\le 1-p_0(S)\le [1+R(S)]/3$. A solution earning $b$
attains the first equality by assigning $b$ periods to the 2~GB pass alone and $T-b$ to the empty assortment. It attains the second by
offering both passes for $2b-T$ periods and the 1~GB pass
alone for $2(T-b)$ periods.

For either count $u$, the Gaussian minimum is that of $b$ and
$T+\sqrt{2u}\,Z$ with $Z$ standard normal. Normal integration gives
the smoothing loss $\min\{b,T\}-\mathbb E\min\{b,T+\sqrt{2u}\,Z\}
=\sqrt T\,g_{\sqrt{2u/T}}(|h|)$. The two scales are $\sqrt{2/3}+O_M(T^{-1/2})$ and
$1+O_M(T^{-1/2})$. Since $\partial_\sigma g_\sigma(x)=\varphi(x/\sigma)$
is bounded and strictly positive, replacing the scales by their
limits costs $O_M(1)$, and the difference of the limiting functions
has a positive minimum on $[0,M]$. Applying
Proposition~\ref{prop:variance-range} with these estimates proves both claims.
\end{proof}

\subsection{A nondegenerate initial optimal basis on a fixed ray}
\label{subsec:fixed-ray-interior}

\begin{proof}[Proof of Proposition~\ref{prop:fixed-ray-interior}]
Choose an optimal basis attaining the maximum in
Definition~\ref{def:degeneracy}, so its smallest basic variable
equals $\delta=\delta(I,\boldsymbol\rho)>0$.
The positive basic variables force every optimal dual solution
to bind on the basic columns. Their independence determines a
unique dual vertex $k_*$.
Each retained inventory ratio is a positive linear combination
of basic variables with nonnegative coefficients. For $k\ne k_*$,
the gap $F_k(1,\boldsymbol\rho)-F_{k_*}(1,\boldsymbol\rho)$ is the
sum of the basic variables weighted by the corresponding dual
slacks at $k$, at least one of which is positive. Since the model
has finitely many columns and dual vertices, all these ratios
and gaps are at least $c_0\delta$ for some model constant $c_0>0$.

Uniqueness of $k_*$ gives $\gamma_{\boldsymbol\rho}=0$, and
adding \eqref{eq:ray-fluid} and \eqref{eq:ray-worst} proves the
claim for RABBI and RABBI-T.

\paragraph{Stability of the initial prices under PAC.}
We stop before a stockout or a change in optimal prices and bound
the expected time left at this stop. Let $L$ range over inventories
$b_i$ and gaps $F_k-F_{k_*}$ for $k\ne k_*$. With
$\xi_*=c_0\delta/3$, each initial ratio $J_L=L/t$ exceeds $2\xi_*$.
After $h$ periods
write $t_h=T-h$ and $\mathbf s_h=(t_h,\mathbf b_h)$. For $T>N\ge2$,
stop at the first $h=\sigma_{\mathrm{stop}}$ with any $J_L(\mathbf s_h)<\xi_*$ or
$t_h=N$. Choose $N=O(1+1/\delta)$ large enough that $\xi_* N$ exceeds all one-step
resource requirements and gap decreases. All products are then
available before $\sigma_{\mathrm{stop}}$, and $k_*$ stays optimal through $\sigma_{\mathrm{stop}}$.

Let $\mathcal F_h$ include the history and selected solution $\mathbf y$
before PAC draws the next offer. Before $\sigma_{\mathrm{stop}}$, the conditional
expected decrease in each $L$ is at most $L/t_h$. For inventory
this is resource feasibility. For a gap, each assortment with $y_S>0$
is tight at $k_*$, so its expected gap decrease is $\delta_k(S)$.
Multiplying by the durations and summing gives
\[
 \sum_S y_S\delta_k(S)
 =F_k-F_{k_*}-\boldsymbol\lambda_k^\top
 \Bigl(\mathbf b_h-\sum_S y_S\mathbf a(S)\Bigr)\le L.
\]
PAC samples with probabilities $y_S/t_h$, proving the bound.
Thus every stopped $J_L$ is a submartingale.

\paragraph{Time remaining at the stop.}
Center the stopped increments by defining $M_0^L=0$ and
\[
 M_{h+1}^L-M_h^L
 =\mathbf1_{\{h<\sigma_{\mathrm{stop}}\}}
   \frac{L(\mathbf s_{h+1})-
         \mathbb E[L(\mathbf s_{h+1})\mid\mathcal F_h]}{t_h-1}
 \qquad(0\le h<T-N).
\]
The nonnegative conditional drift of the stopped process implies
$J_L(\mathbf s_{h\wedge\sigma_{\mathrm{stop}}})\ge J_L(\mathbf s_0)+M_h^L$.
Since one-step changes in $L$ are bounded, the martingale increments
have absolute value at most $C/(t_h-1)$. Through period $T-s$ for $N<s\le T$,
the squared bounds sum to at most $C/s$. If $T-\sigma_{\mathrm{stop}}\ge s$, the stopped ratio for some $L$ has fallen
by at least $\xi_*$, so $M_{T-s}^L\le-\xi_*$. The Azuma--Hoeffding inequality
\citep{azuma1967weighted} and a union bound give
$\mathbb P(T-\sigma_{\mathrm{stop}}\ge s)\le C\exp(-c\delta^2s)$,
where $c,C>0$ depend only on the model. Summing this tail bound
over $s>N$ and bounding the first $N$ probabilities by one gives
$\mathbb E(T-\sigma_{\mathrm{stop}})\le N+C/(c\delta^2)=O_\delta(1)$.

By tightness, accumulated revenue plus $F_{k_*}$ is a martingale
up to $\sigma_{\mathrm{stop}}$. At the stopping time, the fluid value satisfies
$F_{k_*}=\phi_I\le r_{\max}(T-\sigma_{\mathrm{stop}})$.
Since subsequent revenue is nonnegative,
$\phi_I(T,T\boldsymbol\rho)-V_T^{\mathrm{PAC}}(T\boldsymbol\rho)
\le r_{\max}\mathbb E(T-\sigma_{\mathrm{stop}})=O_\delta(1)$.
For $T\le N$, total revenue is at most $Nr_{\max}$, so the same
bound holds after increasing the constant.
\end{proof}

\subsection{Different sales and different prices with a common shock}
\label{subsec:equal-coefficients}

Identical shocks can occur at distinct dual vertices even when
the initial solutions differ in sales (Table~\ref{tab:fixed-ray-regimes}). Consider a network with three resources and initial inventory
$\mathbf b_0=(T/4,T/4,T/4)^\top$. Five products have unit attractions,
revenues $\mathbf r=(2,1,1,1/4,1/4)^\top$, and resource requirements
\[
 \mathbf A=\begin{pmatrix}
 1&1&0&1&0\\
 1&1&0&0&1\\
 1&0&1&0&0
 \end{pmatrix}.
\]
For $T\ge4$, allocate $T/2$ periods to $\{1\}$ or $3T/4$ to $\{2,3\}$,
using the empty assortment otherwise. Both solutions exhaust all
resources in expectation and earn $T/2$, with $T/4$ and $T/2$
expected sales, respectively.

The dual prices
$\theta=0$, $\lambda_3=1$, $\lambda_1+\lambda_2=1$ and
$1/4\le\lambda_1\le3/4$ cover the revenue of each product and
attain $T/2$. Conversely, the positive empty duration forces
$\theta=0$ at every optimum. At zero time price the singleton
constraints require resource charges to cover every product's
revenue. Equality for products 2 and 3 follows from tightness of
$\{2,3\}$, giving exactly the prices above. The two endpoint
vertices preclude a positive optimal basis, yet both have
$\mathbf c_k=\mathbf0$. Corollary~\ref{cor:ray-regret} gives
bounded regret for every selection under RABBI or RABBI-T.

\section{Gaussian estimates}\label{sec:analytic}

The Bellman expansion evaluates derivatives between the current
and next states. We control these derivatives by the sensitivity
to variance at the current state and show how to compare this
sensitivity at two variance levels.

For $u>0$, write $P_ug(\mathbf z)=\int g(\mathbf z-\mathbf y)
\gamma_u(\mathbf y)\,d\mathbf y$, where
\[
 \gamma_u(\mathbf y)=(2\pi u)^{-r/2}\exp\{-|\mathbf y|^2/(2u)\},
 \qquad \mathbf y\in\mathbb R^r .
\]
The density $\gamma_u$ has covariance $u\mathbf I_r$. For each
nonempty product set $I$, $\boldsymbol\Sigma$ is positive definite,
so a fixed change of coordinates puts the product shocks in this
form. We can take common constants over the finitely many sets $I$.
The empty set has zero comparison value. We next show how to sharpen
the uniform derivative bounds when the expected minimum is nearly
insensitive to variance.

\begin{lemma}[Derivatives of a Gaussian average]\label{lem:heat}
Let $f(\mathbf z)=\min_{1\le i\le N}\{a_i+\mathbf b_i^\top\mathbf z\}$
on $\mathbb R^r$, with $r\ge1$ and $|\mathbf b_i|\le M$. Denote the Gaussian average by
$U(u,\mathbf z)=P_uf(\mathbf z)$ and its sensitivity to variance by
$Q(u,\mathbf z)=-\partial_uU(u,\mathbf z)$. For $u>0$, $\beta>1$,
and any derivative with order $k=2a+|\boldsymbol\alpha|\ge2$, where
$a$ counts variance derivatives and $\boldsymbol\alpha$ is a spatial
multi-index,
\begin{align}
 |\partial_u^aD_{\mathbf z}^{\boldsymbol\alpha}U(u,\mathbf z)|
 &\le C^{\mathrm{loc}}_{a,\boldsymbol\alpha,r,\beta}
        u^{1-k/2}Q(\beta u,\mathbf z),\label{eq:heat-localized}\\
 |\partial_u^aD_{\mathbf z}^{\boldsymbol\alpha}U(u,\mathbf z)|
 &\le C^U_{a,\boldsymbol\alpha,r}M u^{(1-k)/2}.\label{eq:heat-global}
\end{align}
The first bound also holds with $(u+d,\mathbf z+\mathbf h)$ on the
left and $(\beta u,\mathbf z)$ on the right whenever
$|d|+|\mathbf h|\le L$ and $u\ge u_{\mathrm{shift}}(r,\beta,L)$.
Its constant may then depend on $L$. For $Q$, all derivative orders
including zero satisfy
\begin{equation}\label{eq:heat-qglobal}
 |\partial_u^aD_{\mathbf z}^{\boldsymbol\alpha}Q(u,\mathbf z)|
 \le C^Q_{a,\boldsymbol\alpha,r}M u^{-(1+2a+|\boldsymbol\alpha|)/2}.
\end{equation}
The smoothing loss and the change in $Q$ with variance satisfy
\begin{align}
 0\le f(\mathbf z)-U(u,\mathbf z)&\le2uQ(u,\mathbf z)
    \le C_{\mathrm{loss},r}M\sqrt u,\label{eq:heat-loss}\\
 Q(u,\mathbf z)&\le\beta^{r/2}Q(\beta u,\mathbf z),\label{eq:heat-scale}\\
 \partial_u Q(u,\mathbf z)&\ge-\frac r{2u}Q(u,\mathbf z).\label{eq:heat-lower}
\end{align}
The constants depend only on the displayed indices and, for bounded
shifts, on $L$. They are uniform in the intercepts $a_i$ and in $N$.
\end{lemma}

Lemma~\ref{lem:heat} bounds the third spatial derivatives by a
constant times $Q(\beta u,\mathbf z)/\sqrt u$.
For large $u$, this lets us control the Taylor remainder for every
possible purchase using the sensitivity at the current state.

\begin{proof}
Gaussian averaging preserves concavity, and the heat equation gives
$2Q=-\Delta U\ge0$. For any $0<w<u$, independent Gaussian addition gives
\begin{equation}\label{eq:heat-curvature}
 U(u,\cdot)=P_{u-w}U(w,\cdot),\qquad
 Q(u,\cdot)=P_{u-w}Q(w,\cdot).
\end{equation}
The second identity follows by applying the Laplacian to the first.
All derivatives are taken at positive variances, where Gaussian
averages of the Lipschitz function $f$ are smooth.

Each spatial derivative of the Gaussian density is a rescaled
polynomial times the density. Thus for every multi-index
$\boldsymbol\alpha$ and $b>1$,
\begin{equation}\label{eq:gaussian-kernel-derivative}
 |D^{\boldsymbol\alpha}\gamma_{\upsilon}(\mathbf y)|
 \le C_{\boldsymbol\alpha,r,b}\,\upsilon^{-|\boldsymbol\alpha|/2}
            \gamma_{b\upsilon}(\mathbf y).
\end{equation}

\parhead{Local estimates.}
Hold $w=u/2$ fixed when differentiating \eqref{eq:heat-curvature}.
Each variance derivative is half a Laplacian, leaving $k$ spatial
derivatives per term. Apply two to $U(w,\cdot)$ and the other $k-2$
to the kernel. By concavity, $-D^2U(w,\cdot)$ is positive semidefinite,
so its trace $2Q(w,\cdot)$ bounds the absolute value of every entry.
Applying \eqref{eq:gaussian-kernel-derivative} with $b=2\beta-1$
bounds the convolution by a constant times
\[
 u^{1-k/2}P_{\beta u-w}Q(w,\cdot)(\mathbf z)
     =u^{1-k/2}Q(\beta u,\mathbf z),
\]
as required. For the bounded shifts, keep $w=u/2$ fixed and
differentiate the kernel at variance $\upsilon=u/2+d$ and mean shift
$\mathbf h$. Choose $b$ strictly between $1$ and $2\beta-1$.
For all sufficiently large $u$,
$\upsilon$ is proportional to $u$ and $b\upsilon$ is smaller than $U_*=\beta u-w$
by a fixed multiple of $u$. Completing the square gives
\[
 \gamma_{b\upsilon}(\mathbf y-\mathbf h)
 \le (U_* /(b\upsilon))^{r/2}\exp\!\bigl(|\mathbf h|^2/[2(U_*-b\upsilon)]\bigr)
                  \gamma_{U_*}(\mathbf y).
\]
The prefactor is uniformly bounded for $|d|+|\mathbf h|\le L$.
The same convolution therefore proves the shifted estimate.

\parhead{Global estimates.}
Apply all $k$ derivatives to the kernel in $P_uf$. The resulting
kernel integrates to zero, so we can replace $f(\mathbf z-\mathbf y)$
by $f(\mathbf z-\mathbf y)-f(\mathbf z)$. Bounding this difference
in absolute value by $M|\mathbf y|$ and setting
$\mathbf y=\sqrt u\,\mathbf x$ gives \eqref{eq:heat-global}.
One more variance derivative gives \eqref{eq:heat-qglobal}.

\parhead{Smoothing loss and variance comparisons.}
At fixed $\mathbf z$, the loss
$J(\sigma)=f(\mathbf z)-\mathbb E f(\mathbf z+\sigma\boldsymbol\eta)$
for $\boldsymbol\eta\sim N(\mathbf0,\mathbf I_r)$ is convex in
$\sigma$, nonnegative by Jensen's inequality, and zero at $\sigma=0$.
Its supporting line gives $J(\sigma)\le\sigma J'(\sigma)$ for
$\sigma>0$. At $\sigma=\sqrt u$ the right side equals
$2uQ(u,\mathbf z)$, which proves \eqref{eq:heat-loss} using
\eqref{eq:heat-qglobal}. Finally, for $0<w<u$,
\[
 \gamma_{u-w}\le\left(\frac{\beta u-w}{u-w}\right)^{r/2}\gamma_{\beta u-w},
 \qquad \partial_u\gamma_{u-w}\ge-\frac r{2(u-w)}\gamma_{u-w}.
\]
Integrate both inequalities against the nonnegative function
$Q(w,\cdot)$ and use \eqref{eq:heat-curvature}. Letting $w\downarrow0$
in the scalar factors gives \eqref{eq:heat-scale} and \eqref{eq:heat-lower}.
\end{proof}

The second correction involves variance derivatives at $\beta \upsilon$,
whereas the nonnegative terms in the residual use variance $\upsilon$.
The next lemma relates the derivatives at the larger variance
to the corresponding terms at $\upsilon$.

\begin{lemma}[A relative bound for the variance derivative]\label{lem:relative}
For a fixed $\mathbf z\in\mathbb R^r$, let $F(u)=P_ug(\mathbf z)$ for a
bounded nonnegative function $g$, or let $F(u)=Q(u,\mathbf z)$ from
Lemma~\ref{lem:heat}. For $\upsilon>0$ and $1\le\beta\le9/8$,
\begin{equation}\label{eq:relative-time}
 \sqrt \upsilon\,|F'(\beta \upsilon)|
 \le C_r\bigl[\upsilon^{-1/6}F(\upsilon)+\upsilon^{-3/2}F(2\upsilon)\bigr].
\end{equation}
In particular, for $\upsilon\ge\lambda t$ with fixed $\lambda>0$ and every
$\omega>0$, for all sufficiently large $t$ we have
$\sqrt t\,|F'(\beta \upsilon)|\le\omega F(\upsilon)+Ct^{-3/2}$.
Here $C$ depends only on $r,\lambda$ and the bound on $g$ or on the
slopes of $f$.
\end{lemma}

Lemma~\ref{lem:relative} lets us choose $\omega$ in
\eqref{eq:upper-B2-bound} small enough for each nonnegative term
to absorb the corresponding derivative term up to an error of
order $t^{-3/2}$. These errors sum to a constant over the selling
horizon.

\begin{proof}
Fix $b_*$ strictly between $9/8$ and $8/7$.
A variance derivative is half a Laplacian, so
\eqref{eq:gaussian-kernel-derivative} bounds $\upsilon|\partial_u\gamma_u|_{u=b\upsilon}$
by a constant times $\gamma_{8\upsilon/7}$ uniformly for $1\le b\le b_*$.
The Gaussian density formula gives
$\gamma_{8\upsilon/7}=c_r\gamma_{\upsilon}^{3/4}\gamma_{2\upsilon}^{1/4}$.
The weighted arithmetic--geometric mean inequality then gives
\[
 \left.\sqrt \upsilon\,|\partial_u\gamma_u|\right|_{u=b\upsilon}
 \le C_r(\upsilon^{-1/6}\gamma_{\upsilon})^{3/4}(\upsilon^{-3/2}\gamma_{2\upsilon})^{1/4}
 \le C_r\bigl[\upsilon^{-1/6}\gamma_{\upsilon}+\upsilon^{-3/2}\gamma_{2\upsilon}\bigr].
\]
Integrating against $g$ proves \eqref{eq:relative-time} for $1\le b\le b_*$.

For $F=Q(\cdot,\mathbf z)$, fix $0<w<\upsilon$ in \eqref{eq:heat-curvature}
and apply the same inequality to the bounded nonnegative function
$Q(w,\cdot)$, with base variance $\upsilon-w$ and
$b=(\beta \upsilon-w)/(\upsilon-w)$. As $w\downarrow0$, this ratio tends to
$\beta\le9/8<b_*$ and lies in $[1,b_*]$ for small $w$. The two averages
on the right are $Q(\upsilon,\mathbf z)$ and $Q(2\upsilon-w,\mathbf z)$.
Taking the limit as $w\downarrow0$ in this inequality proves
\eqref{eq:relative-time}.

For $\upsilon\ge1$, $F(2\upsilon)$ is uniformly bounded by $\|g\|_\infty$ in
the first case and by \eqref{eq:heat-qglobal} in the second. If
$\upsilon\ge\lambda t$, the factor $\upsilon^{-1/6}$ can be made small enough to
give the stated coefficient $\omega$.
\end{proof}

\section{The online benchmark and earlier Bellman comparisons}\label{subsec:benchmark-discussion}

We prove Proposition~\ref{prop:benchmark-gaps} using two examples
that isolate different sources of error. The fluid LP ignores
fluctuations in demand, whereas the random LP uses future choices
to rank assortments.
We also compare the revenue of the random LP with that of an
informed controller who can revise the assortment after each purchase.

\subsection{The fluid gap as a sum of Bellman residuals}
\label{subsec:fluid-benchmark-calculation}

In the one-product example of Section~\ref{subsec:benchmark-gaps},
$\phi(t,b)=\min\{b,t/2\}$. Start with $T/2$ units for even $T$ and
offer the product until stock runs out. The fluid residual under
this optimal online policy is
\[
 e_\phi(t,b;S^*)=\tfrac14\mathbf1\{2b=t>0\}.
\]
At $b=t/2>0$, revenue plus the next fluid value is $b$ after a
purchase and $b-1/2$ otherwise, each with probability $1/2$.
At other integer states, a common affine function attains the
current and next fluid values, so the residual is zero.

Couple the policy to independent potential purchases of probability
$1/2$. After $2k<T$ periods, $2b=t>0$ holds precisely when $k$
potential purchases have occurred, leaving $T/2-k>0$ units.
Equality is impossible after an odd number of periods. Since the
terminal fluid value vanishes, \eqref{eq:overview-telescope} gives
\begin{equation*}
 \phi(T,T/2)-V_T^*(T/2)
 =\frac14\sum_{k=0}^{T/2-1}\frac{\binom{2k}{k}}{4^k}
 =\frac T4\frac{\binom{T}{T/2}}{2^T}
 \sim\sqrt{T/(8\pi)}.
\end{equation*}
The second equality follows by induction on even $T$. Stirling's
formula gives the first claim of Proposition~\ref{prop:benchmark-gaps}. Thus the expected number of
visits to states with $2b=t>0$ is of order $\sqrt T$.

\subsection{The random LP and the value of future choice information}
\label{subsec:q-benchmark-calculation}

\paragraph{Random LP formulation.}
Following \citet{vera2021online}, we use a single draw
$U_k\sim\operatorname{Unif}[0,1)$ to represent customer $k$'s
potential choices under all assortments, with independent draws
across customers. Let $I=I(\mathbf b_0)$. For each $S\subseteq I$,
partition $[0,1)$ into consecutive left-closed, right-open intervals
of lengths $p_0(S),\ldots,p_m(S)$ in that order.
Let $J_k(S)$ be the index of the interval containing
$U_k$, where index zero denotes no purchase. For $T\ge1$, the
entries of the random matrix $\mathbf Q(T)$ are
\[
 Q_{j,S}(T)=\frac1T\sum_{k=1}^T\mathbf1_{\{J_k(S)=j\}},
 \qquad j\in I,\quad S\subseteq I.
\]
For each realization of $\mathbf Q(T)$, the random LP chooses the
duration $y_S$ of each assortment $S$ by solving
\begin{equation*}
 \begin{aligned}
 P_T(\mathbf b_0,\mathbf Q(T))
   =\max_{\mathbf y\ge\mathbf0}\quad
   &\sum_{S\subseteq I}y_S\sum_{j\in S}r_j Q_{j,S}(T)\\
 \text{subject to}\quad
   &\sum_{S\subseteq I}y_S\sum_{j\in S}\mathbf a_j Q_{j,S}(T)
        \le\mathbf b_0,\\
   &\sum_{S\subseteq I}y_S=T .
 \end{aligned}
\end{equation*}
The benchmark averages the optimal value over customer draws,
\[
 \mathcal B_T^Q(\mathbf b_0)
 =\mathbb E\!\left[P_T(\mathbf b_0,\mathbf Q(T))\right].
\]
Since $\mathbb E[Q_{j,S}(T)]=p_j(S)$, replacing $\mathbf Q(T)$
by its mean before optimizing recovers the fluid LP
\eqref{eq:assortment-lp}. Optimizing first allows the durations
to depend on the realized choice proportions.

\paragraph{Benchmark gap in Example~\ref{ex:offline-information-gap}.}
With $T$ units for $T$ customers, all assortments remain feasible
throughout the horizon. Offering product~1 alone or
both products earns one dollar in expectation, whereas offering
product~2 alone earns $2/3$.

Under the coupling above, the purchase events for $\{1\}$, $\{2\}$,
and $\{1,2\}$ have respective thresholds $U_k\ge1/2$, $U_k\ge1/3$,
and $U_k\ge1/4$. Resource use is therefore ordered almost surely,
with strict inequalities in expectation. The example satisfies
both overlap conditions in \citet{vera2026erratum} even though
two assortments maximize expected revenue.

Let $R_S$ be the total revenue from offering $S$ to all $T$ customers.
The random LP assigns each period allocated to $S$ revenue $R_S/T$.
Every assortment consumes at most one unit, so the LP can allocate all
$T$ periods to a maximizer of $R_S$. The full assortment earns
at least as much as $\{2\}$ on every draw. Thus, with
$D_T=R_{\{1\}}-R_{\{1,2\}}$,
\[
 \mathcal B_T^Q(T)-V_T^*(T)
 =\mathbb E\max\{R_{\{1\}},R_{\{1,2\}}\}-T
 =\tfrac12\mathbb E|D_T|.
\]
For $U_k<1/4$ both assortments earn zero. For $1/4\le U_k<1/2$ only
the full assortment sells product~1. For $U_k\ge1/2$ the singleton
sells product~1 and the full assortment sells product~2.
The resulting differences $0,-2,1$ have probabilities $1/4,1/4,1/2$,
respectively. Each difference has mean zero, variance $3/2$, and
fourth moment $9/2$. Since the differences are independent across
customers, the second and fourth moments of their sum are
$\mathbb E D_T^2=3T/2$ and $\mathbb E D_T^4=(27T^2-9T)/4$.
Applying H\"older's inequality in the form
$\mathbb E|D_T|\ge(\mathbb E D_T^2)^{3/2}/(\mathbb E D_T^4)^{1/2}$
and then Cauchy--Schwarz for the upper bound gives
\begin{equation*}
 \sqrt{T/8}\le \mathcal B_T^Q(T)-V_T^*(T)\le\sqrt{3T/8}.
\end{equation*}
By the central limit theorem $D_T/\sqrt T$ converges in distribution
to $N(0,3/2)$. The bounded second moments imply uniform integrability
of the absolute values, proving the second claim of
Proposition~\ref{prop:benchmark-gaps},
\begin{equation}\label{eq:q-benchmark-gap}
 \mathcal B_T^Q(T)-V_T^*(T)=\sqrt{3T/(4\pi)}+o(\sqrt T).
\end{equation}

The informed controller in \citet{vera2021online} can use
$\mathbf Q(T)$ before the first offer to identify a maximizer of $R_S$.
Committing to that assortment earns the random-LP value on every
realization. Hence the optimal expected revenue $V_T^{\mathrm{off}}$
of this controller satisfies
\begin{equation}\label{eq:offline-information-gap}
 V_T^{\mathrm{off}}-V_T^*(T)
 \ge \mathcal B_T^Q(T)-V_T^*(T)\ge\sqrt{T/8}.
\end{equation}
The leading constant in \eqref{eq:q-benchmark-gap} applies to the
random LP. The controller may also revise its offers as customers arrive.

The random-LP gap remains of order $\sqrt T$ under any fixed coupling of potential
choices across assortments that is independent and identically
distributed across customers. The single-period revenues under
$\{1\}$ and $\{1,2\}$ have standard deviations $1$ and $1/\sqrt2$.
Their difference thus has standard deviation at least $1-1/\sqrt2$.
The random LP can always choose the better of these two assortments, so
the same central limit argument gives a lower bound of order $\sqrt T$.
For the upper bound, $\mathbb E R_S\le T$ for every $S$ and
$\sum_S\mathbb E|R_S-\mathbb E R_S|=O(\sqrt T)$.

\subsection{Resource ordering and the informed benchmark}
\label{subsec:assortment-ordering}
\label{rem:jensen-correction}

RABBI-T, the revised assortment policy of \citet{vera2026erratum}, randomizes
over assortments whose LP durations meet a threshold. Their analysis
requires two conditions on how assortments use shared resources.
Example~\ref{ex:bundle} violates both conditions, so its square-root regret falls outside
the scope of their result.

Example~\ref{ex:offline-information-gap} satisfies both conditions
and illustrates a different source of a square-root gap. The online
seller attains optimal revenue by offering either of the two optimal
assortments throughout the selling horizon. Knowing customers' choices in
advance lets the random LP select the more profitable assortment
for each realization, yielding the benchmark gap in
\eqref{eq:q-benchmark-gap}. An informed controller can earn at least
as much, giving the lower bound in \eqref{eq:offline-information-gap}.

\section{Numerical methods}
\label{app:numerical-details}

\subsection{Backward recursion for the re-solving policies}
\label{subsec:numerical-N-details}

We use MATLAB R2024b for all experiments and Gurobi
12.0.1 through its MATLAB interface for numerical LP solves.
For Table~\ref{tab:secondary-lp-all-policies}, we check optimal
revenue and both sales extrema against the four-assortment LP at
3,005 inventory ratios. We also check the compact LP at 101 ratios.
The backward recursions use the analytical solutions below.

\paragraph{The default solution.}
We order the compact LP rows by nonnegativity, demand and resource
constraints. The default solution uses the first primal and dual
feasible basis in lexicographic order of row indices. For the data
passes, we retain product order for equal ratios and favor the larger
assortment in a tie for largest weight. Eliminating $q_0$ at $b_0=T$ and suppressing the resource
constraint, which duplicates the first MNL constraint, gives
\[
 \max_{\mathbf q\ge\mathbf0}\;2q_1+q_2
 \quad\text{subject to}\quad
 2q_1+q_2\le1,\qquad q_1+2q_2\le1.
\]
All revenue optima lie on the line segment
\begin{equation*}
 \mathcal F_{\mathrm{pass}}
 =\left\{\mathbf q=((1-z)/2,z)^\top:0\le z\le1/3\right\}.
\end{equation*}
Both endpoints have three active constraints in two variables when
we count the duplicate row. Every point earns one dollar per period,
but expected sales increase from $1/2$ to $2/3$ as $z$ increases.
The default ordering selects $\mathbf q^{\mathrm P}=(1/2,0)^\top$ and
the sales objective selects $\mathbf q^{\mathrm L}=(1/3,1/3)^\top$.
These give the initial offers $\{1\}$ and $\{1,2\}$, respectively.

\paragraph{Policy evaluation.}
For each of the five re-solving policies $\nu$, let
$q_{j,t}^{\nu}(b)$ denote the purchase probability of product $j$,
averaged over the policy's choice of offer. We evaluate the
policy by backward recursion using
\begin{equation*}
 V_t^\nu(b)=V_{t-1}^\nu(b)
 +\sum_{j:a_j\le b}q_{j,t}^{\nu}(b)
 \bigl[r_j+V_{t-1}^\nu(b-a_j)-V_{t-1}^\nu(b)\bigr],
 \qquad (a_1,a_2)=(2,1).
\end{equation*}
The boundary conditions for this recursion are $V_0^\nu(b)=V_t^\nu(0)=0$.
For the optimum, we maximize over feasible assortments at each state.
Let $x=b/t$ denote the remaining inventory per customer. When $b\ge2$,
both solutions give $(0,x)^\top$ for $x\le1/2$. For $x>1/2$ the
basis convention gives
\[
 \mathbf q^{\mathrm P}=(\min\{x,1\}/2,0)^\top,\qquad
 \mathbf q^{\mathrm L}=
 \begin{cases}
 ((2x-1)/3,(2-x)/3)^\top,&1/2<x<1,\\
 (1/3,1/3)^\top,&x\ge1.
 \end{cases}
\]
With one unit left, both solutions give $(0,\min\{x,1/2\})^\top$.
For $b\ge2t$, all five rules and the optimum earn $t$ in expectation.

For Table~\ref{tab:secondary-lp-all-policies}(a), the backward
recursions integrate over all offer and purchase outcomes for the
five re-solving policies. These calculations use double precision
and incur no sampling error. For panel~(b), we subtract $V_T^*(T)$
from $T$ and from $W(T,T)$ in \eqref{eq:lower-sales-benchmarks}
before rounding.
Figure~\ref{fig:regret-secondary-lp} plots the five re-solving policies in
Table~\ref{tab:secondary-lp-all-policies}.

\begin{figure}[!htbp]
\centering
\includegraphics[width=\textwidth]{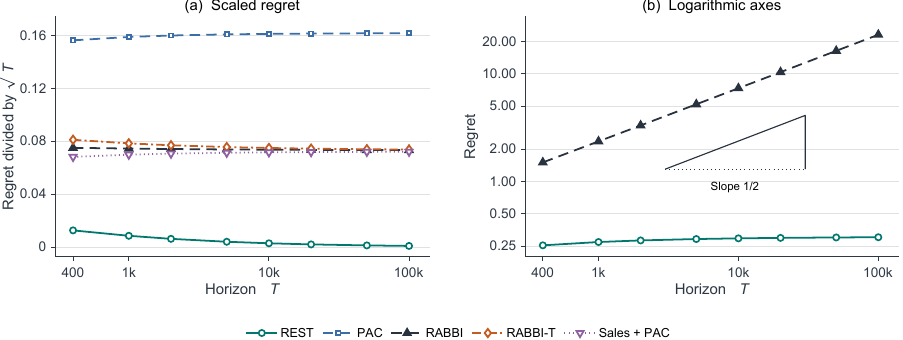}
\caption{Regret of the five re-solving policies in the data pass example.
(a) Regret divided by $\sqrt T$. The curves for RABBI, RABBI-T,
and Sales + PAC nearly overlap. (b) Regret of RABBI and the REST
policy on log--log axes. A slope of $1/2$ indicates square-root growth.}
\label{fig:regret-secondary-lp}
\end{figure}

\paragraph{Changing the order of the rows.}
For $b\ge2$ label the compact constraints $N_1,N_2$ for
nonnegativity, $M_1,M_2$ for the two MNL rows in the order above, and $R$ for
$2q_1+q_2\le x$. By default, we consider the rows in the order
$(N_1,N_2,M_1,M_2,R)$.
With $(M_2,M_1,R,N_1,N_2)$, the first primal and dual feasible
pair is $(M_2,M_1)$ for $x\ge1$, $(M_2,R)$ for $1/2\le x<1$,
and $(R,N_1)$ for $x<1/2$. Solving these pairs gives exactly
$\mathbf q^{\mathrm L}$. With $(N_2,N_1,M_1,M_2,R)$, the first
pair is $(N_2,M_1)$ for $x\ge1$ and $(N_2,R)$ otherwise, giving
$(\min\{x,1\}/2,0)^\top$. This minimizes sales at every such state.

Starting at even $b_0=T$, RABBI with the minimum-sales solution
offers only product~1 when $2b\ge t$ and otherwise offers nothing. Because each sale consumes two units, the remaining
inventory stays even.

\FloatBarrier
\subsection{Regret estimation for FOST}
\label{app:lp-free-evaluation}

\paragraph{Computing regret.}
Let $b$ be integer inventory in the data pass example. For $b\ge1$
define $d_t(b)=1-V_t^*(b)+V_t^*(b-1)$, with $d_0(b)=1$.
At $b\ge2$, write $d=d_{t-1}$. Relative to offering nothing and
continuing optimally, the gains from $\{1\},\{2\},\{1,2\}$ are
\[
 \frac{d(b)+d(b-1)}{2},\qquad \frac{d(b)}{2},\qquad
 \frac{2d(b)+d(b-1)}{3},
\]
respectively. When $d$ is nonnegative and nondecreasing, the third
gain is largest. At $b=1$ only the small pass can be sold and the
best gain is $d(1)/2$. Subtracting adjacent Bellman equations gives
\[
 d_t(1)=\frac{d(1)}2,\qquad
 d_t(2)=\frac{d(2)}3+\frac{d(1)}6,\qquad
 d_t(b)=\frac{d(b)+d(b-1)+d(b-2)}3\quad(b\ge3).
\]
These formulas preserve nonnegativity and monotonicity, including at
the first three stocks. Induction thus proves the maximizing rule.
We recover $V_t^*(b)=b-\sum_{j=1}^b d_t(j)$.

In the data pass example, the capacity row of $\mathbf B$ is
$\sqrt\gamma(2,1)$ and the demand rows are $(2,1)$ and $(1,2)$.
We compute $L$ from these three rows. The three bins have width
$1/9$, and we check them in the order $2,1,0$. We retain the
iterate on each simulated path and deduct the actual purchase
from stock. At each visited state we charge the largest
gain less the gain of the chosen offer. This is
$e_{V^*}(\mathbf s;S)$, so we need only record deviations from the
maximizing rule. We average the resulting path totals and divide their
sample standard deviation by the square root of the number of paths
to obtain the standard error. No Bellman value enters the online
decision. Table~\ref{tab:lp-free-check} reports the estimates and
standard errors for both experiments in Section~\ref{sec:numerics}.

\begin{table}[!tb]
\centering
\caption{Simulation estimates for Tables~\ref{tab:secondary-lp-all-policies}(a)
and~\ref{tab:network-horizons}, with standard errors in parentheses.
Airline gaps equal the Gaussian benchmark $W_I$ less policy revenue.}
\label{tab:lp-free-check}
\small
\setlength{\tabcolsep}{5pt}
\renewcommand{\arraystretch}{1.12}
\begin{tabular}{@{}rrrrr@{}}
\toprule
&\multicolumn{1}{c}{Data pass}&\multicolumn{3}{c}{Airline network}\\
\cmidrule(lr){2-2}\cmidrule(l){3-5}
$T$ & FOST regret & $\widehat W_I(T,\mathbf b_0)$ & REST gap & FOST gap\\
\midrule
400 & 0.032 ($9.77\times 10^{-4}$) & 474.74 (0.01) & 3.57 (0.49) & 5.50 (0.44) \\
1,000 & 0.034 ($1.04\times 10^{-3}$) & 1,195.25 (0.01) & 5.81 (0.59) & 6.01 (0.62) \\
2,000 & 0.037 ($1.12\times 10^{-3}$) & 2,398.57 (0.01) & 6.71 (0.88) & 6.99 (0.78) \\
5,000 & 0.041 ($1.15\times 10^{-3}$) & 6,010.25 (0.01) & 6.25 (0.99) & 7.39 (0.79) \\
10,000 & 0.041 ($1.13\times 10^{-3}$) & 12,031.32 (0.02) & 7.37 (0.88) & 8.03 (0.93) \\
20,000 & 0.044 ($1.16\times 10^{-3}$) & 24,073.15 (0.03) & 7.35 (0.99) & 6.88 (0.77) \\
50,000 & 0.042 ($1.13\times 10^{-3}$) & 60,200.87 (0.04) & 7.13 (1.03) & 8.79 (1.09) \\
100,000 & 0.040 ($1.12\times 10^{-3}$) & 120,409.77 (0.04) & 5.07 (0.83) & 5.42 (0.97) \\
\bottomrule
\end{tabular}
\end{table}

\subsection{Airline network experiments}
\label{subsec:timing-protocol}

\paragraph{Implementation.}
We run the airline experiments on a Mac with a 2.0~GHz Intel Core i5
processor and 32~GB of memory. In the MATLAB and Gurobi environment
of Appendix~\ref{subsec:numerical-N-details}, we use dual simplex
for the REST LPs with one solver thread and feasibility and
optimality tolerances of $10^{-9}$.
REST keeps $q_0$ as a variable in \eqref{eq:probability-lp}, so the
constraint matrix is sparse. We build both LPs once for each network.
In each period we update the inventory ratios and set the upper
bounds of unavailable products to zero. The second LP requires
revenue of at least $\bar R-10^{-9}\max\{1,\bar R\}$ and maximizes
sales, even when the first optimum is unique. REST then recovers the
nested solution and offers an assortment of largest weight,
choosing the smallest such assortment in a tie. FOST
uses the initialization and highest empty bin of Algorithm~\ref{alg:lp-free}.
For the revenue simulations in Table~\ref{tab:network-horizons}, we reuse a pair of optimal
Gurobi bases when product availability is unchanged and both basic
solutions remain feasible at the new right-hand sides. Reduced
costs are unchanged. We check up to 40 stored basis pairs before
solving both LPs again. The timing runs always solve both LPs
from scratch when a product is available.

\paragraph{Parameter selection.}
The pilot uses the 10-leg network with $T=2{,}000$ and paths separate
from those in Section~\ref{sec:numerics}. We screened initializations,
objective and penalty weights, step denominators and bin orders on
eight shared paths and used 24 further paths to refine the choice, comparing
mean shortfalls as defined below. The lowest mean shortfall on
these 24 paths occurred at $(c_\eta,c_z,\gamma)=(128,0.01,512)$.
For Section~\ref{sec:numerics}, we simplify the coefficients by
rounding $c_\eta$ to $100$ and preserving $c_\eta/\gamma=1/4$.
This gives $c_\eta c_z=1$ and a capacity row multiplier of $20$.

At $T=2{,}000$, leg~7 has the smallest ratio of seats to expected
use under the full assortment, with 39 seats for about 66 expected
requests, so it determines $\rho$. FOST initially offers $\NetFirst$ products and offers
all available products in $\NetFull$ of the $\NetActive$ periods
in which a sale is possible across the 30 paths.

\paragraph{Computing the Gaussian benchmark.}
At each horizon we solve the two initial LPs, fixing revenue at
the first optimum in the second LP. The resulting no-purchase
probability gives $\kappa=Tq_0$. We evaluate
\eqref{eq:H-variance-family} using 10,000 independent pairs of
antithetic draws $(\boldsymbol\eta,-\boldsymbol\eta)$.
For each draw, write
$\mathbf c=[\mathbf r-\mathbf A^\top\boldsymbol\lambda-\theta\mathbf1]_+$
and compute
\[
 M(\boldsymbol\eta)=
 \min_{\boldsymbol\lambda\ge\mathbf0,\;\theta=\mathbf v^\top\mathbf c}
 \bigl\{\boldsymbol\lambda^\top\mathbf b_0+T\theta+
 \sqrt\kappa\,\boldsymbol\eta^\top\mathbf c\bigr\}.
\]
This minimum includes all dual vertices by \eqref{eq:vertex-balance}.
Conversely, the feasible prices form the union of the dual faces on
which an assortment is tight. On each such face the signs of the
adjusted margins are fixed up to ties, so $\mathbf c$ is affine
and the minimum is attained at a vertex. Thus this formulation
computes the minimum in \eqref{eq:H-variance-family} without
enumerating the vertices.

We first relax each positive-part equality to its two lower bounds.
If an equality fails at the LP optimum, we solve the full problem
with a binary variable per product selecting the active branch.
Since resource use is binary, we can cap each resource price at
$r_{\max}$ without changing any positive margin or increasing the
objective. Also $0\le c_j\le r_j$. Gurobi solves both formulations.
We average $[M(\boldsymbol\eta)+M(-\boldsymbol\eta)]/2$ over pairs
to obtain $\widehat W_I$.

\paragraph{Estimating the revenue gaps.}
For Table~\ref{tab:network-horizons}, we use 30 independent sequences
of uniform random variables, independent of the Gaussian draws.
At horizon $T$, the policies share the first $T$ draws of each sequence. Given its own offer, each
policy samples the MNL outcome by inverse transform in product index
order, with no purchase last. It then updates its own inventory.

Let $(\boldsymbol\lambda,\theta)$ be optimal dual prices at the
initial state, so that $\phi(T,\mathbf b_0)=
\boldsymbol\lambda^\top\mathbf b_0+T\theta$.
Let $\mathbf b_{\rm end}^\nu$ denote unsold inventory and $S_k^\nu$
the offer to customer $k$ under policy $\nu$. On each path we record
\[
 D^\nu=\boldsymbol\lambda^\top\mathbf b_{\rm end}^\nu+
 \sum_{k=1}^T\bigl[\theta+\boldsymbol\lambda^\top\mathbf a(S_k^\nu)
                          -R(S_k^\nu)\bigr].
\]
The summand is the dual slack of the offer at the initial prices.
By \eqref{eq:assortment-data}, conditional on the offer and history,
the expected resource use and revenue are $\mathbf a(S_k^\nu)$ and
$R(S_k^\nu)$. Summing over customers gives
$\mathbb E D^\nu=\phi(T,\mathbf b_0)-V_T^\nu(\mathbf b_0)$.
Writing $\bar D^\nu$ for the mean over the 30 paths, we estimate
the gap to the Gaussian benchmark by
\[
 \widehat W_I(T,\mathbf b_0)-\phi(T,\mathbf b_0)+\bar D^\nu .
\]
Both policies use the same $\widehat W_I$. For the standard errors
in Table~\ref{tab:lp-free-check}, we add the sample variance of the
Gaussian pair averages divided by 10,000 to the sample variance of
$D^\nu$ divided by 30 and take the square root. To compare realized
revenues in Section~\ref{subsec:decision-times}, we divide the
absolute difference of the two sample means by the REST mean.
The two percentages reported there are the maxima over the eight
horizons, rounded up to the next hundredth of a percentage point.

\paragraph{Sensitivity to the parameter choice.}
For comparisons of FOST variants, we report mean fluid shortfalls
$\bar D^\nu$ because the Gaussian correction is common to all variants
on each network. We use 2,000 additional paired paths at $T=2{,}000$.
For a reference specification, set $c_\eta=c_z=\gamma=1$, use the squared
Frobenius norm for $L$, and choose the lowest empty bin. Its estimated
shortfall is $\StartFull$ from the unscaled initial vector and
$\StartZero$ from zero, so the initialization alone changes it by
less than $0.02$. With the coefficients in Section~\ref{sec:numerics},
the spectral norm and highest empty bin, the shortfall is $\NewZero$
from zero and $\StartFinal$ from the scaled start, a reduction of
about $2.09$. Relative to the unscaled
reference policy, Algorithm~\ref{alg:lp-free} reduces regret by an
estimated $\HoldGain$ (paired standard error $\HoldError$).

To measure the cost of simplifying the pilot coefficients, we
generated ten additional $(10,50)$ networks and simulated 40 paired
paths per network. We held the initialization rule, spectral norm
formula and bin order fixed. The mean shortfall was $\OtherPilot$
with the pilot coefficients and $\OtherFinal$ with the coefficients
in Section~\ref{sec:numerics}. The ten paired differences in unrounded network means give an
average increase of $\OtherDiff$ (standard error $\OtherSE$).

\paragraph{Timing.}
For Tables~\ref{tab:network-horizons} and~\ref{tab:lp-free-results},
we generate a separate inventory path by offering every available
product to each customer. Both policies process the same $T$ states.
We time the construction of both REST models, all Gurobi calls
through the MATLAB interface and the recovery of offers. For FOST
we include the scaled start, a dense spectral norm calculation and
all updates and offer decisions. We exclude the offline benchmark calculation, instance and path
generation, and a short warm-up. At each network size and
horizon we time one complete REST run and five complete FOST runs.
Each FOST run recomputes $L$. We report the median total for FOST.
For Table~\ref{tab:lp-free-results}, we kept the REST timings and
timed FOST in a separate run on the same machine and inventory paths.
The two tables share the same timing observations at
$(d,m,T)=(10,50,2{,}000)$.
\FloatBarrier

\section{Proof of the constant regret guarantee for FOST}\label{app:lp-free}

Fix the model and $c_\eta,c_z,\gamma>0$ independently of the horizon
and inventory.
All vector norms are Euclidean unless indicated otherwise. Constants
may depend on the model and the fixed parameters, and $C$ may change
between inequalities.
The argument compares entire optimal faces. It does not require
a continuous choice of a particular optimal basis.

\subsection{Sensitivity of the two optimal faces}\label{app:lp-free-faces}

We use the error bound of \citet{hoffman1952approximate}. For a fixed
matrix $\mathbf M$ and any $\mathbf u$ such that
$P(\mathbf u)=\{\mathbf x:\mathbf M\mathbf x\le\mathbf u\}$ is nonempty,
there exists $H_{\mathbf M}\ge1$, independent of $\mathbf u$, with
\begin{equation}\label{eq:lp-free-hoffman}
 \operatorname{dist}(\mathbf y,P(\mathbf u))
 \le H_{\mathbf M}\|[\mathbf M\mathbf y-\mathbf u]_+\|.
\end{equation}
For completeness, let $\mathbf p$ be the projection of $\mathbf y$
onto $P(\mathbf u)$. The vector $\mathbf y-\mathbf p$ lies in the cone
generated by the active row normals. Otherwise a separating direction
gives a feasible small step from $\mathbf p$ that reduces the distance.
If $\mathbf y\ne\mathbf p$, eliminate dependent generators to write
$\mathbf y-\mathbf p=\mathbf M_J^\top\boldsymbol\lambda$ for independent
active rows $J$ and $\boldsymbol\lambda\ge\mathbf0$. Indeed, given a
dependence, subtract a multiple of it from the positive coefficients
until at least one vanishes, choosing its sign to allow such a decrease.
Then $\|\boldsymbol\lambda\|\le C_J\|\mathbf y-\mathbf p\|$ by full
row rank, and
\[
 \|\mathbf y-\mathbf p\|^2
 =\boldsymbol\lambda^\top(\mathbf M_J\mathbf y-\mathbf u_J)
 \le C_J\|\mathbf y-\mathbf p\|\,
       \|[\mathbf M\mathbf y-\mathbf u]_+\|.
\]
There are finitely many row sets $J$, proving \eqref{eq:lp-free-hoffman}.
In particular the Hausdorff distance $d_H$ between two nonempty compact
sets of this form is at most $H_{\mathbf M}\|\mathbf u-\mathbf u'\|$,
by applying the bound in both directions.

For the feasible set $\mathcal P_k$ of Section~\ref{subsec:lp-free-policy}, write
\[
 G_k=\max_{\mathbf x\in\mathcal P_k}\mathbf g^\top\mathbf x,\quad
 \mathcal R_k=\{\mathbf x\in\mathcal P_k:\mathbf g^\top\mathbf x\ge G_k\},
 \quad U_k=\max_{\mathbf x\in\mathcal R_k}\mathbf v^\top\mathbf x .
\]
Thus $\mathcal F_k=\{\mathbf x\in\mathcal R_k:\mathbf v^\top\mathbf x\ge U_k\}$.
All three sets are nonempty and compact because $\mathcal P_k$ contains
$\mathbf0$ and is a closed subset of the unit box.

\begin{lemma}[Movement of the target set]\label{lem:lp-free-motion}
Along every feasible path the consecutive optimal sets satisfy
$d_H(\mathcal F_k,\mathcal F_{k+1})\le C/t$ for $t\ge2$, even if a
purchase makes several products unavailable.
\end{lemma}
\begin{proof}
The box upper bound for a product can drop from one to zero at a
stockout. For this comparison only, replace it by
\[
 u_{k,j}=
 \begin{cases}
 \displaystyle\min\left\{1,\min_{i:a_{ij}>0}
                 \frac{b_i}{t a_{ij}v_j}\right\},&j\in I(\mathbf b),\\
 0,&j\notin I(\mathbf b),
 \end{cases}
 \qquad \min\varnothing=+\infty .
\]
For available $j$ the resource constraints imply these bounds, so
$\mathcal P_k$ is unchanged. For any fixed $M\ge0$, the rate
$\min\{M,b_i/t\}$ changes by at most $C_M/t$. Indeed, if the cap binds
at both dates the change is zero. Otherwise $b_i\le Mt+\bar a_i$ and
\[
 \left|\frac{b_i-a_{iJ}}{t-1}-\frac{b_i}{t}\right|
 \le\frac{b_i/t+\bar a_i}{t-1},
\]
where $J=0$ covers a no-purchase. This proves the bound for
$\mathbf h_k$ and for $u_{k,j}$ while $j$ remains available, using
$M=a_{ij}v_j$ in each positive resource ratio. If $j$ becomes
unavailable, some $i$ satisfies $b_i-a_{iJ}<a_{ij}$ with $a_{ij}>0$.
Then $u_{k,j}\le(a_{ij}+\bar a_i)/(t a_{ij}v_j)$ before the purchase.
Unavailable products never return.

The capacity rows and their right-hand sides both contain the
fixed factor $\sqrt\gamma$, which multiplies the bound on the
change in those components by $\sqrt\gamma$. Thus the constraint
matrix is fixed and the right-hand side changes
by $O(1/t)$. Hence \eqref{eq:lp-free-hoffman} bounds
$d_H(\mathcal P_k,\mathcal P_{k+1})$ by $C/t$. The corresponding
change in $G_k$ is at most $\|\mathbf g\|d_H(\mathcal P_k,\mathcal P_{k+1})$.
Append the row $-\mathbf g^\top$ with right-hand side $-G_k$.
The same argument bounds the movement of $\mathcal R_k$ and the change
in $U_k$ by $C/t$. Appending $-\mathbf v^\top$ with right-hand side
$-U_k$ proves the result for $\mathcal F_k$.
\end{proof}

\begin{lemma}[Objective gap for a decreasing sales bonus]\label{lem:lp-free-gap}
There exist $a>0$, $z_*>0$, and $C<\infty$ such that for all $k$,
$\mathbf y\in\mathcal X_k$, $\mathbf p\in\mathcal F_k$, and $0<z\le z_*$,
\begin{equation}\label{eq:lp-free-sharp}
 (\mathbf g+z\mathbf v)^\top(\mathbf p-\mathbf y)
 \ge az\operatorname{dist}(\mathbf y,\mathcal F_k)
     -C\|[\mathbf B\mathbf y-\mathbf h_k]_+\|.
\end{equation}
\end{lemma}
\begin{proof}
Use the original box rows in $\mathcal X_k$. Let $H_0,H_1,H_2$ be
the constants in \eqref{eq:lp-free-hoffman} for $\mathcal P_k$,
$\mathcal R_k$ and $\mathcal F_k$, respectively. These matrices are
fixed, including the objective rows. At $\mathbf y'\in\mathcal P_k$
let $d_g=G_k-\mathbf g^\top\mathbf y'$ and $d_v=U_k-\mathbf v^\top\mathbf y'$.
Although $d_g\ge0$, the sales shortfall $d_v$ can be negative. A closest
point of $\mathcal R_k$ is within $H_1d_g$ of $\mathbf y'$ and has
sales at most $U_k$. Consequently
\[
 [-d_v]_+\le \|\mathbf v\|H_1d_g,\qquad
 \operatorname{dist}(\mathbf y',\mathcal F_k)
 \le H_2(d_g+[d_v]_+).
\]
For $0<z\le z_*=(1+\|\mathbf v\|H_1)^{-1}$ this gives
\[
 d_g+zd_v\ge(1-z\|\mathbf v\|H_1)d_g+z[d_v]_+
 \ge (z/H_2)\operatorname{dist}(\mathbf y',\mathcal F_k).
\]
For general $\mathbf y\in\mathcal X_k$, take $\mathbf y'$ to be its
projection onto $\mathcal P_k$. The box rows have zero violation, so
$\|\mathbf y-\mathbf y'\|\le H_0\|[\mathbf B\mathbf y-\mathbf h_k]_+\|$.
The triangle inequality gives \eqref{eq:lp-free-sharp} with $a=1/H_2$
and $C=H_0(\|\mathbf g\|+\|\mathbf v\|+a)$.
\end{proof}

\subsection{Tracking the optimal set along every purchase path}
\label{app:lp-free-tracking}

\begin{lemma}[Pathwise tracking]\label{lem:lp-free-tracking}
Suppose Algorithm~\ref{alg:lp-free} uses
$\eta_k=c_\eta\ell_k^{-\alpha}$ and $z_k=c_z\ell_k^{-\beta}$ with
$0<\beta<\alpha$ and $\alpha+\beta<1$. Then
\[
 \operatorname{dist}(\mathbf x_k,\mathcal F_k)
 \le K\ell_k^{-(\alpha-\beta)}\qquad (1\le k\le T)
\]
along every feasible purchase path, with $K$ depending only on the
model, the three fixed parameters and the two exponents.
\end{lemma}

\begin{proof}
Let $D_k$ and $E_k$ be the distances to $\mathcal F_k$ from
$\widetilde{\mathbf x}_k$ and $\mathbf x_k$, respectively. In one step
write $\mathbf y=\widetilde{\mathbf x}_k$, $\mathbf w=\mathbf w_k$,
$\eta=\eta_k$, $z=z_k$, and $\mathbf f=\mathbf g+z\mathbf v$.
For the capacity block of $\mathbf w$, the factor $\sqrt\gamma$
can be taken outside the positive part. Thus $\mathbf B^\top\mathbf w$
contains the term
$\gamma\mathbf D\mathbf A^\top
[\mathbf A\mathbf D\mathbf y-\min\{\mathbf b/t,\bar{\mathbf a}\}]_+$.
Take a nearest point $\mathbf p\in\mathcal F_k$ to $\mathbf y$.
Since $\mathbf B\mathbf p\le\mathbf h_k$,
$\mathbf w^\top\mathbf B(\mathbf y-\mathbf p)\ge\|\mathbf w\|^2$.
Projection onto $\mathcal X_k$ fixes $\mathbf p$. Nonexpansiveness gives
\begin{align*}
 E_k^2
 &\le D_k^2-\frac{2\eta}{L}\mathbf f^\top(\mathbf p-\mathbf y)
       -\frac{2}{L}\|\mathbf w\|^2
       +\frac{\|\eta\mathbf f-\mathbf B^\top\mathbf w\|^2}{L^2}\\*
 &\le D_k^2-\frac{2\eta}{L}\mathbf f^\top(\mathbf p-\mathbf y)
       -\frac{1}{2L}\|\mathbf w\|^2+\frac{3\eta^2}{L^2}\|\mathbf f\|^2 .
\end{align*}
The second line uses
$\|\mathbf B^\top\mathbf w\|^2\le\|\mathbf B\|_2^2\|\mathbf w\|^2
=L\|\mathbf w\|^2$ and
$\|\mathbf u+\mathbf h\|^2\le3\|\mathbf u\|^2+\tfrac32\|\mathbf h\|^2$.
Any fixed $L\ge\|\mathbf B\|_2^2$ suffices, with constants that
may depend on $L$.
For $\ell_k$ sufficiently large, $z\le z_*$. By
Lemma~\ref{lem:lp-free-gap} the contribution from infeasibility is at most
$2C\eta\|\mathbf w\|/L-\|\mathbf w\|^2/(2L)\le2C^2\eta^2/L$.
Since $\|\mathbf f\|\le\|\mathbf g\|+\|\mathbf v\|$, we obtain
\begin{equation}\label{eq:lp-free-drift}
 E_k^2\le D_k^2-c\eta zD_k+C_0\eta^2,\qquad c=2a/L>0 .
\end{equation}

Set $M=\max\{1,2C_0/c\}$. If $D_k\ge M\eta/z$, then
$E_k^2\le D_k^2-(c/2)\eta zD_k$, and dividing the decrease by
$D_k+E_k\le2D_k$ gives $E_k\le D_k-(c/4)\eta z$.
If $D_k<M\eta/z$, recall that $z\le z_*\le1$. Then
\eqref{eq:lp-free-drift} gives
$E_k\le\sqrt{M^2+C_0}\,\eta/z$. For $k<T$, the next projection fixes
every point in $\mathcal F_{k+1}$. Even when products disappear,
Lemma~\ref{lem:lp-free-motion} therefore gives
\[
 D_{k+1}
 \le\operatorname{dist}(\mathbf x_k,\mathcal F_{k+1})
 \le E_k+d_H(\mathcal F_k,\mathcal F_{k+1})
 \le E_k+C_2/t .
\]
Write $p=\alpha-\beta$ and $q=\alpha+\beta$. The threshold and
the decrease involve different combinations of the coefficients,
\[
 \eta_k/z_k=(c_\eta/c_z)\ell_k^{-p},\qquad
 \eta_k z_k=c_\eta c_z\ell_k^{-q}.
\]
Since $t\ge\ell_k$ and $0<p<q<1$, we can fix $n_0\ge1$ such that
$z_k\le z_*$ and $C_2/t\le(c c_\eta c_z/8)\ell_k^{-q}$ whenever
$\ell_k\ge n_0$. Using $\ell_k^{-1}\le\ell_k^{-p}$ in the
small-distance case gives
\begin{equation}\label{eq:lp-free-recursion}
 D_{k+1}\le\max\{C_1\ell_k^{-p},\,D_k-c_1\ell_k^{-q}\},
\end{equation}
where $C_1=(c_\eta/c_z)\sqrt{M^2+C_0}+C_2$ and
$c_1=c c_\eta c_z/8>0$. The bound on the number
of initial and terminal periods can thus depend on the parameters.

To bound the distance at a given $k$, put $n=\ell_k\ge2n_0$ and
$h=\lfloor n/2\rfloor$. Since $k\ge n$ and successive $\ell_i$ differ
by at most one, $n/2\le\ell_i\le3n/2$ for $i=k-h,\ldots,k-1$,
including when this interval straddles the midpoint of the horizon.
With $A_n=C_1(n/2)^{-p}$ and $B_n=c_1(3n/2)^{-q}$,
iterating \eqref{eq:lp-free-recursion} gives
\[
 D_k\le\max\{A_n,D_{k-h}-hB_n\}\le\max\{A_n,\sqrt m-hB_n\}.
\]
The box diameter bounds $D_{k-h}$ for every initialization.
Because $hB_n$ tends to infinity, $D_k\le A_n$ for all sufficiently
large $n$. Equation~\eqref{eq:lp-free-drift} gives
$E_k\le D_k+c_\eta\sqrt{C_0}\,n^{-\alpha}=O(n^{-p})$.
Enlarging $K$ covers the remaining values of $n$ since $E_k\le\sqrt m$.
\end{proof}

\subsection{Recovering an assortment with a long duration}
\label{app:lp-free-duration}

\begin{lemma}[Duration from an empty interval]\label{lem:lp-free-duration}
Suppose $\mathbf u\in\mathcal F_k$ and
$\|\mathbf x_k-\mathbf u\|_\infty\le\varepsilon<\Delta/2$.
In the nested solution for $\mathbf u$ the assortment $S_k$ of
Algorithm~\ref{alg:lp-free} has duration at least
$t(1+\sum_{j\in S_k}v_j)(\Delta-2\varepsilon)$.
\end{lemma}
\begin{proof}
Let $u_0=1-\mathbf v^\top\mathbf u$. Since $0\le u_j\le u_0$,
$1=u_0+\sum_jv_ju_j\le u_0(1+\sum_jv_j)$, so $u_0\ge\underline p$.
At level $s\in(0,u_0)$ define $S(s)=\{j:u_j>s\}$. These assortments
are nested and contain only available products. Give each $S$ weight
\[
 \omega_S=\left(1+\sum_{j\in S}v_j\right)
      \int_0^{u_0}\mathbb I_{\{S(s)=S\}}\,ds .
\]
The weights sum to $u_0+\sum_jv_ju_j=1$. For each $j$, the MNL
denominator cancels and gives
$\sum_{S\ni j}\omega_Sp_j(S)=v_j\int_0^{u_0}\mathbb I_{\{u_j>s\}}\,ds
=v_ju_j$. Thus the durations $t\omega_S$ reproduce the resource use,
revenue and sales of $\mathbf u$.

Each of the $m$ coordinates marks at most one of $m+1$ bins.
Let $i$ be the largest unmarked index, $l=i\Delta$ and $r=(i+1)\Delta$.
Then $0\le l<r\le\underline p\le u_0$. No updated coordinate
lies in $[l,r)$, even if some estimates exceed $u_0$. Thus every
coordinate above the midpoint is at least $r$ and every other
coordinate is below $l$. Transferring the error bound to $\mathbf u$ gives
\[
 j\in S_k\ \Longrightarrow\ u_j\ge r-\varepsilon,\qquad
 j\notin S_k\ \Longrightarrow\ u_j\le l+\varepsilon .
\]
For every $s\in(l+\varepsilon,r-\varepsilon)\subseteq(0,u_0)$
we have $S(s)=S_k$. Integration gives the stated duration, including
when $S_k$ is empty or a coordinate equals the right endpoint.
The argument uses only that the bin is empty. Thus the choice of
the highest such bin preserves the same lower bound as the lowest.
\end{proof}

A long fluid duration does not make an assortment Bellman-optimal.
With one product, $a=r=v=1$, $t=5$ and $b=1$, the exact
fluid coordinate is $1/5$. Applying the offer rule to this coordinate
leaves the second bin of width $1/4$ empty, so the seller offers
nothing. The empty offer has fluid weight $3/5$, yet offering the
product now improves optimal expected revenue by $2^{-5}$ relative to
waiting one period.

\begin{proof}[Proof of Theorem~\ref{thm:lp-free}]
Take $\alpha=1/2$ and $\beta=1/4$ in Lemma~\ref{lem:lp-free-tracking}.
The rate is uniform in $\mathbf x_0\in[0,1]^m$ and hence covers the
inventory-dependent initialization of Algorithm~\ref{alg:lp-free}.
Let $N=\max\{1,\lceil(4K/\Delta)^4\rceil\}$, independent of $T$ and $\mathbf b_0$. Whenever $k>N$ and $t>N$,
a closest point of $\mathcal F_k$ is within $\Delta/4$ of $\mathbf x_k$
in Euclidean norm and hence also in maximum norm.
Lemma~\ref{lem:lp-free-duration} gives duration at least $t\Delta/2$ in
a revenue-optimal solution with maximum sales on $I(\mathbf b)$.
By Lemma~\ref{lem:perturbation} this solution attains $\phi_\zeta$ in the
original revenue units. The fixed $\zeta$ used to evaluate the solution is
independent of the varying $z_k$ in \eqref{eq:lp-free-penalty}.

Fix the original product set $I=\{1,\ldots,m\}$ throughout the comparison.
For $T>2N$, condition on the history of the first $N$ customers, including
the stored iterate and remaining inventory $\mathbf b_N$. Retain the
original schedule for the remaining customers. On every continuation
the duration condition now holds whenever more than $N$ customers remain.
Consequently Proposition~\ref{prop:policy} with $\tau=\zeta$, $a=1$
and $c=\Delta/2$ bounds conditional expected continuation revenue below
by $W_I(T-N,\mathbf b_N)-C_{\mathrm{pol}}$. This bound is uniform
over the conditioned history. Indeed, the one-step estimate in
Lemma~\ref{prop:lower-corrections} holds conditional on each offer,
so the stored iterate need not be determined by inventory and time.

For this fixed $I$, each of the finitely many linear bounds $F_h$
in \eqref{eq:finite-envelope} changes by at most a constant per step,
as does the no-purchase count $\kappa$ by Lemma~\ref{lem:perturbation}.
Couple successive Gaussian averages by using the same Gaussian vector.
The inequality $|\sqrt u-\sqrt{u'}|\le\sqrt{|u-u'|}$ and
$\mathbb E\max_h|\mathbf c_h^\top\boldsymbol\eta|<\infty$ give
$W_I(T-N,\mathbf b_N)\ge W_I(T,\mathbf b_0)-C N$.
Early revenues are nonnegative. Taking expectations and applying
Proposition~\ref{prop:upper} yields
\[
 V_T^*(\mathbf b_0)-V_T^\pi(\mathbf b_0)
 \le C_{\mathrm{up}}+C_{\mathrm{pol}}+C N .
\]
For $T\le2N$, the bound $2Nr_{\max}$ suffices.

The initialization uses matrix-vector products and a scalar
minimum. A dense singular value decomposition computes the spectral
norm of the $(d+m)\times m$ matrix $\mathbf B$ once, in
$O((d+m)m^2)$ arithmetic operations and $O((d+m)m)$ storage.
This cost is independent of $T$. Only the scalar $L$ is needed
from this decomposition during the selling horizon. The two
resource matrix products cost $O(dm)$ operations per customer.
Multiplication by $\mathbf I_m+\mathbf1\mathbf v^\top$ or its
transpose costs $O(m)$ by the rank-one formula. Availability
checks can scan the input one row at a time. Computing the bin
indices and scanning downward take $O(m)$ operations, counting
a floor operation as one step. The updates require only vectors
of lengths $m$ and $d$ and the $m+1$ bin indicators.
\end{proof}
\section{Poisson arrivals}\label{app:poisson}

In this section, we show that REST and FOST keep constant regret when
the number of customers is random. Customers arrive according to a
Poisson process with known rate $\lambda>0$ over a selling horizon of
length $H$, independently of their MNL choices. The seller observes
each arrival when it occurs. We measure time by the expected number of
arrivals. Let $T=\lambda H$ and, at calendar time $s$, let
$t=\lambda(H-s)$ be the expected number of remaining arrivals. On this
scale, customers arrive at rate one.

\parhead{Policy changes.}
Both policies start with $T$ and act only at arrivals. At each arrival,
they use the current $t$ and the inventory just before the offer. REST
solves \eqref{eq:probability-lp} with capacity rates $\mathbf b/t$ and
keeps the sales tie-break and the largest-weight rule. At the $k$th
arrival, FOST uses the same rates in $\mathbf h_k$ and sets
$\ell_k=\min\{k,\max\{1,t\}\}$ in the formulas for $\eta_k$ and $z_k$.
It then takes one gradient step and applies the same empty-bin rule.
With probability one, no customer arrives exactly at the deadline, so
$t>0$ at every arrival.

\begin{theorem}[Uniform regret under Poisson arrivals]\label{thm:poisson}
Under Poisson arrivals with $T=\lambda H$, let $V_T^{*,\mathrm P}$ be
the optimal online revenue and $V_T^{\nu,\mathrm P}$ the expected
revenue of policy $\nu$, where $\mathcal A$ denotes REST and $\pi$
denotes FOST. For each fixed MNL model $(\mathbf A,\mathbf r,\mathbf v)$
and fixed $c_\eta,c_z,\gamma>0$, there exists $C<\infty$ such that
\[
 0\le V_T^{*,\mathrm P}(\mathbf b_0)-V_T^{\nu,\mathrm P}(\mathbf b_0)
 \le C,\qquad
 \nu\in\{\mathcal A,\pi\},\quad T\ge0,\quad\mathbf b_0\in\mathbb R_+^d .
\]
The constant $C$ does not depend on $\lambda$, $H$, $\mathbf b_0$ or
the initial FOST iterate $\mathbf x_0\in[0,1]^m$.
\end{theorem}

Theorem~\ref{thm:poisson} states that the guarantees of
Theorems~\ref{thm:main} and~\ref{thm:lp-free} carry over to a random
number of customers, with a constant that does not grow with the
arrival rate or the horizon.

\begin{proof}
The proof follows the discrete-time argument in three steps. First,
we write the gap between a value function and policy revenue as an
integral of residuals. Second, we add the variance of the arrival
count to the Gaussian benchmark and show that the corrections of
Appendices~\ref{app:upper} and~\ref{app:policy} remain bounded. Lastly,
we bound the expected time during which FOST may offer an assortment
of short duration.

\parhead{The continuous-time residual.}
Keep $I=\{1,\ldots,m\}$ fixed. A purchase at $\mathbf s=(t,\mathbf b)$
changes inventory but not time, so $\mathbf s_j=(t,\mathbf b-\mathbf a_j)$.
For any affordable assortment $S$ define
\[
 \Delta_S U=\partial_t U(\mathbf s)+U(\mathbf s)-\mathbb E_S U(\mathbf s_J),
 \qquad e_U=\Delta_S U-\mathbb E_S r_J .
\]
For adjusted values, replace $r_J$ by $r_J+z\mathbf1_{\{J\ne0\}}$ in
the residual. Between arrivals $t$ decreases at unit speed.
Integrating the time derivative and compensating the jumps, which
occur at rate one, gives, for $T>t_0>0$,
\begin{equation}\label{eq:poisson-integral}
 U(T,\mathbf b_0)-\mathbb E\bigl[R+U(t_0,\mathbf b(t_0))\bigr]
 =\int_{t_0}^T\mathbb E[e_U(t,\mathbf b(t);S(t))]\,dt .
\end{equation}
Here $\mathbf b(t)$ is the inventory just before a possible arrival at
$t$, $S(t)$ is the assortment the policy would offer then, and $R$ is
the revenue earned before the cutoff $t_0$. The functions below are
locally absolutely continuous in $t>0$ at fixed inventory, and all
time derivatives hold almost everywhere.

The fluid LPs and Lemma~\ref{lem:perturbation} remain valid for real
$t>0$. Let $k$ be a dual vertex that attains the current fluid value.
At a differentiability point $\partial_t\phi_z=\theta_k$, and bounding
the next fluid value by vertex $k$ gives
$e_{\phi_z}\ge\delta_k^z(S)\ge0$. Since there are finitely many slopes,
also $e_{\phi_z}\le C$. Write $h_j=\kappa(\mathbf s)-\kappa(\mathbf s_j)$.
Applying $\Delta_S$ to \eqref{eq:clock} yields
\[
 \bar h:=\partial_t\kappa+\mathbb E_S h_J
 =p_0(S)+(e_\phi-e_{\phi_\zeta})/\zeta .
\]

\parhead{The variance of the arrival count.}
We use the notation of Appendix~\ref{app:upper}, first with the
original rewards. For a standard normal $Z$ independent of
$\boldsymbol\eta\sim N(\mathbf0,\boldsymbol\Sigma)$, set
\[
 G_{\mathbf s}(u,\mathbf x)=
 \mathbb E f_{\mathbf s}(\mathbf x+\sqrt t\,Z\mathbf v+\sqrt u\,\boldsymbol\eta),
 \qquad W=G_{\mathbf s}(\kappa,\mathbf0),\qquad
 Q_{\mathbf s}(u)=-\partial_uG_{\mathbf s}(u,\mathbf0).
\]
The term $\sqrt t\,Z\mathbf v$ accounts for the random number of
remaining arrivals and adds $t\mathbf v\mathbf v^\top$ to the
covariance. Indeed, $\theta_k=\mathbf c_k^\top\mathbf v$ by
\eqref{eq:vertex-balance}, so at fixed $u$ the time derivative is
\[
 \partial_tG_{\mathbf s}=
 \mathbf v^\top\nabla_{\mathbf x}G_{\mathbf s}
 +\tfrac12\mathbf v^\top(\nabla_{\mathbf x}^2G_{\mathbf s})\mathbf v .
\]
Write $G=G_{\mathbf s}$. In continuous time,
\eqref{eq:upper-aux-residual} becomes
\[
 R^\alpha(u)=(\partial_t+\alpha\,\partial_t\kappa\,\partial_u)G(u,\mathbf0)
 +G(u,\mathbf0)-\mathbb E_S[r_J+G_{\mathbf s_J}(u-\alpha h_J,\mathbf0)] .
\]
Because no time elapses at a purchase, the shifts become
$\boldsymbol\xi_0=\mathbf0$ and $\boldsymbol\xi_j=\mathbf v+\mathbf e_j$
for $j\in S$. We define the margin loss $K^\alpha$ as before, with
these shifts and the new Gaussian. For products not in $S$, the
completion term becomes
\[
 A_S(u)=p_0\sum_{j\in I\setminus S}v_j
       [G(u,\mathbf v+\mathbf e_j)-G(u,\mathbf v)]\ge0 .
\]
To compute the moments of these shifts, define
\[
 \mathcal M g=\mathbb E_S g(\boldsymbol\xi_J)
 +p_0\sum_{j\in I\setminus S}v_j[g(\mathbf v+\mathbf e_j)-g(\mathbf v)] .
\]
Since $p_j=p_0v_j$ on $S$, the first two moments are
\[
 \mathcal M(\mathbf x)=\mathbf v,\qquad
 \mathcal M(\mathbf x\mathbf x^\top)=\mathbf v\mathbf v^\top+p_0\boldsymbol\Sigma .
\]
In the Taylor expansion, $\partial_tG$ therefore cancels the linear
term and the $\mathbf v\mathbf v^\top$ part of the quadratic term.
The rest of the calculation follows the proof of
Lemma~\ref{prop:residual-expansion} and gives
\[
 R^\alpha(u)=A_S(u)+K^\alpha(u)+(p_0-\alpha\bar h)Q_{\mathbf s}(u)+E_\alpha(u).
\]

\parhead{Bounded corrections.}
Take $\beta$ as in \eqref{eq:upper-beta-choice} and put
$\mathcal Q=Q_{\mathbf s}(\beta\kappa)$. Only $u$ is enlarged.
Conditioning on $Z$ and applying Lemmas~\ref{lem:heat}
and~\ref{lem:relative} to translated functions gives the estimates
\eqref{eq:upper-curvature-comparison} and \eqref{eq:upper-remainder}
and the same relative derivative bounds for $A_S$, $K^\alpha$ and
$Q_{\mathbf s}$. For the smoothing loss $D=\phi-W$, put
$\mathbf M=t\mathbf v\mathbf v^\top+\kappa\boldsymbol\Sigma$.
Applying \eqref{eq:heat-loss} along the covariance ray $a\mathbf M$
at $a=1$ gives
\[
 0\le D\le-\operatorname{tr}\!\left(\mathbf M\nabla_{\mathbf x}^2
 G(\kappa,\mathbf0)\right)
 \le 2(t+\kappa)Q_{\mathbf s}(\kappa)\le Ct\mathcal Q ,
\]
where the last two steps use concavity and
$\mathbf v\mathbf v^\top\preceq\boldsymbol\Sigma$.
We have $R^1(\kappa)=e_W$. Differentiating $R^\beta$ in $u$, with the
states, $h_j$ and $\partial_t\kappa$ held fixed, gives the correction
identities
\[
 \Delta_S(D/\sqrt t)=\frac{e_\phi-e_W}{\sqrt t}-\frac{D}{2t^{3/2}},
 \qquad
 \Delta_S(\sqrt t\,\mathcal Q)=\frac{\mathcal Q}{2\sqrt t}
                       -\sqrt t\,(R^\beta)'(\beta\kappa).
\]
In particular, \eqref{eq:upper-beta-choice} gives
$\mathcal Q/(2\sqrt t)+\sqrt t(\beta-1)p_0Q_{\mathbf s}'(\beta\kappa)
\ge\mathcal Q/(4\sqrt t)$.

Fix $c>0$. We call an assortment \emph{regular} if its duration is at
least $ct$ in some revenue-optimal solution with maximum sales on
$I(\mathbf b)$. For regular assortments, Lemma~\ref{prop:common-tightness}
applies to both $z=0$ and $z=\zeta$ with $a=1$. The proof of
\eqref{eq:extreme-tail} carries over, since the new shifts are bounded
and both covariance terms are $O(t)$. The bound
$|\bar h-p_0|\le e_{\phi_\zeta}/\zeta$ follows from
\eqref{eq:bonus-residual-domination} as before.
Using the identities above for both reward vectors with the same
$\kappa$, the remaining steps follow the proofs of
Lemmas~\ref{prop:upper-corrections} and~\ref{prop:lower-corrections}.
Specifically, take
\[
 B^+=a_1D/\sqrt t+a_2\sqrt t\,\mathcal Q,\qquad
 B^-=\ell_1D_\zeta/\sqrt t+\ell_2\sqrt t\,(\mathcal Q+\mathcal Q^{(\zeta)}) ,
\]
where the subscript or superscript $\zeta$ marks the adjusted
rewards. For suitable fixed coefficients these corrections are
bounded and, for all $t\ge t_0$ with $t_0$ sufficiently large,
\[
 e_{W+B^+}\ge-Ct^{-3/2}\quad\text{for every assortment},\qquad
 e_{W-B^-}\le Ct^{-3/2}\quad\text{for every regular assortment}.
\]
For any other assortment, $|e_{W-B^-}|\le C$. Indeed, the expansion
gives $|e_{W_z}|\le C$ for both rewards. The variance derivative of a
Gaussian density has $L^1$ norm $O(1/t)$ here, so the bounded slack
terms and \eqref{eq:upper-remainder} give
$|(R^\beta)'(\beta\kappa)|\le C/t$ for both rewards. The correction
identities then give the claim.

\parhead{The time FOST spends on short durations.}
REST always offers a regular assortment by \eqref{eq:full-largest-share}.
For FOST, fix a potential arrival at remaining time $t$ and put
$n=\min\{T-t,t\}$. For large $n$, look back over an interval of length
$w=M n^{3/4}\le n/2$, where $M$ is a fixed constant chosen below.
By Poisson tail bounds, except on an event of probability at most
$C\exp(-c_1 w)$, this interval contains at least $h=\lfloor w/2\rfloor$
arrivals and the total number of past arrivals lies in
$[(T-t)/2,2(T-t)]$. Let $k$ be one plus the number of past arrivals.
On this event, $k-h\ge n/4$ and $\min\{k,t+w\}\le3n$. Hence
$n/4\le\ell_i\le3n$ for $k-h\le i\le k$.

Let $g_i$ be the time from arrival $i$ to the next arrival. As in
Lemma~\ref{lem:lp-free-motion},
$d_H(\mathcal F_i,\mathcal F_{i+1})\le C(1+g_i)/n$. The purchase
contributes $O(1/n)$, even at a stockout, and the derivative of each
capped rate $\min\{b_\ell/u,L_0\}$ in remaining time $u$ has magnitude
at most $L_0/u$. With $D_i$ as in Lemma~\ref{lem:lp-free-tracking},
\eqref{eq:lp-free-drift} gives
\[
 D_{i+1}\le\max\{Cn^{-1/4},D_i-c_2 n^{-3/4}\}+C(1+g_i)/n .
\]
Since $\sum_i g_i\le w$, iterating from $D_{k-h}\le\sqrt m$ gives
\[
 D_k\le\max\{Cn^{-1/4},\sqrt m-c_2h n^{-3/4}\}+C(h+w)/n=O(n^{-1/4})
\]
once we choose $M>2\sqrt m/c_2$. By \eqref{eq:lp-free-drift} the
updated distance is also $O(n^{-1/4})$. Hence, for all $n\ge N$ with
$N$ fixed, Lemma~\ref{lem:lp-free-duration} gives duration at least
$t\Delta/2$. Taking $c=\Delta/2$ for both policies, we obtain
\[
 \int_0^T\Pr\{S(t)\text{ is not regular}\}\,dt
 \le 2N+2C\int_N^\infty \exp(-c_1 M x^{3/4})\,dx=O(1).
\]

Finally, apply \eqref{eq:poisson-integral} to $W+B^+$ for any policy
and to $W-B^-$ for REST and FOST. The integrated errors are bounded,
since $\int_{t_0}^\infty t^{-3/2}\,dt<\infty$ and the error is
bounded during the time when the offered assortment is not regular.
At the fixed cutoff, $|W|\le r_{\max}t_0+C\sqrt{t_0}$ and expected
remaining revenue is at most $r_{\max}t_0$. Hence
$V_T^{*,\mathrm P}\le W(T,\mathbf b_0)+C$ and
$V_T^{\nu,\mathrm P}\ge W(T,\mathbf b_0)-C$ for both policies.
For $T\le t_0$, the revenue bound alone suffices.
\end{proof}
\end{APPENDICES}

\end{document}